\documentclass[11pt]{article}
\usepackage[a4paper,margin=2.5cm]{geometry}
\usepackage[T1]{fontenc}
\usepackage[utf8]{inputenc}
\usepackage{lmodern}
\usepackage{amsmath,amssymb}
\usepackage{graphicx}
\usepackage{xcolor}
\usepackage{siunitx}
\usepackage[superscript,biblabel]{cite}
\usepackage{caption}
\usepackage{booktabs}
\usepackage{array}
\usepackage{xurl}
\usepackage[hidelinks]{hyperref}
\usepackage{setspace}
\usepackage{flafter}
\usepackage{pdfpages}
\title{\bfseries Structure-preserving learned Maxwell solvers for three-dimensional inverse design}
\author{Hyoseok Park and Yeonsang Park\thanks{Corresponding author: yeonsang.park@cnu.ac.kr}\\[2pt]
\small Department of Physics, Chungnam National University, Daejeon, Republic of Korea}
\date{}

\expandafter\def\csname si@note@disp\endcsname{1}
\expandafter\def\csname si@tab@symbols\endcsname{1}
\expandafter\def\csname si@tab@disp\endcsname{2}
\expandafter\def\csname si@fig@dispsin\endcsname{1}
\expandafter\def\csname si@tab@coef\endcsname{3}
\expandafter\def\csname si@fig@yeecell\endcsname{2}
\expandafter\def\csname si@note@spd\endcsname{2}
\expandafter\def\csname si@note@poles\endcsname{3}
\expandafter\def\csname si@note@adjoint\endcsname{4}
\expandafter\def\csname si@fig@dispfit\endcsname{3}
\expandafter\def\csname si@note@kernels\endcsname{5}
\expandafter\def\csname si@tab@fusion\endcsname{4}
\expandafter\def\csname si@tab@blocks\endcsname{5}
\expandafter\def\csname si@note@reference\endcsname{6}
\expandafter\def\csname si@tab@exact\endcsname{6}
\expandafter\def\csname si@tab@film\endcsname{7}
\expandafter\def\csname si@tab@window\endcsname{8}
\expandafter\def\csname si@tab@accuracy\endcsname{9}
\expandafter\def\csname si@note@gendata\endcsname{7}
\expandafter\def\csname si@note@peds\endcsname{8}
\expandafter\def\csname si@tab@peds\endcsname{10}
\expandafter\def\csname si@note@settings\endcsname{9}
\expandafter\def\csname si@fig@general\endcsname{4}
\expandafter\def\csname si@note@data\endcsname{10}
\expandafter\def\csname si@tab@settings\endcsname{11}
\expandafter\def\csname si@tab@sinaccuracy\endcsname{12}
\expandafter\def\csname si@fig@sinaccuracy\endcsname{5}
\expandafter\def\csname si@note@surrogate\endcsname{11}
\expandafter\def\csname si@tab@surrogate\endcsname{13}
\expandafter\def\csname si@fig@cost\endcsname{6}
\expandafter\def\csname si@note@dfour\endcsname{12}
\expandafter\def\csname si@note@bench\endcsname{13}
\expandafter\def\csname si@tab@bench\endcsname{14}
\expandafter\def\csname si@note@scale\endcsname{14}
\expandafter\def\csname si@note@lens\endcsname{15}
\expandafter\def\csname si@note@metrics\endcsname{16}
\expandafter\def\csname si@tab@designs\endcsname{15}
\expandafter\def\csname si@tab@layout\endcsname{16}
\expandafter\def\csname si@fig@design\endcsname{7}
\expandafter\def\csname si@fig@focus\endcsname{8}
\expandafter\def\csname si@note@gd\endcsname{17}
\expandafter\def\csname si@fig@layers\endcsname{9}
\expandafter\def\csname si@fig@aperture\endcsname{10}
\expandafter\def\csname si@tab@rings\endcsname{17}
\expandafter\def\csname si@tab@mech\endcsname{18}
\expandafter\def\csname si@note@mech\endcsname{18}
\expandafter\def\csname si@note@fields\endcsname{19}
\expandafter\def\csname si@note@recon\endcsname{20}
\expandafter\def\csname si@fig@fields_stack\endcsname{11}
\expandafter\def\csname si@note@prior\endcsname{21}
\expandafter\def\csname si@fig@fieldsgen\endcsname{12}
\expandafter\def\csname si@fig@fields_lens\endcsname{13}
\expandafter\def\csname si@fig@recon\endcsname{14}
\expandafter\def\csname si@tab@prior\endcsname{19}

\newcommand{\gClassicalTrain}{23.8}
\newcommand{\gLearnedTrain}{6.2}
\newcommand{\gFineTrain}{7.8}

\newcommand{\gClassicalGap}{25.1}
\newcommand{\gLearnedGap}{6.0}

\newcommand{\gClassicalSi}{53.7}
\newcommand{\gLearnedSi}{13.3}

\newcommand{\gUpdates}{76}

\newcommand{\gBlochN}{16}

\newcommand{\gBendClassical}{11.3}
\newcommand{\gBendLearned}{1.2}
\newcommand{\gCouplerClassical}{0.4}
\newcommand{\gCouplerLearned}{3.1}
\newcommand{\gPedsTrain}{14.2}

\newcommand{\gPedsSi}{38.0}

\newcommand{\gTrainMin}{80}
\newcommand{\gSinPw}{15.0}

\newcommand{\gIter}{4,000}
\newcommand{\gMapLam}{1033}
\newcommand{\gMapClassical}{140}
\newcommand{\gMapLearned}{8}

\newcommand{\gPedsBelow}{59}

\newcommand{\suppnote}[1]{Supplementary Note~\csname si@note@#1\endcsname}
\newcommand{\suppfig}[1]{Supplementary Fig.~\csname si@fig@#1\endcsname}
\newcommand{\supptab}[1]{Supplementary Table~\csname si@tab@#1\endcsname}
\newcommand{\datadoi}{\href{https://doi.org/10.5281/zenodo.25126994}{doi:10.5281/zenodo.25126994}}

\begin{document}
\maketitle
\begin{abstract}
Inverse design runs a Maxwell solver hundreds of times, and on a grid fine enough to trust, one microlens takes twelve hours. A grid three times coarser takes eleven minutes, but optimizers exploit its errors, and learned solvers that reduce them usually sacrifice conservation and stability. We show that neither sacrifice is necessary. By Stokes' theorem, sums of the fields around Yee-grid faces and edges are exact at any spacing. All spatial error arises when these sums are converted back into fields by metric operators, which hold the cell geometry and the material. Our solver learns only the material-dependent part of the electric metric, guaranteeing conservation, stability and an exact adjoint in lossless, nondispersive media for every network output. Trained on random dielectrics, it cuts coarse-grid error fourfold, to fine-grid level, even in silicon, outside its training range. On a finer grid, all 13 lenses designed on an equally conservative classical model fall short of their predictions. All 14 designed with our solver meet or exceed theirs. For a 16-layer lens, our design comes within 2\% of one optimized directly on the fine grid, and the optimization runs 65 times faster.
\end{abstract}

Adjoint-based topology optimization designs three-dimensional photonic structures with millions of degrees of freedom, because one forward and one reverse full-wave simulation give the sensitivity of the objective to every voxel\cite{cpc_jensen2011,cpc_molesky2018,ncs_christiansen2021}. The optimizer, however, improves the simulated device and not the real one. Since the simulation is all that it knows about the device, it follows the gradient wherever it leads, including to structures that perform well only because the simulation is wrong. A simulator used for inverse design must therefore be accurate on structures that nobody chose in advance, and it must be cheap enough to run hundreds of times.

For broadband devices of finite aperture, these two demands conflict. Modal frequency-domain methods are fast for layered periodic structures\cite{lh_park2026spectra}, but they solve one wavelength at a time and assume periodicity. This leaves explicit finite-difference time-domain (FDTD) solvers, whose cost grows as the fourth power of the resolution, because a finer grid has more cells in all three dimensions and also needs shorter time steps. On a grid of \SI{20}{\nano\metre}, the design of a single lens only \SI{10}{\micro\metre} across takes 12~h on one GPU. A grid three times coarser would cut the work by almost two orders of magnitude and turn these hours into minutes.

A fast design is worth little, however, if it fails on a finer grid. On a coarse Yee lattice\cite{cpc_yee1966,lh_taflove2005} waves travel too slowly and the structure inside each cell is lost. Higher-order stencils\cite{lh_taflove2005,lh_caunt2021} and subpixel smoothing\cite{cpc_farjadpour2006,lh_kottke2008,lh_werner2013} repair much of this damage. Even combined, on a \SI{60}{\nano\metre} grid they leave an error of 20\% in the field behind a stack of dielectric layers, which is enough for an optimizer to exploit.

Machine learning can reduce this error, but so far it has done so by giving up part of the solver. Physics-informed networks\cite{lh_raissi2019} must be trained anew for every structure, and an optimizer changes the structure at every iteration. Neural operators\cite{lh_lu2021,lh_li2021fno} and other surrogates answer at once, and they have reached millimeter-scale metasurfaces\cite{lh_lilja2026,lh_lee2026,lh_xu2025} and accelerated the inverse design of metasurface color routers\cite{lh_park2026router}. Yet nothing bounds their error on structures unlike those in their training set, and those are exactly the structures an optimizer finds.

Keeping a solver in the loop removes this risk, but which of the solver's guarantees survive depends on what the network is allowed to change. Learning one coarse permittivity per cell runs the network only once and leaves the solver intact\cite{lh_pestourie2023}, and this is the route we tried first. Our network fell short of the fine grid, and more training structures did not close the gap. One number per cell cannot say which way an interface runs through it, and in a fine structure interfaces run in every direction. Learned corrections inside coarse fluid solvers recover fine-grid accuracy\cite{lh_barsinai2019,lh_kochkov2021,lh_um2020,lh_kochkov2024}, but the network acts at every time step, and nothing keeps it from making the scheme unstable. Neural domain decomposition, which recovers accuracy by iterating between subdomains\cite{lh_mao2024,lh_mao2025}, works in the frequency domain, one wavelength at a time. We wanted a solver that learns from finer grids and is still certain to remain a Maxwell solver on whatever structure the optimizer proposes.

A network that is free to change the whole solver can break its conservation laws and its stability. On a Yee lattice it does not need this freedom. Each time step consists of two operations. The first adds up the electric field around every face of the grid and the magnetic field around every edge, and because these sums depend only on which edges surround which face, they are exact on any grid\cite{lh_bossavit1998,lh_teixeira1999}. The second converts the sums back into fields by means of the metric (Hodge) operators. These contain the size of a cell and the material inside it, so the spatial discretization error enters here and nowhere else. If the metric is symmetric, the update conserves a discrete energy. If it is also positive definite and bounded, that energy stays positive at a fixed time step, so the update is stable. The values of the metric can therefore be learned without losing either. Learned metrics have been paired with exact topological operators on graphs and meshes\cite{lh_trask2020,lh_zheng2026}, though not for explicit time stepping.

Here we keep the sums and learn the electric metric, a tensor that, unlike a single permittivity, can describe how the structure inside a cell is oriented. In the resulting solver, which we call SPLG-FDTD for structure-preserving learned grid FDTD, the preserved structure guarantees that the solver conserves charge and energy, remains stable and has an exact adjoint for every design the optimizer may reach, while the learned metric reduces the error that the optimizer would otherwise exploit. The network runs only once per simulation, before the first time step, so the solver keeps nearly all of the speed of the coarse grid.

To put both the guarantees and the accuracy to a severe test, we design broadband lenses of high numerical aperture (NA). To focus a visible pulse, a lens must delay the light that passes near its center, so that every path reaches the focus at the same instant. Single-layer metasurfaces are too thin to supply this group delay\cite{ncs_presutti2020,ncs_engelberg2021}, which has confined achromatic metalenses to small apertures or low NA\cite{ncs_chen2018,ncs_wang2018,ncs_shrestha2018,ncs_chen2023disp}. Stacks of freeform layers offer the missing thickness\cite{lh_lin2018,ncs_chung2020,lh_pan2023}, but light couples across all their layers, so the device cannot be divided into independent unit cells and each iteration must solve the whole aperture.

We first show that the learned \SI{60}{\nano\metre} grid is about as accurate as a dispersion-corrected grid three times finer, including in materials that it was never trained on. We then let an optimizer design lenses on the learned grid, and on a classical coarse model that has the same conservation laws, the same stability and an equally exact gradient but a larger error. The optimizer exploits the classical model, and the resulting lenses fall short of their predicted performance on a fine grid. Lenses designed on the learned grid keep theirs. They also come within 2\% of the objective reached by optimizing directly on the \SI{20}{\nano\metre} grid, where each iteration takes 65 times longer.

\section*{Results}

\begin{figure}[p]
\centering
\includegraphics[width=\linewidth,height=0.86\textheight,keepaspectratio]{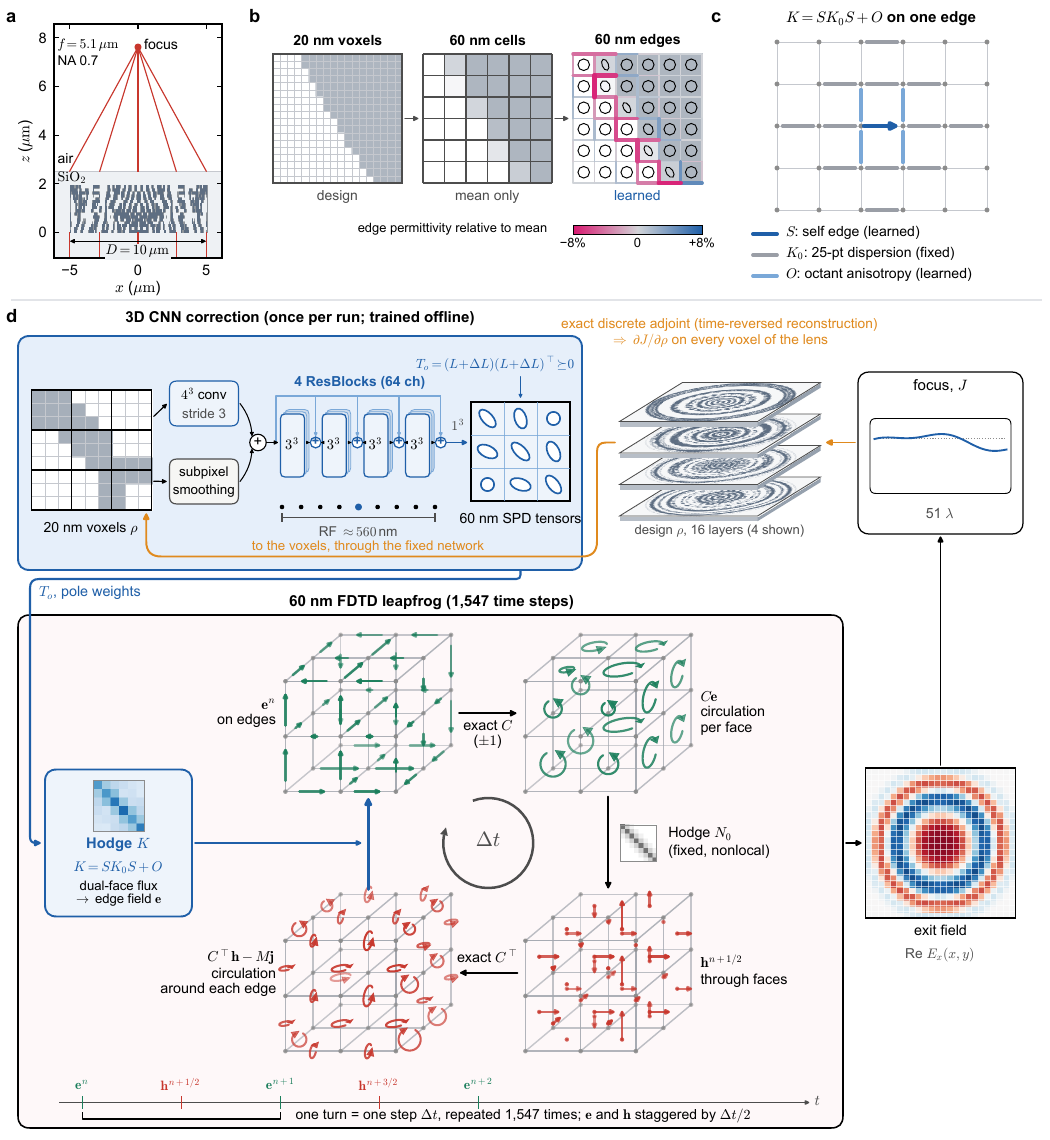}
\caption{\textbf{A volumetric lens must supply a large group delay, and a coarse Yee grid becomes accurate enough to design it when only its metric is learned.} (a) Cross-section of a 16-layer silicon nitride (SiN) lens designed in this work, to scale ($D=\SI{10}{\micro\metre}$, $f=\SI{5.1}{\micro\metre}$, NA 0.7, 16 layers of \SI{120}{\nano\metre}); red, rays that must reach the focus at the same time at every wavelength. (b) How structure inside a coarse cell reaches the solver, in a \SI{0.36}{\micro\metre} window of a held-out SiN stack. Left, the \SI{20}{\nano\metre} design voxels (shaded, SiN). Middle, the SiN fraction of each \SI{60}{\nano\metre} cell, which no longer shows the direction of the interface. Right, the learned permittivity on every edge of the same grid at \SI{540}{\nano\metre}, relative to the arithmetic mean around that edge. Ellipses, permittivity along and across the interface in each cell (schematic, anisotropy enlarged four times). (c) Action of $K=SK_0S+O$ on one edge (dark arrow). (d) SPLG-FDTD. The correction network runs once per simulation; each leapfrog step, 1,547 for a lens, goes once around the loop, shown on a $2\times2\times2$-cell patch with rings marking the circulation around the visible faces and edges. Orange, exact discrete adjoint, which carries $\partial J/\partial\rho$ from the focus back through the 16-layer design (four layers shown) to every voxel. Colors in (c) and (d): blue, learned; gray, fixed or exact; green, $\mathbf E$; red, $\mathbf H$.}
\label{fig:concept}
\end{figure}

\subsection*{A coarse grid is wrong only in its metric}
In matrix form, a time step goes once around the loop of Fig.~\ref{fig:concept}d. An incidence matrix $C$, whose entries are $0$ and $\pm1$ at any grid spacing, sums the electric field $\mathbf e$ around every cell face, and the magnetic metric $N$, the inverse permeability, turns this sum into the magnetic field $\mathbf h$. The transpose $C^{\mathsf T}$ then sums $\mathbf h$ around every edge, and the electric metric $K$, the inverse permittivity, turns the result back into $\mathbf e$. The 27 design voxels inside a \SI{60}{\nano\metre} cell enter in this last conversion (Fig.~\ref{fig:concept}b).

The electric metric of a coarse cell has two faults, which call for different remedies. Waves travel at the wrong speed even in a uniform medium, and this can be corrected by a fixed nonlocal stencil $K_0$. Structure smaller than the cell is blurred, and to restore it the material has to be described locally, here by a $3\times3$ tensor in each octant around a node. The obvious way to combine the two, multiplying the stencil by the tensors, would destroy the symmetry of $K$ and with it the conservation of energy. We instead separate the sum of the octant tensors into its diagonal part $S^2$ and its off-diagonal part $O$, and place the stencil between two factors of $S$,
\begin{equation*}
K = SK_0S + O .
\end{equation*}
This operator is symmetric by construction (Fig.~\ref{fig:concept}c). It is also positive, because the stencil never falls below the identity ($K_0\succeq I$), so $K$ is at least the sum of the octant tensors, $S^2+O$. This sum is positive whenever each tensor is. The media are not magnetic, so the magnetic metric needs only a stencil of its own, $N=N_0$.

A network may therefore change the octant tensors in any way that keeps each of them positive. A tensor built from its Cholesky factor is positive whatever the entries of the factor. We let a network read the design voxels around each coarse node and correct these factors (Fig.~\ref{fig:concept}d). To keep the lossless scheme stable at the time step of the classical model for every output of the network, we also cap each tensor at its value in vacuum and bound the two stencils (\suppnote{spd}). In a uniform medium, where there is no subcell structure to correct, the network is built so that its correction vanishes.

The familiar properties of the Yee scheme thus survive learning (Table~\ref{tab:guarantees}). The discrete Gauss laws hold because $C$ is unchanged, and the lossless interior conserves a discrete energy and can be run backwards in time because $K$ and $N$ are symmetric and positive definite.

\begin{table}[t]
\centering
\small
\caption{\textbf{Properties that hold for every output of the network.} Energy conservation, the stable time step and time reversibility refer to the lossless interior with periodic, Bloch or perfectly conducting faces. Absorbing layers are outside the proof (\suppnote{spd}).}
\label{tab:guarantees}
\renewcommand{\arraystretch}{1.3}
\begin{tabular}{>{\raggedright\arraybackslash}p{4.3cm}>{\raggedright\arraybackslash}p{4.6cm}>{\raggedright\arraybackslash}p{5.4cm}}
\toprule
Property & How it is enforced & Consequence for design\\
\midrule
Discrete Gauss laws, $DC=0$ & the incidence $C$ is fixed and exact & no spurious charge builds up\\
Lossless energy conservation, $\Delta\mathcal{E}=0$ & $K$ and $N$ symmetric positive definite & the field energy cannot grow over a long run\\
Stable time step, $3\Delta t^2\max f_K\max f_N=0.98<1$ & octant tensors capped at vacuum, symbols $f_K$, $f_N$ of the stencils bounded & no design can make the time stepping diverge\\
Time reversibility, $t\leftrightarrow -t$ & symmetric leapfrog update & exact adjoint by time-reversed field reconstruction, without storing the fields\\
\bottomrule
\end{tabular}
\end{table}

\begin{figure}[tbp]
\centering
\includegraphics{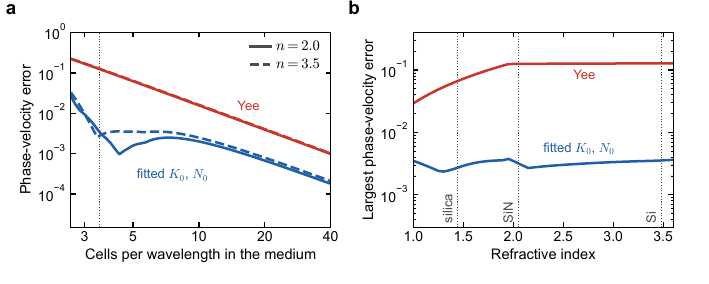}
\caption{\textbf{One pair of nonlocal stencils removes the coarse-grid dispersion in media of index 1 to 3.5.} (a) Largest phase-velocity error over all propagation directions against the number of cells per wavelength in the medium, for the Yee operators and the fitted stencils $K_0$, $N_0$ of the \SI{60}{\nano\metre} grid, at two refractive indices. Dotted line, 3.5 cells per wavelength. (b) Largest error for at least 3.5 cells per wavelength and vacuum wavelengths above \SI{410}{\nano\metre}, against the refractive index. The fits used for the SiN lenses are shown in \suppfig{dispsin} and \suppfig{dispfit}.}
\label{fig:dispersion}
\end{figure}

\subsection*{Waves must first travel at the right speed}
An error in wave speed accumulates with the height of a stack, so it has to be removed before a local correction can be useful. On a standard Yee lattice, where $K$ and $N$ are diagonal, waves lag increasingly as the grid coarsens. In three dimensions a nonlocal $K$ alone cannot cure this: each electric field component is differenced along two directions, and one electric correction cannot suit both. A nonlocal $N_0$ adds a magnetic correction, and the two together correct all directions at once (Fig.~\ref{fig:dispersion}a). One pair of stencils, fitted jointly for all indices up to 3.5, keeps the error below 0.4\% where a standard lattice errs by up to 13\% (Fig.~\ref{fig:dispersion}b).

Numerical dispersion also undermines the fine grids against which a coarse solver would be judged. Even standard Yee grids of 20 and \SI{10}{\nano\metre} accumulate phase errors of \SI{69}{\degree} and \SI{16}{\degree} across a \SI{3.84}{\micro\metre} slab of silicon nitride (SiN) at \SI{420}{\nano\metre}. We therefore gave both grids optimized stencils of their own and used their Richardson extrapolation as the reference. For the same slab, where the exact answer is known from the transfer matrix, this reference is correct to 2.3\% in complex transmission (\suppnote{reference}).

\begin{figure}[!t]
\centering
\includegraphics[width=\linewidth]{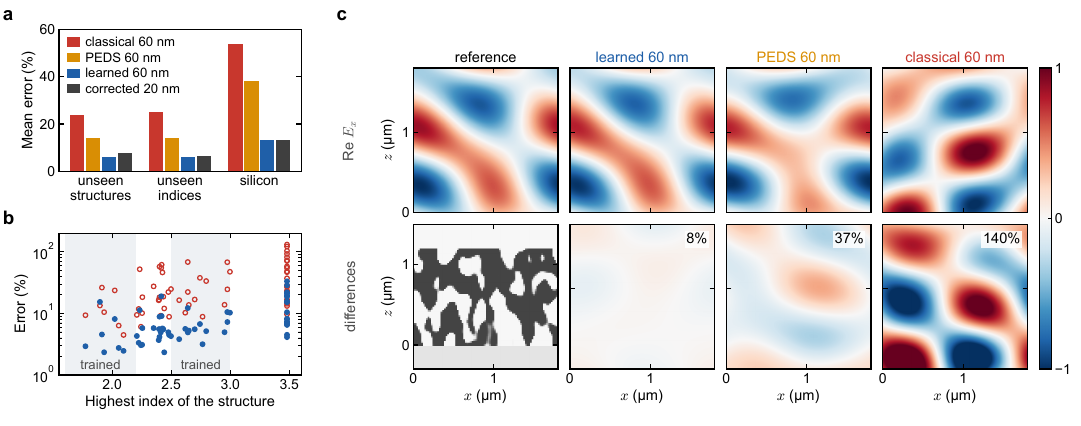}
\caption{\textbf{One trained network corrects the \SI{60}{\nano\metre} grid on structures and materials outside its training.} Errors are relative $L_2$ distances from the Richardson-extrapolated reference of the 20 and \SI{10}{\nano\metre} grids, averaged over the wavelengths with at least 3.5 coarse cells in the densest medium. Classical, anisotropic subpixel smoothing with $K_0$, $N_0$. PEDS, learned coarse permittivity\cite{lh_pestourie2023} trained on the same structures. PEDS and the learned grid are shown after \gIter{} iterations each. Corrected \SI{20}{\nano\metre}, the dispersion-corrected reference grid. (a) Mean error of the transmitted diffraction orders on 20 unseen structures with indices of the training range, 20 with indices of 2.2 to 2.5, which were left out of the training, and 20 of silicon (index 3.48). (b) Error of each structure against its highest index. Open, classical. Filled, learned. Shaded, range of the training. (c) $\mathrm{Re}\,E_x$ at \SI{\gMapLam}{\nano\metre} in a vertical plane above a silicon structure, computed from the transmitted orders of each model, with $z$ measured from the exit plane. Bottom, a cut through the structure and the differences from the reference, on the same color scale. Percentages, relative $L_2$ differences over the window. Of all 60 structures and all wavelengths, this is the case with the largest difference between the errors of the classical and the learned grid. \suppfig{fieldsgen} shows one more structure of each test set.}
\label{fig:accuracy}
\end{figure}

\subsection*{Learning the error that remains}
With propagation corrected, the remaining error comes mainly from structure inside the cells. To measure it, we compared the diffraction orders transmitted by random three-dimensional structures of two dielectrics with those of the reference (Methods). The classical \SI{60}{\nano\metre} model combines the stencils above with anisotropic subpixel smoothing\cite{cpc_farjadpour2006,lh_kottke2008,lh_werner2013} and represents the best we could do on this grid without learning. Its mean error in the transmitted orders is still \gClassicalTrain\%.

Most of this error can be learned. After training through the solver on 168 structures with indices up to 3.0, the network lowers the error to \gLearnedTrain\% on 20 structures that it has not seen. The dispersion-corrected \SI{20}{\nano\metre} grid, which performs \gUpdates{} times as many cell updates, reaches \gFineTrain\% (Fig.~\ref{fig:accuracy}a). The learned grid reaches this accuracy because its coefficients are fitted to a reference finer than either grid. They therefore describe how the interior of a cell acts on the wave, whereas the \SI{20}{\nano\metre} grid still has to approximate every interface by a rule fixed in advance.

An optimizer, however, will propose structures that no training set contains, so the correction has to hold beyond its own data. If the network has learned how subcell structure acts on light, it should also work in materials that it has never seen. To test this, we left indices from 2.2 to 2.5 out of the training. On these indices, too, the error falls about fourfold, from \gClassicalGap\% to \gLearnedGap\%. Silicon is a harder case, since its index of 3.48 lies far above the training range. The classical model is wrong there by \gClassicalSi\%, yet the network still brings the error down to the level of the \SI{20}{\nano\metre} grid (Fig.~\ref{fig:accuracy}a,b). On the silicon structure on which the two models differ most, the field itself is wrong by \gMapClassical\% in the classical model and by \gMapLearned\% on the learned grid (Fig.~\ref{fig:accuracy}c).

Because the correction describes the cell and not the wave, it should not matter how the light arrives either. The same network lowers the error in all \gBlochN{} cases of oblique incidence that we tried, up to \SI{60}{\degree}, and from \gBendClassical\% to \gBendLearned\% in a silicon S-bend, although the source, boundaries and size of a waveguide all differ from the training (\suppfig{general}). Where little is left to correct, it can also do harm, as in a directional coupler in which it raises the error from \gCouplerClassical\% to \gCouplerLearned\%.

Perhaps any network trained through a solver would lower the error this much, whatever it is asked to learn. Physics-enhanced deep surrogates\cite{lh_pestourie2023} (PEDS) let us check this, because they too train a network through a coarse solver but have it generate a scalar permittivity for every cell. We trained such a network, of the same size as ours, on the same structures and iterations, with our stencils in its solver. The learned metric is the more accurate of the two on \gPedsBelow{} of the 60 test structures (Fig.~\ref{fig:accuracy}a). On the unseen structures the error of PEDS is \gPedsTrain\%, compared with \gLearnedTrain\% for the learned metric, and in silicon \gPedsSi\%, compared with \gLearnedSi\%. More data do not close the gap. It is nearly as wide with 168 training structures as with 16. A likely reason is that a scalar acts alike on fields along and across an interface, whereas the tensors of the metric tell them apart.

Without a solver, the network must learn how light traverses an entire stack. With one, it need only learn how the local structure modifies the electric metric. Two Fourier neural operators\cite{lh_li2021fno} and a U-Net\cite{lh_ronneberger2015}, trained to predict the transmitted orders of the SiN stacks of the lenses directly from the structure, have errors of 95.6 to 96.6\% on the held-out stacks, compared with 8.3\% for the learned grid (\suppnote{surrogate}).

\begin{figure}[!t]
\centering
\includegraphics{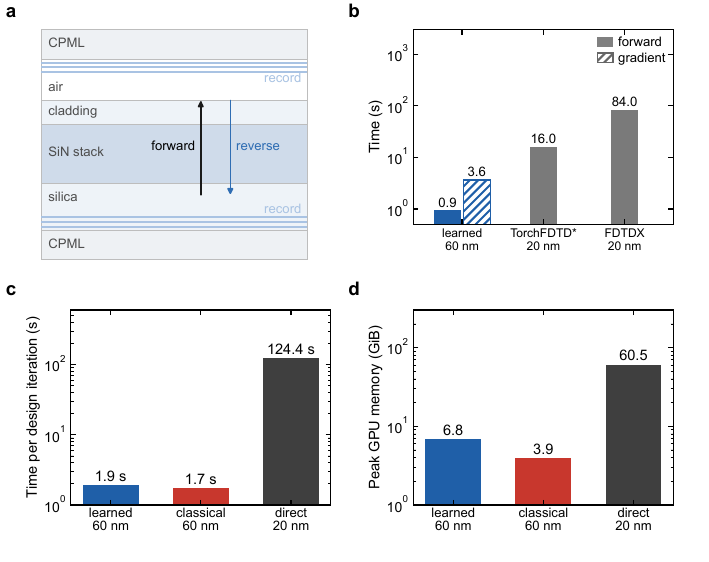}
\caption{\textbf{The gradient of the learned solver is exact, needs no stored history and costs far less than a direct fine-grid gradient.} (a) Time-reversed field reconstruction. The forward pass records the electric and magnetic fields on three planes on each side of the lossless interior (light blue), and the backward pass rebuilds the interior backwards in time from the final state and drives the transposed update with it. (b) Forward (solid) and gradient (hatched) time on the \SI{9.6}{\micro\metre} domain. Asterisk, without dispersion, the fastest path of TorchFDTD. (c) Time of one design iteration of the 16-layer lens with $D=\SI{10}{\micro\metre}$ and $H=\SI{1.92}{\micro\metre}$ on the quarter cell, correction network and classical tensors included. (d) Peak GPU memory of that iteration. One RTX PRO 6000 GPU throughout. The exactness of the chain and the time per cell and step are shown in \suppfig{cost}.}
\label{fig:cost}
\end{figure}

\subsection*{An exact gradient without a stored field history}
Forward accuracy alone is not enough for inverse design, which also needs an exact gradient that fits into memory. The adjoint of a time-domain solver uses the forward fields in reverse order, and storing them for a three-dimensional device over all time steps is prohibitive. Because our update is strictly time reversible in the lossless interior, however, the fields can be recovered instead of stored. The forward pass records them only on three planes next to the absorbing layers, which are not reversible, and the backward pass steps the interior back from its final state and rebuilds them as they are needed (Fig.~\ref{fig:cost}a). The gradient obtained in this way is the exact transpose of the discrete update, up to rounding. In double precision it agrees to near machine precision with automatic differentiation of an independent implementation (Methods).

The cost of a design is set by one iteration, forward and gradient together, and it runs 65 times faster (Fig.~\ref{fig:cost}b--d). Nearly all of the saving is arithmetic. A grid three times coarser has 27 times fewer cells and takes 2.8 times longer time steps, which reduces the arithmetic about 76-fold, and the learned coefficients leave the cost of a cell update almost unchanged. The training that makes this possible, including the reference data, took about 24 GPU-hours for the lenses below, less than half of what it would cost to design a single \SI{20}{\micro\metre} lens directly on the \SI{20}{\nano\metre} grid.

\begin{figure}[!t]
\centering
\includegraphics{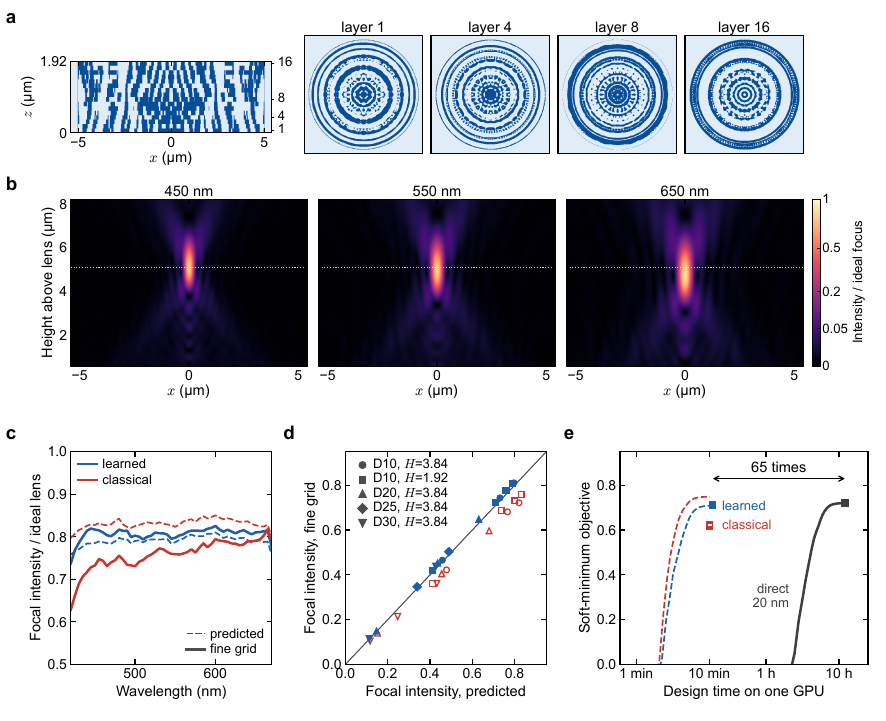}
\caption{\textbf{Lenses designed on the learned grid perform as predicted, and lenses designed on the classical model do not.} SiN lenses of NA 0.7 for 51 wavelengths from 420 to \SI{670}{\nano\metre}. (a) Lens with 16 layers, diameter $D=\SI{10}{\micro\metre}$ and height $H=\SI{1.92}{\micro\metre}$, designed on the learned grid. Left, cross-section through the axis, with the height stretched twofold. Right, top views of four layers, counted from the substrate and marked beside the cross-section. Dark, SiN. Light, silica. (b) Intensity above this lens in the same plane at three wavelengths, relative to the focus of an ideal lens, computed from the exit field on the \SI{20}{\nano\metre} grid. The color scale follows the square root of the intensity. Dotted line, design focal plane. (c) Focal intensity relative to an ideal lens of the same aperture, as predicted by the model on which the lens was designed and as recomputed on the fine grid, for this lens and for the classical design with the same dimensions. (d) Band averages of the same two quantities for all 27 designs. Filled, learned. Open, classical. Symbols, $D$ and $H$ in micrometers. Line, perfect prediction. In (c) and (d) the fine grid is the Richardson extrapolation of the 20 and \SI{10}{\nano\metre} grids at $D=\SI{10}{\micro\metre}$ and the dispersion-corrected \SI{20}{\nano\metre} grid otherwise. (e) Objective of the lens of (a), the soft minimum of the focal intensity over the band, against the design time on one GPU (number of iterations times the time per iteration of Fig.~\ref{fig:cost}c). Squares, final layouts evaluated on the dispersion-corrected \SI{20}{\nano\metre} grid, for one design made directly on this grid and for designs from three random starts on each coarse model. Solid line, the direct design during its optimization. Dashed lines, objectives that the coarse models predict for their own designs. Further layouts, foci and group delays are shown in \suppfig{design}, \suppfig{focus}, \suppfig{layers} and \suppfig{aperture}.}
\label{fig:design}
\end{figure}

\subsection*{An exact gradient also follows the errors}
An exact gradient follows the model faithfully, including where the model is wrong. To find out whether conservation and stability protect against this, we compared the learned grid with the classical coarse model. This model conserves charge and energy, is stable and has the same exact adjoint, and it differs from the learned grid only in the coefficients that the network corrects. If the size of the error is what matters, the optimizer should exploit the classical model and leave the learned one alone. As test devices we chose SiN lenses of NA 0.7 for the band from 420 to \SI{670}{\nano\metre}, with diameters of 10 to \SI{30}{\micro\metre} and 1 to 16 layers (Fig.~\ref{fig:design}a,b). For these the network was trained on stacks of SiN and silica, including the dispersion of SiN (Methods). On such stacks the learned grid is wrong by 8.3\% on average and the classical model by 20.4\%. We designed 14 lenses on the learned grid and 13 on the classical model with the same parametrization and schedule, so that the two sets differ only in the error of the model, and recomputed every final binary layout on the fine grid (Methods).

The classical model over-predicts every one of its 13 lenses, by up to 0.10 in band-averaged focal intensity relative to an ideal lens (Fig.~\ref{fig:design}c,d). Its error always favors the design, as expected if the optimizer has found and exploited it. The learned grid errs slightly in the opposite direction, so that all 14 of its lenses perform at least as well on the fine grid as predicted. Their band averages agree with the prediction to within 0.02, even where the optimizer chose thinner layers and narrower features than the network had seen in training.

Because the classical model inflates its own predictions, it also misleads the choice between designs. For the lens of Fig.~\ref{fig:design}c it predicts 0.831 for its own design, while the learned model predicts 0.791 for its own, so a designer who trusted these numbers would choose the classical lens. On the fine grid the ranking reverses, with 0.806 for the learned lens against 0.758 for the classical one. In all 12 lens specifications designed on both models, the learned design is the better one, and this is not an accident of the starting point, since designs from other random starts form two groups that do not overlap (\suppfig{design}c).

\subsection*{Near fine-grid performance, 65 times faster}
How much would a designer still gain by optimizing on the fine grid itself? We designed the lens of Fig.~\ref{fig:design}a once more, directly on the dispersion-corrected \SI{20}{\nano\metre} grid, with the same parametrization and number of iterations, and evaluated the designs of all three models on this grid (Fig.~\ref{fig:design}e). The direct design reaches 0.721 in the objective, the soft minimum of the focal intensity over the band. Three designs from the learned grid, each from its own random start, reach 0.709 to 0.716. They come within 2\% of the direct design, even though that design is judged on its own grid. The 350 iterations that take 12~h on the \SI{20}{\nano\metre} grid are done in 11~min.

A cheap grid alone does not achieve this. An iteration on the classical model costs about as little as one on the learned grid, and this model promises an objective of 0.749, more than the direct design attains. On the \SI{20}{\nano\metre} grid, however, its three designs reach only 0.616 to 0.626. For 9\% more time per iteration, the network recovers nearly all of this loss.

\subsection*{Reliable designs show what limits a flat lens}
Designs that can be trusted also show what limits the device itself. The group delay that a lens requires grows in proportion to its diameter, whereas a stack of height $H$ can offer roughly $H\Delta n_g$, the difference in delay between vertical paths through solid SiN and solid silica. This estimate counts only paths that cross the stack once, so it can be exceeded. We allow a delay error of \SI{0.28}{\micro\metre}, which puts the two ends of the band a quarter cycle out of step. When the required delay is 1.27 times the estimate, nearly all the power leaving our 16-layer lenses meets this tolerance. When it is 1.95 times, in a lens \SI{30}{\micro\metre} across, only 37\% does (\suppnote{gd}). A larger achromatic aperture therefore requires a height that grows roughly in proportion to its diameter.

\section*{Discussion}
For a solver used in inverse design, being stable and being right are separate requirements, and our comparison shows that the first does not imply the second. A classical coarse model that conserves charge and energy, runs stably and returns exact gradients still misled the optimizer in every design, because its error was large enough to be worth exploiting, and reducing that error made the designs transfer to the fine grid. The preserved structure contributes something that accuracy on a test set cannot give, namely a guarantee that covers every structure the optimizer may propose. The accuracy, too, extends to materials and directions of incidence outside the training, because the metric is local and describes a cell rather than a device.

Three limits remain. The coarse grid must still sample the wave. At \SI{420}{\nano\metre}, where a wavelength in SiN spans little more than three cells, the error of the learned grid reaches 16.3\%, twice its average, and our lenses have their lowest focal intensity at the same wavelength. The random training structures had neither loss nor dispersion, but dispersion can be included where it matters, as we did for the SiN of the lenses (Methods). Finally, the coarse grid yields the fields that leave a device and not the near fields in its narrow gaps, although a first test suggests that these can be rebuilt from the coarse fields (\suppnote{recon}).

Our lenses have not been fabricated, and fabrication will add demands, among them alignment between 16 layers, oblique incidence and a strict minimum feature size. Each of these demands multiplies the number of simulations per design, and this is where a 65 times faster iteration is most valuable, because it makes optimizing for tolerance and field of view affordable.

Nothing in this construction is specific to light or to our network. Acoustic and linear elastic waves on staggered grids also separate an exact incidence operator from a metric that carries the material, which can be learned under the same conditions of symmetry, positivity and boundedness. Wherever an optimizer searches with a simulator, the guarantees can then come from the structure of the equations and the accuracy from data.

\section*{Methods}
\subsection*{Discretization}
Every grid is a uniform Yee lattice\cite{cpc_yee1966} with cell size $\Delta$ and time step $\Delta t$, periodic lateral boundaries, \SI{480}{\nano\metre} convolutional perfectly matched layers (CPML)\cite{cpc_roden2000} along $z$, and electric walls behind them. In the notation of discrete exterior calculus\cite{lh_bossavit1998,lh_teixeira1999}, one leapfrog step reads
\begin{equation}
\mathbf{e}^{n+1} = \mathbf{e}^{n} + \Delta t\, K\Big(C^{\mathsf T}\mathbf{h}^{n+1/2}-M\sum_q\mathbf j_q^{n+1/2}\Big),\qquad
\mathbf{h}^{n+3/2} = \mathbf{h}^{n+1/2} - \Delta t\, N\, C\,\mathbf{e}^{n+1},
\label{eq:leapfrog}
\end{equation}
where $\mathbf{e}$ and $\mathbf{h}$ hold the edge (electric) and face (magnetic) degrees of freedom, $C$ is the edge-to-face incidence matrix with entries $0$ and $\pm 1$, $K$ and $N$ are the discrete inverse permittivity and inverse permeability (Hodge) operators, and $\mathbf{j}_q$ are the Lorentz-pole currents. Auxiliary CPML variables act only on $z$ differences inside the absorbing layers. Because $C$ is exact on any grid and the composite incidence operators vanish, the discrete Gauss laws hold for any $K$ and $N$. Whenever $K$ and $N$ are symmetric and positive definite, the lossless interior conserves in continuous time the energy
\begin{equation}
\mathcal E=\tfrac12\,\mathbf e^{\mathsf T}K^{-1}\mathbf e+\tfrac12\,\mathbf h^{\mathsf T}N^{-1}\mathbf h ,\qquad \frac{d\mathcal E}{dt}=\mathbf e^{\mathsf T}C^{\mathsf T}\mathbf h-\mathbf h^{\mathsf T}C\mathbf e=0 .
\label{eq:energy}
\end{equation}
The leapfrog conserves a staggered form of $\mathcal E$ and is time reversible. This form stays positive, and the update is therefore stable, if $\Delta t^{2}\lambda_{\max}(N^{1/2}CKC^{\mathsf T}N^{1/2})/4 < 1$. With the stencils and the tensor cap described below, this condition is proven for every output of the network (\suppnote{spd}). None of these properties depends on how $K$ is obtained: any learned or fitted metric that is symmetric, positive definite and bounded inherits them, on any mesh whose incidence matrices are exact. In units of $\Delta$ and the vacuum speed of light, the \SI{60}{\nano\metre} grid uses $\Delta t = 0.42$ and the 20 and \SI{10}{\nano\metre} reference grids use $\Delta t = 0.45$. Memory is reported in binary units (GiB).

\subsection*{Layouts and observables}
The random structures are \SI{1.2}{\micro\metre} high on a \SI{1.8}{\micro\metre} period, between a silica substrate and a superstrate of air or of the low-index medium. Source and exit planes lie \SI{480}{\nano\metre} below and above the structure, and the fields are transformed over \SI{100}{\femto\second} with a cosine taper at 40 wavelengths from 410 to \SI{1700}{\nano\metre}, uniform in frequency. Each grid is normalized by its own reference run in uniform silica. Training targets the complex amplitudes of the transmitted diffraction orders of $E_x$ and $E_y$ that propagate in air, recovered exactly from the staggered samples after phase-correcting their grid offsets. The error of a model is defined as the relative $L_2$ distance of these propagating orders from the reference, evaluated per structure and per wavelength.

\subsection*{Dispersion-optimized operators and poles}
In a homogeneous medium, $K = \varepsilon_\infty^{-1}K_0$ and $N = N_0$, where each field component is filtered by the 25-point stencil $f(L) = 1 + c_0L_p + c_1(L_a+L_b) + c_2L_p^2 + c_3(L_a^2+L_b^2) + c_4L_p(L_a+L_b) + c_5L_aL_b$, with $L$ denoting minus the second difference, $p$ the edge direction or face normal, and $a,b$ the transverse directions. Stencils are zero-padded along $z$, forming principal submatrices of infinite Toeplitz operators whose spectra stay within the range of their symbols. We fit the twelve coefficients of $K_0$ and $N_0$ by minimizing the worst-case relative phase-velocity error over all propagation directions. The stencils of the \SI{60}{\nano\metre} grid are fitted jointly for eight media with indices from 1 to 3.5, for at least 3.5 cells per wavelength and vacuum wavelengths above \SI{410}{\nano\metre}, subject to $f_K\ge1$, $f_N>0$ and $3\Delta t^2\max f_K\max f_N\le0.98$ across the full Brillouin zone. Those of the reference grids are fitted for air, silica and SiN up to the wavenumber of \SI{400}{\nano\metre} in each medium, subject to $f_K \ge 1$, $f_N > 0$ and the stability bound of the stencils alone (\suppnote{disp}). A broadband device also depends on the dispersion of its material. The refractive index of SiN falls only from 2.09 to 2.04 between 420 and \SI{670}{\nano\metre}\cite{lh_luke2015}, yet this small change supplies about one-sixth of the group-index contrast with silica. Material dispersion of SiN is represented by a high-frequency permittivity $\varepsilon_\infty \ge 2$ and two lossless Lorentz poles fitted by least squares to the Sellmeier index\cite{lh_luke2015} through the discrete dispersion relation of each grid. The poles advance by explicit leapfrog and couple to the electric update through the symmetric stencil $M$ (\suppnote{poles}). Because $M$ is symmetric, the poles cannot add energy, and the medium remains passive. The proof of the stable time step does not include the poles (\suppnote{spd}).

\subsection*{Structure-preserving correction network}
Around each coarse node, the three edges leaving the node into octant $o$ share a symmetric $3\times 3$ tensor $T_o$ (\suppfig{yeecell}), and $K_{\mathrm{loc}} = \sum_o \tfrac18 P_o^{\mathsf T}T_oP_o$ accumulates these contributions over all eight octants\cite{lh_werner2013}. Writing $S^2$ and $O$ for the diagonal and off-diagonal parts of $K_{\mathrm{loc}}$, the electric operator is $K = SK_0S + O$; because $K_0 \succeq I$, it follows that $K \succeq K_{\mathrm{loc}} \succeq 0$ for every admissible set of octant tensors (\suppnote{spd}). The classical octant tensors use anisotropic subpixel smoothing for isotropic materials\cite{cpc_farjadpour2006,lh_kottke2008}. In each octant the effective permittivity is $\bar\varepsilon_o=\langle\varepsilon\rangle_o\,(I-\mathbf n\mathbf n^{\mathsf T})+\langle\varepsilon^{-1}\rangle_o^{-1}\,\mathbf n\mathbf n^{\mathsf T}$, the arithmetic mean parallel to the interface and the harmonic mean normal to it. The volume-weighted averages $\langle\cdot\rangle_o$ run over the octant's $2\times 2\times 2$ voxels, and $\mathbf n$ is the normalized gradient of the smoothed permittivity. Summed over the octants, this model averages the inverse permittivity along an interface that coincides with a plane of nodes, where the tangential field requires the mean permittivity. We remove this error by a congruence $AT_oA$, with the diagonal matrix $A$ that gives every edge the smoothed inverse permittivity of the \SI{60}{\nano\metre} cell centered on it.

The correction network is a three-dimensional convolutional neural network defined on the \SI{60}{\nano\metre} nodes. At each node it takes the logarithm of the permittivity on the $4\times4\times4$ surrounding voxels and the 48 classical octant entries, passes them through four residual $3\times3\times3$ layers of 64 channels with GELU activations\cite{lh_hendrycks2016}, and returns 48 corrections to the Cholesky factors of the eight octant tensors ($4.5\times10^5$ parameters). No index, wavelength, polarization or boundary condition enters. From the features of each node we subtract those that the same network gives for a uniform medium with the mean logarithmic permittivity of the node, before a linear output layer without bias, so that the correction is identically zero in uniform media. Every corrected tensor is scaled so that its largest eigenvalue does not exceed that of vacuum. Zero-initializing the output layer ensures that training starts exactly from the classical model.

\subsection*{Training through the solver}
Reference diffraction orders are computed by Richardson extrapolation\cite{lh_richardson1911}, $(4o_{10}-o_{20})/3$, from the dispersion-corrected 20 and \SI{10}{\nano\metre} grids (\suppnote{reference} and \suppfig{dispfit}b).

The network is trained on 168 random structures, among them three-dimensional random fields, multilayers, tapered and slanted patterns and lattices. The high index is drawn from 1.6 to 3.0 without the interval from 2.2 to 2.5, and the low index is that of air, of silica or a value up to 1.9. The illumination is a pulse of random linear polarization, to which 60\% of the samples add a wave of a random lateral order. The loss is the relative error of the diffraction orders that propagate in air, averaged over the wavelengths with at least 3.5 cells in the high-index medium and differentiated through all time steps with the exact discrete adjoint. Every iteration evaluates the network in a frame drawn at random from the 48 symmetries of the cube. We use Adam\cite{lh_kingma2015} with a cosine schedule for 4,000 iterations of four structures, which takes \gTrainMin{} minutes on one RTX 5080 GPU, and keep the weights of the last iteration. Training settings were chosen from the training loss and the unseen structures of Fig.~\ref{fig:accuracy}a, never from the unseen indices or silicon (\suppnote{gendata} and \supptab{accuracy}).

\subsection*{Comparison with a learned coarse permittivity}
Physics-enhanced deep surrogates\cite{lh_pestourie2023} (PEDS) also train a network through a coarse solver. The network generates one scalar permittivity per coarse cell, which is mixed with the cell average of the design, $w\,\varepsilon_{\mathrm{gen}}+(1-w)\langle\varepsilon\rangle$, with a learned weight $w$. We applied this method to our problem with the training structures, loss, optimizer, random frames, number of iterations and test sets described above. The original generator reads ten hole widths. Ours is a convolutional network that reads the same voxels as the correction network and has the same width, depth and number of parameters. Its coarse solver is our \SI{60}{\nano\metre} grid with the stencils $K_0$ and $N_0$, in which every edge takes the mean permittivity of its four cells. For each solver we chose the initial $w$ and the learning rate from four combinations by the error on unseen structures. A second version uses the standard Yee operators, as in the original work (\suppnote{peds}).

\subsection*{Oblique incidence and waveguides}
Bloch faces impose $\mathbf u(x+L)=\mathrm e^{\mathrm i\theta}\mathbf u(x)$ with an arbitrary phase on each lateral axis, applied to a pair of real fields. Absorbing lateral faces multiply $\mathbf e$ and $\mathbf h$ after each half step by a graded factor. Waveguide ports use full-vector modes of the cross-section on a \SI{20}{\nano\metre} lattice, and the mode amplitudes follow from the overlap of the exit field with each mode, normalized by the amplitude launched into the straight input guide. The network is applied unchanged in all of these settings (\suppnote{settings}). Applied one wavelength at a time, the network trained without dispersion also lowers the error of the dispersive SiN stacks, to \gSinPw\%. It lowers the error in all \gBlochN{} cases of oblique incidence that we tried, up to \SI{60}{\degree} (\suppfig{general}b). In a silicon S-bend the error falls from \gBendClassical\% to \gBendLearned\% (\suppfig{general}c). Where little is left to correct, the gain fades (\suppfig{general}a).

\subsection*{Adjoint and implementation}
The solver is implemented as fused CUDA kernels compiled at run time with NVRTC through CuPy\cite{lh_okuta2017} on PyTorch\cite{lh_paszke2019} arrays. Each forward step requires four to five kernels that evaluate circulations with CPML recursion, apply stencils to $S\mathbf{g}$ in registers, add octant couplings, sources, and exit-plane transforms, and advance the Lorentz poles. Octant couplings are stored as 12 edge-pair coefficients per node, and $64\times 2\times 2$ thread blocks span multiple node planes so $z$ neighbors of the 25-point stencils reside in L1 cache. The discrete adjoint executes the exact transpose of this update: the forward pass records fields on three planes on each side of the lossless interior, and the backward pass reconstructs interior fields backwards in time from the final state to drive the transposed kernels, as in the tiled adjoint of TorchFDTD\cite{lh_park2026} (\suppnote{adjoint}, \suppnote{kernels} and \supptab{exact}). The subpixel smoothing, the correction network, and their gradients are also fused kernels. Training on the random structures stores checkpoints of the forward fields instead, and this adjoint agrees with finite differences to about $10^{-10}$ in double precision, also with Bloch and absorbing faces. In single precision the complete chain from the design variables to the lens objective still agrees with finite differences. For D4-symmetric lenses under $x$-polarized normal incidence, solving one quarter of the cell with parity-signed mirror ghost cells cuts cost fourfold while leaving the kernels unchanged (\suppnote{dfour}). Devices too large for one GPU can be divided over several, and the divided solver reproduces the fields and gradients of the undivided one bit for bit (\suppnote{scale}).

\subsection*{Network for the SiN lenses}
For the lenses, we trained the network on SiN stacks alone and included the dispersion of the material. A stack of height $H$ is embedded in silica (refractive index 1.444) beneath a \SI{600}{\nano\metre} silica cladding and air, aligned to a grid whose nodes coincide with the corners of the \SI{20}{\nano\metre} voxels. A soft broadband plane source placed \SI{480}{\nano\metre} below the stack launches $x$-polarized normal incidence, and the tangential electric field on an exit plane \SI{480}{\nano\metre} above the cladding is Fourier transformed over \SI{130}{\femto\second} on every grid.

The solver is the one described above, with the poles of SiN and with stencils fitted for air, silica and SiN like those of the reference grids. With these stencils, too, the stability condition on $K$ and $N$ is proven for every output of the network. The proof does not include the poles, so we computed the largest eigenvalue of the complete scheme for each of the 27 lenses. It belongs to the air above the device and gives $\Delta t^2\lambda_{\max}/4=0.79$, below the limit of 1 (\suppnote{spd}). The octant tensors are evaluated at the \SI{540}{\nano\metre} permittivities, without the congruence. Since the poles carry the dispersion, $\bar\varepsilon_o$ is extrapolated linearly in the SiN permittivity from its \SI{540}{\nano\metre} value to $\varepsilon_\infty$ and then inverted to give $T_o$. The diagonal of the same derivative $\partial\bar\varepsilon_o/\partial\varepsilon_{\mathrm{SiN}}$, averaged over the octants that share an edge, sets the pole weight $W$ of that edge. The network also corrects the three pole weights of each node, which are capped at the bulk SiN coupling, and its correction is not tied to zero in uniform media.

Out of 480 computed SiN stacks, the 48 whose random seed is a multiple of ten are held out for validation (\suppnote{data}). Training minimizes the mean relative error of the propagating transmitted diffraction orders over 50 wavelengths from 410 to \SI{690}{\nano\metre}, applying random mirror symmetries (with matching order transformations) and a D4-equivariance penalty on the corrected solver inputs. It takes 4,000 steps of eight stacks with Adam\cite{lh_kingma2015} and a cosine schedule, \SI{2.5}{\hour} on four A100 GPUs. The total offline cost is roughly 14 GPU-hours for the reference data and 10 GPU-hours for training. On the held-out stacks the mean error is 8.3\%, compared with 20.4\% for the classical model and 13.0\% for the dispersion-corrected \SI{20}{\nano\metre} grid (\suppfig{sinaccuracy} and \supptab{sinaccuracy}).

\subsection*{Lens design}
Each $K$-layer stack consists of layers of equal thickness $H/K$, each parameterized by a latent field on one octant of the \SI{20}{\nano\metre} voxels and extended by D4 symmetry. Latent fields are smoothed by a Gaussian filter (standard deviation \SI{51}{\nano\metre}, giving a filter length of \SI{102}{\nano\metre}, which sets a length scale rather than a hard minimum width; \suppnote{lens}), passed through a sigmoid and a tanh projection whose sharpness $\beta$ increases from 2 to 4,096, and masked to a disk of diameter $D$ inside a periodic domain with \SI{2}{\micro\metre} margins. All lenses use NA 0.7 with $D = 10, 20, 25$, or \SI{30}{\micro\metre} and focal length $f = 1.02D/2$ measured from the top of the cladding. Propagating fields inside the aperture are carried to the focal plane by the Rayleigh--Sommerfeld integral of the first kind\cite{cpc_goodman2005}, modeling an isolated lens. The relative focal intensity $\eta_\lambda$ is the on-axis $E_x$ intensity normalized by that of an ideal lossless lens of the same aperture under the same integral. We maximize the soft-minimum objective $J = -\tau\log\sum_\lambda\exp(-\eta_\lambda/\tau)$ ($\tau = 0.02$) over 51 wavelengths from 420 to \SI{670}{\nano\metre} using Adam\cite{lh_kingma2015} for 350 iterations. The best binary iterate is re-evaluated on the design model and on the fine reference grid (the Richardson extrapolation of 20 and \SI{10}{\nano\metre} grids at $D = \SI{10}{\micro\metre}$, and the dispersion-corrected \SI{20}{\nano\metre} grid for larger apertures). Classical coarse designs use the same chain without the correction network, and the direct fine-grid baseline runs the same chain on the dispersion-corrected \SI{20}{\nano\metre} grid.

\subsection*{Lens metrics and group delay}
Focusing efficiency is defined as the scalar $|E_x|^2$ power within a radius of $1.5\lambda/\mathrm{NA}$ of the optical axis in the focal plane divided by the power incident on the aperture from silica, computed via the angular spectrum of the exit field (\suppnote{metrics}). The Strehl ratio compares the on-axis intensity per power within that radius against the ideal lens. Spot width is the full width at half maximum averaged over $x$ and $y$, and one depth of focus is $\lambda/\mathrm{NA}^2$. To extract group delay, the exit field is back-propagated to the top of the stack, and the phase of its ratio to an ideal converging spherical wave is unwrapped and fitted in frequency over \SI{0.3}{\micro\metre} pupil cells. We report the power-weighted rms of the delivered minus required delay about its mean, together with the maximum power fraction inside a window of $\pm\delta$ with a free common offset, where $\delta = \SI{0.28}{\micro\metre}$ corresponds to a $\pi/2$ phase error between the band edges (\suppnote{gd}). The analysis of the lenses with these measures is given in \suppnote{mech}, \suppnote{metrics} and \suppfig{focus}, \suppfig{layers} and \suppfig{aperture}; the designs are listed in \supptab{designs}, \suppnote{lens} and \suppfig{fields_lens}. The single-pass reference scale is $H\Delta n_g$, with band-averaged group-index contrast $\Delta n_g = 0.740$ between SiN and silica. For the 16-layer lens of Fig.~\ref{fig:design}a the spot width stays within 3\% of the diffraction limit $\lambda/2\mathrm{NA}$, and the focusing efficiency averages 0.82, where an ideal lossless lens reaches 0.87. A single layer of the same total height reaches a focal intensity of only 0.42, compared with 0.81 for 16 layers, and only 78\% of its power arrives within the tolerance. At NA 0.7 the estimate equals the required delay at $H\approx0.28D$. Because it can be exceeded, the 16-layer lenses stayed within the tolerance down to $H=0.19D$, about half the sag of $0.4D$ with which a curved glass lens provides the same delay. Correct delay is necessary for broadband focusing but not sufficient. The lenses of 10 and \SI{20}{\micro\metre} with $H=0.19D$ both meet the tolerance, yet the focal intensity drops from 0.81 to 0.65, and we have not separated the causes of this loss.

\subsection*{Benchmarks}
All GPU timings in Fig.~\ref{fig:cost} were measured on a dedicated NVIDIA RTX PRO 6000 Blackwell Server Edition GPU with \SI{96}{\giga\byte} of memory. TorchFDTD ran its fastest forward-only CUDA path on a uniform non-dispersive SiN layer, and FDTDX 0.6.3 ran a uniform layer with Lorentz poles, both using 3,409 time steps rather than our 4,330 (\suppnote{bench}). A forward run of the learned grid is 17 times faster than this path of TorchFDTD\cite{lh_park2026} on a \SI{20}{\nano\metre} grid and 90 times faster than FDTDX\cite{cpc_mahlau2026joss} (\supptab{bench}). Design times are the number of iterations times the time of one iteration on this GPU, without the evaluation of the binary layout every ten iterations. With this evaluation, the complete job of the learned lens of Fig.~\ref{fig:design}a took 16~min on a data-center GPU. The direct design on the \SI{20}{\nano\metre} grid was run on a slower GPU.

\subsection*{Use of generative AI}
Generative AI tools (Anthropic Claude Opus and OpenAI GPT) assisted with code implementation, test generation, benchmark scripting, analysis scripts, figure scripts and drafting of this manuscript. All code was checked by the numerical validation reported here, and the authors reviewed the code and the text and take full responsibility for the content of the publication.

\subsection*{Data availability}
The reference transmitted diffraction orders of the training and test structures, the trained correction networks, the lens layouts, their exit fields and the source data of every figure are archived on Zenodo (\datadoi).

\subsection*{Code availability}
TorchFDTD is available at \url{https://github.com/hyoseokp/TorchFDTD} under the MIT license (ref.~\citen{torchfdtdsoftware}). SPLG-FDTD with its CUDA kernels and discrete adjoint, and the scripts for the SiN lenses, the random dielectric structures, the waveguides and the comparison with PEDS, are available at \url{https://github.com/hyoseokp/SPLG-FDTD} under the MIT license. The version used in this paper (v1.0.0) is archived with the data on Zenodo (\datadoi).

\subsection*{Author contributions}
H.P. conceived the study, developed the learned solver and its adjoint, trained the correction network, ran the designs, validations and cost measurements, analyzed the data, prepared the figures and wrote the manuscript. Y.P. supervised the work and edited the manuscript.

\subsection*{Competing interests}
The authors declare no competing interests.

\bibliographystyle{unsrt}
\bibliography{refs}

\begin{thebibliography}{10}

\bibitem{cpc_jensen2011}
Jakob~S. Jensen and Ole Sigmund.
\newblock Topology optimization for nano-photonics.
\newblock {\em Laser \& Photonics Reviews}, 5(2):308--321, 2011.

\bibitem{cpc_molesky2018}
Sean Molesky, Zin Lin, Alexander~Y. Piggott, Weiliang Jin, Jelena
  Vu\v{c}kovi\'{c}, and Alejandro~W. Rodriguez.
\newblock Inverse design in nanophotonics.
\newblock {\em Nature Photonics}, 12:659--670, 2018.

\bibitem{ncs_christiansen2021}
Rasmus~E. Christiansen and Ole Sigmund.
\newblock Inverse design in photonics by topology optimization: tutorial.
\newblock {\em Journal of the Optical Society of America B}, 38:496, 2021.

\bibitem{lh_park2026spectra}
Hyoseok Park.
\newblock {SPECTRA-RCWA}: A spectral propagation engine for coupled-wave theory
  with recursive admittance.
\newblock arXiv:2611.30305, 2026.

\bibitem{cpc_yee1966}
Kane~S. Yee.
\newblock Numerical solution of initial boundary value problems involving
  {Maxwell's} equations in isotropic media.
\newblock {\em IEEE Transactions on Antennas and Propagation}, 14(3):302--307,
  1966.

\bibitem{lh_taflove2005}
Allen Taflove and Susan~C. Hagness.
\newblock {\em Computational Electrodynamics: The Finite-Difference Time-Domain
  Method}.
\newblock Artech House, 3rd edition, 2005.

\bibitem{lh_caunt2021}
Edward Caunt.
\newblock Spatially-optimized finite-difference schemes for numerical
  dispersion suppression in seismic applications.
\newblock arXiv:2107.13525, 2021.

\bibitem{cpc_farjadpour2006}
Ardavan Farjadpour, David Roundy, Alejandro Rodriguez, Mihai Ibanescu, Peter
  Bermel, John~D. Joannopoulos, Steven~G. Johnson, and Geoffrey~W. Burr.
\newblock Improving accuracy by subpixel smoothing in the finite-difference
  time domain.
\newblock {\em Optics Letters}, 31(20):2972--2974, 2006.

\bibitem{lh_kottke2008}
Chris Kottke, Ardavan Farjadpour, and Steven~G. Johnson.
\newblock Perturbation theory for anisotropic dielectric interfaces, and
  application to subpixel smoothing of discretized numerical methods.
\newblock {\em Physical Review E}, 77:036611, 2008.

\bibitem{lh_werner2013}
Gregory~R. Werner, Carl~A. Bauer, and John~R. Cary.
\newblock A more accurate, stable, {FDTD} algorithm for electromagnetics in
  anisotropic dielectrics.
\newblock arXiv:1212.4857, 2012.

\bibitem{lh_raissi2019}
Maziar Raissi, Paris Perdikaris, and George~E. Karniadakis.
\newblock Physics-informed neural networks: a deep learning framework for
  solving forward and inverse problems involving nonlinear partial differential
  equations.
\newblock {\em Journal of Computational Physics}, 378:686--707, 2019.

\bibitem{lh_lu2021}
Lu~Lu, Pengzhan Jin, Guofei Pang, Zhongqiang Zhang, and George~Em Karniadakis.
\newblock Learning nonlinear operators via {DeepONet} based on the universal
  approximation theorem of operators.
\newblock {\em Nature Machine Intelligence}, 3:218--229, 2021.

\bibitem{lh_li2021fno}
Zongyi Li, Nikola Kovachki, Kamyar Azizzadenesheli, Burigede Liu, Kaushik
  Bhattacharya, Andrew Stuart, and Anima Anandkumar.
\newblock Fourier neural operator for parametric partial differential
  equations.
\newblock In {\em International Conference on Learning Representations}, 2021.

\bibitem{lh_lilja2026}
Viktor~A. Lilja, Khosro Zangeneh~Kamali, Mikael K{\"a}ll, and Philippe Tassin.
\newblock Deep learning enables large-scale inverse design of free-form
  metasurfaces.
\newblock arXiv:2610.05021, 2026.

\bibitem{lh_lee2026}
Dex~Doksoo Lee, Jehyeon Shin, Yue Yu, Sunkyu Yu, Junsuk Rho, and Wei Chen.
\newblock Learning nonlocal interactions in large-scale heterogeneous
  metamaterials through scientific machine learning.
\newblock arXiv:2610.41887, 2026.

\bibitem{lh_xu2025}
Borui Xu, Jingzhu Shao, Xiangyu Zhao, Haishan Xu, Yudong Tian, et~al.
\newblock Deep-learning-enabled inverse design of large-scale metasurfaces with
  full-wave accuracy.
\newblock arXiv:2512.12625, 2025.

\bibitem{lh_park2026router}
Hyoseok Park, Samuel Kim, Duk-Yong Choi, Yeonsang Park, and Myungjae Lee.
\newblock Metasurface color routers inverse-designed with a
  deep-learning-accelerated genetic algorithm for high-efficiency imaging.
\newblock {\em Reports on Progress in Physics}, 89(9):097901, 2026.

\bibitem{lh_pestourie2023}
Rapha{\"e}l Pestourie, Youssef Mroueh, Chris Rackauckas, Payel Das, and
  Steven~G. Johnson.
\newblock Physics-enhanced deep surrogates for partial differential equations.
\newblock {\em Nature Machine Intelligence}, 5:1458--1465, 2023.

\bibitem{lh_barsinai2019}
Yohai Bar-Sinai, Stephan Hoyer, Jason Hickey, and Michael~P. Brenner.
\newblock Learning data-driven discretizations for partial differential
  equations.
\newblock {\em Proceedings of the National Academy of Sciences},
  116(31):15344--15349, 2019.

\bibitem{lh_kochkov2021}
Dmitrii Kochkov, Jamie~A. Smith, Ayya Alieva, Qing Wang, Michael~P. Brenner,
  and Stephan Hoyer.
\newblock Machine learning--accelerated computational fluid dynamics.
\newblock {\em Proceedings of the National Academy of Sciences},
  118(21):e2101784118, 2021.

\bibitem{lh_um2020}
Kiwon Um, Robert Brand, Yun Fei, Philipp Holl, and Nils Thuerey.
\newblock Solver-in-the-loop: learning from differentiable physics to interact
  with iterative {PDE}-solvers.
\newblock In {\em Advances in Neural Information Processing Systems 33}, 2020.

\bibitem{lh_kochkov2024}
Dmitrii Kochkov, Janni Yuval, Ian Langmore, Peter Norgaard, Jamie Smith,
  Griffin Mooers, et~al.
\newblock Neural general circulation models for weather and climate.
\newblock {\em Nature}, 632:1060--1066, 2024.

\bibitem{lh_mao2024}
Chenkai Mao, Robert Lupoiu, Tianxiang Dai, Mingkun Chen, and Jonathan~A. Fan.
\newblock Towards general neural surrogate solvers with specialized neural
  accelerators.
\newblock In {\em Proceedings of the 41st International Conference on Machine
  Learning}, 2024.

\bibitem{lh_mao2025}
Chenkai Mao and Jonathan~A. Fan.
\newblock Accurate and scalable deep {M}axwell solvers using multilevel
  iterative methods.
\newblock arXiv:2509.03622, 2025.

\bibitem{lh_bossavit1998}
Alain Bossavit.
\newblock {\em Computational Electromagnetism: Variational Formulations,
  Complementarity, Edge Elements}.
\newblock Academic Press, 1998.

\bibitem{lh_teixeira1999}
Fernando~L. Teixeira and Weng~C. Chew.
\newblock Lattice electromagnetic theory from a topological viewpoint.
\newblock {\em Journal of Mathematical Physics}, 40(1):169--187, 1999.

\bibitem{lh_trask2020}
Nathaniel Trask, Andy Huang, and Xiaozhe Hu.
\newblock Enforcing exact physics in scientific machine learning: a data-driven
  exterior calculus on graphs.
\newblock arXiv:2012.11799, 2020.

\bibitem{lh_zheng2026}
Dongzhe Zheng and Christine Allen-Blanchette.
\newblock Learning discrete {R}iemannian metrics for physical fields with
  cochain-frame equivariance.
\newblock arXiv:2608.14556, 2026.

\bibitem{ncs_presutti2020}
Federico Presutti and Francesco Monticone.
\newblock Focusing on bandwidth: achromatic metalens limits.
\newblock {\em Optica}, 7:624, 2020.

\bibitem{ncs_engelberg2021}
Jacob Engelberg and Uriel Levy.
\newblock Achromatic flat lens performance limits.
\newblock {\em Optica}, 8:834, 2021.

\bibitem{ncs_chen2018}
Wei~Ting Chen, Alexander~Y. Zhu, Vyshakh Sanjeev, Mohammadreza Khorasaninejad,
  Zhujun Shi, Eric Lee, and Federico Capasso.
\newblock A broadband achromatic metalens for focusing and imaging in the
  visible.
\newblock {\em Nature Nanotechnology}, 13:220--226, 2018.

\bibitem{ncs_wang2018}
Shuming Wang, Pin~Chieh Wu, Vin-Cent Su, Yi-Chieh Lai, Mu-Ku Chen, Hsin~Yu Kuo,
  Bo~Han Chen, Yu~Han Chen, Tzu-Ting Huang, Jung-Hsi Wang, Ray-Ming Lin,
  Chieh-Hsiung Kuan, Tao Li, Zhenlin Wang, Shining Zhu, and Din~Ping Tsai.
\newblock A broadband achromatic metalens in the visible.
\newblock {\em Nature Nanotechnology}, 13:227--232, 2018.

\bibitem{ncs_shrestha2018}
Sajan Shrestha, Adam~C. Overvig, Ming Lu, Aaron Stein, and Nanfang Yu.
\newblock Broadband achromatic dielectric metalenses.
\newblock {\em Light: Science \& Applications}, 7:85, 2018.

\bibitem{ncs_chen2023disp}
Wei~Ting Chen, Joon-Suh Park, Justin Marchioni, Sophia Millay, Kerolos M.~A.
  Yousef, and Federico Capasso.
\newblock Dispersion-engineered metasurfaces reaching broadband 90\% relative
  diffraction efficiency.
\newblock {\em Nature Communications}, 14:2544, 2023.

\bibitem{lh_lin2018}
Zin Lin, Benedikt Groever, Federico Capasso, Alejandro~W. Rodriguez, and Marko
  Lon{\v{c}}ar.
\newblock Topology-optimized multilayered metaoptics.
\newblock {\em Physical Review Applied}, 9:044030, 2018.

\bibitem{ncs_chung2020}
Haejun Chung and Owen~D. Miller.
\newblock High-{NA} achromatic metalenses by inverse design.
\newblock {\em Optics Express}, 28:6945, 2020.

\bibitem{lh_pan2023}
Cheng-Feng Pan, Hao Wang, Hongtao Wang, Parvathi Nair~S, Qifeng Ruan, Simon
  Wredh, Yujie Ke, John You~En Chan, Wang Zhang, Cheng-Wei Qiu, and Joel K.~W.
  Yang.
\newblock 3{D}-printed multilayer structures for high--numerical aperture
  achromatic metalenses.
\newblock {\em Science Advances}, 9(51):eadj9262, 2023.

\bibitem{lh_ronneberger2015}
Olaf Ronneberger, Philipp Fischer, and Thomas Brox.
\newblock {U-Net}: convolutional networks for biomedical image segmentation.
\newblock In {\em Medical Image Computing and Computer-Assisted Intervention --
  MICCAI 2015}, volume 9351 of {\em Lecture Notes in Computer Science}, pages
  234--241. Springer, 2015.

\bibitem{cpc_roden2000}
J.~Alan Roden and Stephen~D. Gedney.
\newblock Convolution {PML} ({CPML}): An efficient {FDTD} implementation of the
  {CFS-PML} for arbitrary media.
\newblock {\em Microwave and Optical Technology Letters}, 27(5):334--339, 2000.

\bibitem{lh_luke2015}
Kevin Luke, Yoshitomo Okawachi, Michael R.~E. Lamont, Alexander~L. Gaeta, and
  Michal Lipson.
\newblock Broadband mid-infrared frequency comb generation in a {Si$_3$N$_4$}
  microresonator.
\newblock {\em Optics Letters}, 40(21):4823--4826, 2015.

\bibitem{lh_hendrycks2016}
Dan Hendrycks and Kevin Gimpel.
\newblock Gaussian error linear units ({GELUs}).
\newblock {\em arXiv:1606.08415}, 2016.

\bibitem{lh_richardson1911}
Lewis~F. Richardson.
\newblock The approximate arithmetical solution by finite differences of
  physical problems involving differential equations, with an application to
  the stresses in a masonry dam.
\newblock {\em Philosophical Transactions of the Royal Society of London A},
  210:307--357, 1911.

\bibitem{lh_kingma2015}
Diederik~P. Kingma and Jimmy Ba.
\newblock Adam: a method for stochastic optimization.
\newblock In {\em International Conference on Learning Representations}, 2015.

\bibitem{lh_okuta2017}
Ryosuke Okuta, Yuya Unno, Daisuke Nishino, Shohei Hido, and Crissman Loomis.
\newblock {CuPy}: a {NumPy}-compatible library for {NVIDIA GPU} calculations.
\newblock In {\em Workshop on Machine Learning Systems (LearningSys), Neural
  Information Processing Systems}, 2017.

\bibitem{lh_paszke2019}
Adam Paszke et~al.
\newblock {PyTorch}: an imperative style, high-performance deep learning
  library.
\newblock In {\em Advances in Neural Information Processing Systems},
  volume~32, 2019.

\bibitem{lh_park2026}
Hyoseok Park and Yeonsang Park.
\newblock Inverse design of large-scale freeform meta-optics by breaking the
  memory wall of full-wave simulation.
\newblock arXiv:2609.30039, 2026.

\bibitem{cpc_goodman2005}
Joseph~W. Goodman.
\newblock {\em Introduction to Fourier Optics}.
\newblock Roberts and Company Publishers, 3 edition, 2005.

\bibitem{cpc_mahlau2026joss}
Yannik Mahlau, Frederik Schubert, Lukas Berg, and Bodo Rosenhahn.
\newblock {FDTDX}: High-performance open-source {FDTD} simulation with
  automatic differentiation.
\newblock {\em Journal of Open Source Software}, 11(117):8912, 2026.

\bibitem{torchfdtdsoftware}
Hyoseok Park.
\newblock {TorchFDTD} (software), version 1.1.6.
\newblock Zenodo, \url{https://doi.org/10.5281/zenodo.23189322} (all versions:
  \url{https://doi.org/10.5281/zenodo.22928834}), 2026.

\end{thebibliography}

\clearpage


\section*{Supplementary material}

# Supplementary Information for
# Structure-preserving learned Maxwell solvers for three-dimensional inverse design


Hyoseok Park and Yeonsang Park

Department of Physics, Chungnam National University, Daejeon, Republic of Korea


Supplementary Table 1 lists the symbols of Methods and of these notes with their units.

## Supplementary Note 1 Dispersion of nonlocal Hodge operators

For a translation-invariant scheme on the cubic Yee lattice (cell 1, $c = 1$), the edge and face symbols of the incidence matrix are $\hat{C}(\mathbf{k}) = i\,[\sigma]_\times$ with $\sigma_d = 2\sin(k_d/2)$, and the two transverse branches of the dispersion relation are

$$\frac{4}{\Delta t^2}\sin^2\frac{\omega\Delta t}{2} = \lambda_{1,2}\left(\hat{N}^{1/2}\hat{C}\hat{K}\hat{C}^\dagger\hat{N}^{1/2}\right). \tag{S1}$$

For the diagonal operators of the Yee scheme, $\hat{K} = \hat{N} = I$ and $\lambda_{1,2} = \sum_d \sigma_d^2$. We considered three classes of nonlocal operators with stencils of radius 2. Class (i) is a scalar filter $f(s_x, s_y, s_z)$ applied to every electric component, $s_d = \sigma_d^2$, for which $\lambda_{1,2} = f\sum_d s_d$. Class (ii) uses component-dependent filters on the edges only, $\hat{K} = \mathrm{diag}(f(s_x; s_y, s_z), f(s_y; s_z, s_x), f(s_z; s_x, s_y))$ with $f(s_p; s_a, s_b) = 1 + c_0 s_p + c_1(s_a + s_b) + c_2 s_p^2 + c_3(s_a^2 + s_b^2) + c_4 s_p(s_a + s_b) + c_5 s_a s_b$, and $\hat{N} = I$. Class (iii) uses component-dependent filters on both edges and faces. Supplementary Table 2 lists the number of cells per wavelength each class needs for a given largest phase-velocity error over all directions, from minimax fits with positivity and the stability bound imposed on the whole Brillouin zone. In two dimensions a nonlocal $K$ alone corrects the dispersion of transverse-electric waves, because each in-plane component is differenced along one direction only. In three dimensions each component is differenced along two directions, and only class (iii) reaches errors below $10^{-3}$ at 3.5 to 4 cells per wavelength.

The 60 nm grid uses one class-(iii) pair fitted jointly for eight media with indices 1, 1.2, 1.444, 1.75, 2, 2.5, 3 and 3.5, for at least 3.5 cells per wavelength in the medium and vacuum wavelengths above 410 nm, at $\Delta t = 0.42$. The fit is constrained over the whole Brillouin zone by $f_K \geq 1$, $f_N > 0$ and $3\Delta t^2 \max f_K \max f_N \leq 0.98$, which makes the time step stable for every output of the network (Supplementary Note 2). The largest phase-velocity error is 0.36% in these eight media and 0.38% over all indices between 1 and 3.5, compared with 13% for the diagonal operators (main text Fig. 2).

The SiN lenses (main text Methods) use another class-(iii) pair, fitted jointly for air, silica and the largest SiN index of the band ($n = 2.1$), up to the wavenumber of 400 nm in each medium, with $f_K \geq 1$ and $f_N > 0$ on the whole Brillouin zone and the stability bound at $\Delta t = 0.42$. Its coefficients are listed in Supplementary Table 3, with $\min f_K = 0.99995$, $\min f_N = 0.74$ and $\Delta t^2\lambda_{\max}/4 = 0.79$ for the operators alone, below the stability limit of 1. The time step 0.42 was chosen over 0.50 because it gives a largest phase-velocity error of $3.7 \times 10^{-3}$ instead of $8.7 \times 10^{-3}$ in the fit. Evaluated over 420–670 nm, the largest error is $3.3 \times 10^{-3}$ in air, $2.2 \times 10^{-3}$ in silica and $2.2 \times 10^{-3}$ in SiN, compared with $2.8 \times 10^{-2}$, $6.4 \times 10^{-2}$ and $1.4 \times 10^{-1}$ for the diagonal operators (Supplementary Fig. 1).

The reference grids at 20 and 10 nm use their own pairs at $\Delta t = 0.45$, which reduce the

**Supplementary Table 1: Symbols.** Symbols of Methods and of the Supplementary Notes, with their meaning and unit. Grid quantities are in units of the cell $\Delta$ and of $\Delta/c$ unless a unit is given.

| Symbol | Meaning | Unit |
| --- | --- | --- |
| $\Delta$ | Cell size of a grid (60, 20 or 10 nm) | nm |
| $\Delta t$ | Time step (0.42 on the 60 nm grid, 0.45 on the reference grids) | $\Delta/c$ |
| $\mathbf{e}$, $\mathbf{h}$ | Electric (edge) and magnetic (face) degrees of freedom | – |
| $C$ | Edge-to-face incidence matrix, entries $0, \pm 1$ | – |
| $K$, $N$ | Inverse permittivity and inverse permeability (Hodge) operators | – |
| $K_0$, $N_0$, $M$ | Dispersion-optimized stencils (radius 2) of $K$, $N$ and of the pole coupling | – |
| $T_o$ | Octant tensor of a node, symmetric $3 \times 3$, octant $o = b_x + 2b_y + 4b_z$ | – |
| $K_{\mathrm{loc}}$ | Sum of the octant tensors of all nodes over their edges | – |
| $S$, $O$ | Square root of the diagonal and off-diagonal part of $K_{\mathrm{loc}}$ | – |
| $\varepsilon_\infty$, $S_q$, $\omega_q$ | High-frequency permittivity, strength and resonance of pole $q$ | – |
| $W$ | Pole weight of an edge (fraction of SiN) | – |
| $\mathbf{p}_q$, $\mathbf{j}_q$ | Polarization and current of pole $q$ on the edges | – |
| $\rho$ | Material density of a 20 nm voxel (1, SiN) | – |
| $\lambda$ | Vacuum wavelength | nm |
| $D$, $f$, $H$ | Lens diameter, focal length and height of the SiN stack | $\mu$m |
| $L$ | Width of the periodic domain | $\mu$m |
| $J$ | Design objective | – |
| $\eta_\lambda$ | Focal intensity relative to an ideal lossless lens | – |
| $L_{\mathrm{req}}$, $L_{\mathrm{del}}$ | Required and delivered group delay times $c$, relative to the lens center | $\mu$m |
| $L_{\mathrm{max}}$ | Single-pass estimate $H\Delta n_g$, with $\Delta n_g = 0.740$ | $\mu$m |

**Supplementary Table 2: Cells per wavelength needed for a given largest relative phase-velocity error.** Silicon nitride ($n = 2$), $\Delta t = 0.42$ in vacuum units, minimax fits over all propagation directions by sequential linear programming. Ranges, neighboring values of the tested numbers of cells per wavelength.

| | $10^{-2}$ | $10^{-3}$ | $10^{-4}$ |
| --- | --- | --- | --- |
| Yee (diagonal $K$, $N$) | 12.6 | 39.7 | 126 |
| (i) scalar filter on edges, degree 2 | 3.0–3.5 | 12–15 | 60–80 |
| (i) scalar filter on edges, degree 3 | $\leq 2.5$ | 10–12 | 60–80 |
| (ii) component filters on edges | 2.5–3.0 | 10–12 | 40–60 |
| (iii) component filters on edges and faces | $\leq 2.5$ | 3.5–4.0 | 5–6 |

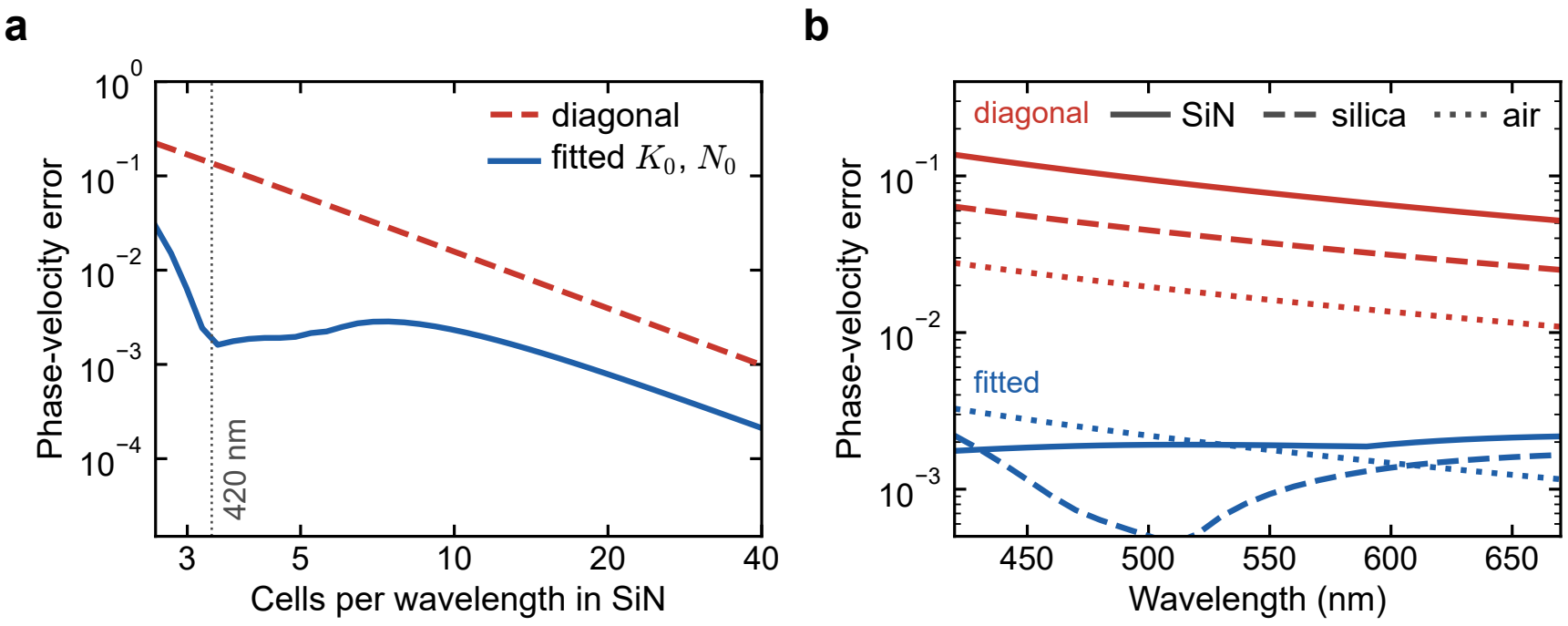


**Supplementary Fig. 1: Stencils used for the SiN lenses.** (a) Largest phase-velocity error over all propagation directions against the number of cells per wavelength in SiN, for the diagonal (Yee) operators and the dispersion-optimized operators $K_0$, $N_0$ used for the SiN lenses on the 60 nm grid. Dotted line, 420 nm in SiN on this grid. (b) The largest phase-velocity error over 420–670 nm in SiN, silica and air.

**Supplementary Table 3: Stencil coefficients.** Coefficients $c_0, \ldots, c_5$ of the filters $f(L)$ of each grid (Methods).

| Stencil | $c_0$ | $c_1$ | $c_2$ | $c_3$ | $c_4$ | $c_5$ |
| --- | ---: | ---: | ---: | ---: | ---: | ---: |
| $K_0$, 60 nm, general | −0.00000 | 0.06833 | 0.00000 | 0.00145 | 0.00000 | −0.01854 |
| $N_0$, 60 nm, general | −0.06957 | −0.00357 | 0.02291 | 0.02018 | −0.00029 | −0.01674 |
| $K_0$, 60 nm, SiN | −0.00133 | 0.06048 | 0.00875 | 0.01921 | −0.00429 | −0.00882 |
| $N_0$, 60 nm, SiN | −0.06393 | 0.00183 | −0.00043 | 0.00499 | 0.00123 | −0.01157 |
| $M$, 60 nm, SiN | 0.00062 | −0.03235 | −0.00404 | −0.00518 | 0.00202 | 0.00705 |
| $K_0$, 20 nm | 0.00218 | 0.02319 | −0.00054 | 0.00334 | −0.00183 | −0.00087 |
| $N_0$, 20 nm | 0.00213 | 0.02319 | −0.00087 | 0.00333 | −0.00183 | −0.00087 |
| $M$, 20 nm | −0.00109 | −0.01160 | 0.00027 | −0.00144 | 0.00094 | 0.00084 |
| $K_0$, 10 nm | 0.00219 | 0.02341 | −0.00016 | 0.00102 | −0.00025 | −0.00016 |
| $N_0$, 10 nm | 0.00218 | 0.02341 | −0.00016 | 0.00102 | −0.00014 | −0.00016 |
| $M$, 10 nm | −0.00109 | −0.01170 | 0.00008 | −0.00030 | 0.00016 | 0.00049 |

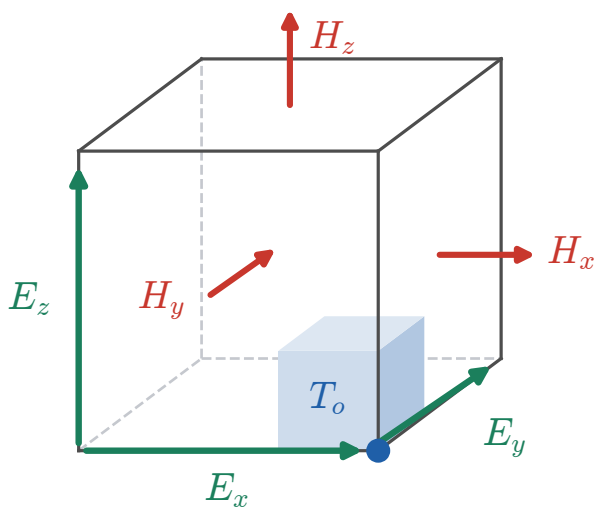


**Supplementary Fig. 2: Yee cell and octant tensor.** The electric field $\mathbf{E}$ lies on the edges and the magnetic field $\mathbf{H}$ on the faces. Each of the eight octants around a node (dot) carries one tensor $T_o$, which acts on the three edges that leave the node into this octant (shaded).

largest phase-velocity error in SiN from $1.7 \times 10^{-2}$ to $7.1 \times 10^{-3}$ at 20 nm and from $4.3 \times 10^{-3}$ to $1.8 \times 10^{-3}$ at 10 nm.

## Supplementary Note 2 Positive definiteness and stability for every output

Let $K_{\mathrm{loc}} = \sum_o \frac{1}{8} P_o^{\mathsf{T}} T_o P_o$ with symmetric positive semidefinite octant tensors $T_o$, where $P_o$ selects the three edges that leave a node into octant $o$ (Supplementary Fig. 2). Let $S^2$ be the diagonal of $K_{\mathrm{loc}}$ and $O = K_{\mathrm{loc}} - S^2$. Because $K_0$ is a principal submatrix of a Toeplitz operator whose symbol is at least 1 up to the tolerance of the fit, $K_0 \succeq I$, hence $SK_0S \succeq S^2$ and $K = SK_0S + O \succeq K_{\mathrm{loc}} \succeq 0$. $K$ is symmetric because $K_0$ and $O$ are, and it is positive definite whenever every edge has a positive diagonal. The magnetic operator $N_0$ is a principal submatrix of a Toeplitz operator with a positive symbol and therefore positive definite.

The correction network cannot leave this set. It returns corrections of the Cholesky factors of the eight octant tensors of a node, so every corrected tensor is positive definite, and it scales each tensor so that its largest eigenvalue does not exceed that of vacuum, $0 \prec T_o \preceq I$.

**Bounds on $K$.** Every edge belongs to eight triplets of a node and an octant, four at each end, so $\sum_o \frac{1}{8} P_o^{\mathsf{T}} P_o = I$ and therefore $0 \prec K_{\mathrm{loc}} \preceq I$. Its diagonal then satisfies $0 \prec S^2 \preceq I$, and

$$K = SK_0S + O = K_{\mathrm{loc}} + S(K_0 - I)S. \tag{S2}$$

$K_0$ is a convolution with the real symbol $f_K$, and $1 \le f_K \le \max f_K$. Its spectrum lies in the same interval on an infinite or periodic lattice, with Bloch faces, where the symbol is sampled at shifted wavevectors, and after truncation along $z$, which gives a principal submatrix. Hence $0 \preceq S(K_0 - I)S \preceq (\max f_K - 1)I$ and $0 \prec K \preceq (\max f_K)\, I$.

**Time step.** Eliminating $\mathbf{e}$ from the leapfrog step gives

$$\mathbf{h}^{n+3/2} - 2\mathbf{h}^{n+1/2} + \mathbf{h}^{n-1/2} = -\Delta t^2 N_0 C K C^{\mathsf{T}} \mathbf{h}^{n+1/2}, \tag{S3}$$

whose operator is similar to the symmetric positive semidefinite matrix $N_0^{1/2} C K C^{\mathsf{T}} N_0^{1/2}$. The scheme is stable if the largest eigenvalue $\lambda_{\max}$ of this matrix satisfies $\Delta t^2 \lambda_{\max}/4 < 1$. Because $K \preceq (\max f_K)\, I$, $\lambda_{\max}$ is at most $\max f_K$ times the largest eigenvalue of $N_0^{1/2} C C^{\mathsf{T}} N_0^{1/2}$, or equally of $C^{\mathsf{T}} N_0 C$. The latter is a convolution, and conducting planes reduce it to a principal submatrix, so its spectrum is bounded by that of its symbol. The scheme is therefore stable if

$$\frac{\Delta t^2}{4} \, \max f_K \, \max_{\mathbf{k}} \lambda_{\max}\!\left( \hat{N}_0^{1/2} \hat{C} \hat{C}^{\dagger} \hat{N}_0^{1/2} \right) < 1. \tag{S4}$$

Since $\|\hat{C}\|^2 \le 12$, the left side is at most $3\Delta t^2 \max f_K \max f_N$, the quantity that we constrained in the fit. For our stencils both are 0.98. No step refers to the contrast of the medium, so the result covers silicon and any other index above one. In a numerical test, random outputs of growing size and white-noise tensors in random structures of index up to 3.6, with periodic and Bloch faces, gave $\Delta t^2 \lambda_{\max}/4$ of at most 0.46, and the field norm did not grow over 60,000 steps.

**Scope.** The proof covers the lossless, nondispersive scheme with periodic, Bloch or perfectly conducting faces. The absorbing layers are outside it. In a periodic structure, the evanescent tail of a guided mode reaches the conducting plane behind the layer and can return with a phase that slowly amplifies the mode. The standard Yee scheme shows the same effect. We continued the simulations of four test structures for 60,000 steps beyond the 1,190 of the training. The classical and the learned fields did not grow again, whereas those of the standard Yee grid did in three of the four structures.

**SiN lenses.** The stencils used for the SiN lenses give 0.793 for the left side of (S4), so the bound on the time step holds for every output here as well. It is almost attained, because vacuum alone gives 0.792. Taking $N_0$ and $C$ together matters for these stencils. The separate maxima give $3\Delta t^2 \max f_K \max f_N = 1.126$, but $f_N$ is largest at $(0, 0, \pi)$ and has dropped to 0.77 at $(\pi, \pi, \pi)$, where the curl is largest. The symbol $f_K$ falls below 1 by at most $5.1 \times 10^{-5}$, so $K$ is positive definite if every octant tensor satisfies $T_o \succeq 10^{-4} \operatorname{diag}(T_o)$. In the structures examined below this factor is at least 0.5 instead of $10^{-4}$.

The bound does not include the Lorentz poles of SiN (Supplementary Note 3). With them, the leapfrog advances $(\mathbf{e}, \mathbf{p}_q)$ and $(\mathbf{h}, \mathbf{j}_q)$ in turn, and the matrix that decides stability becomes

$$G K G^{\mathsf{T}} + \begin{pmatrix} 0 & 0 \\ 0 & \omega_q^2 \end{pmatrix}, \qquad G = \begin{pmatrix} N_0^{1/2} C \\ -(S_q W)^{1/2} M \end{pmatrix}, \tag{S5}$$

with one lower block for each pole. The caps on the tensors and on the pole weights do not bound its largest eigenvalue below the limit for every conceivable output. Vacuum tensors combined with the largest pole weight allowed there, for example, would give $\Delta t^2 \lambda_{\max}/4 = 1.09$. We therefore computed this eigenvalue by Lanczos iteration for the 27 lenses of the main text, each with the operators it was designed on, and for ten held-out stacks with the classical and the learned operators. In every case $\Delta t^2 \lambda_{\max}/4$ is 0.79, with and without the poles, because the largest eigenvalue belongs to the air above the device. The silica and the stack below the air

reach at most 0.76. Long runs confirm the stability. The transmitted diffraction orders of the learned scheme on four held-out stacks and a solid SiN block stay finite and bounded over 130, 400 and 1000 fs, with norms between 0.76 and 1.18 of the incident field at every time window.

The off-diagonal part $O$ couples each edge with the edges that share an octant with it. An $x$ edge of node $\mathbf{n}$ in octant $(b_x, b_y, b_z)$ meets the $y$ edge of the same octant in both octants that differ only in $b_z$, so the two octant entries $T_{xy}$ act on the same pair of edges and can be summed beforehand. Every node therefore owns 12 edge-pair couplings, four $xy$, four $xz$ and four $yz$, each $\frac{1}{8}$ of the sum of two octant entries. The solver stores these 12 numbers instead of the 24 off-diagonal octant entries, which halves the memory traffic of $O$ in the forward step and of its parameter gradient in the adjoint.

## Supplementary Note 3 Explicit Lorentz poles and the coupling $M$

SiN follows the Sellmeier index of Luke et al.[1] across the band. Every grid represents it as a high-frequency permittivity $\varepsilon_\infty$ and two lossless Lorentz poles on every edge, advanced by an explicit leapfrog in the same staggered time as the fields,

$$\mathbf{p}_q^{n+1} = \mathbf{p}_q^{n} + \Delta t\, \mathbf{j}_q^{n+1/2}, \qquad \mathbf{j}_q^{n+3/2} = \mathbf{j}_q^{n+1/2} + \Delta t \left( S_q W M \mathbf{e}^{n+1} - \omega_q^2 \mathbf{p}_q^{n+1} \right), \tag{S6}$$

with $W$ the pole weight of the edge and $M$ a symmetric stencil of radius 2. The poles act on the fields through the displacement, $\mathbf{g} = C^{\mathsf{T}}\mathbf{h} - M \sum_q \mathbf{j}_q$, so that the electric update reads $\mathbf{e}^{n+1} = \mathbf{e}^n + \Delta t\, K\mathbf{g}$. The pair $(K, M)$ enters symmetrically, so the fields and pole states together conserve a discrete energy in the lossless interior, and the coupling cannot create energy (the medium is passive). The stencil $M$ extends the dispersion correction to the polarization current, which otherwise propagates with the error of the diagonal operators inside SiN. We fitted $M$ so that $f_M^2 f_K \approx 1$ over the band, with a largest residual of $3.6 \times 10^{-3}$ on the 60 nm grid.

The explicit coupling is stable only when $S_q W/\varepsilon_\infty$ is small, and a Sellmeier form with $\varepsilon_\infty \approx 1$ makes the scheme unstable. We therefore fit $\varepsilon_\infty \geq 2$, one ultraviolet pole and one far-infrared pole to the index of the discrete dispersion relation at each grid and time step, by least squares over 400–700 nm. The far-infrared pole represents the phonon term of the Sellmeier formula, and the fit places it at a resonance near zero. The largest index error is $1.2 \times 10^{-4}$ on the 60 nm grid, $1.6 \times 10^{-4}$ on the 20 nm grid and $1.6 \times 10^{-4}$ on the 10 nm grid, with $\varepsilon_\infty = 2.0$ in all cases (Supplementary Fig. 3a). The correction network scales the pole weight of each edge multiplicatively and caps it at the coupling of bulk SiN, $W \leq 1/(\varepsilon_\infty K_{ee})$. Supplementary Note 2 gives the stability of the complete scheme.

## Supplementary Note 4 The discrete adjoint and time-reversed field reconstruction

One step of the scheme is the composition of five linear maps, each one fused CUDA kernel or two. FE1 forms $\mathbf{g} = C^{\mathsf{T}}\mathbf{h}$ with the CPML recursion on the $z$ differences and subtracts $M \sum_q \mathbf{j}_q$ on the pole planes. FE2 updates $\mathbf{e} \leftarrow M_{\mathrm{PEC}}(\mathbf{e} + \Delta t(SK_0S\mathbf{g} + O\mathbf{g}))$, adds the source and accumulates the exit-plane transform. The pole kernel advances $\mathbf{p}_q$, $\mathbf{j}_q$ with $M\mathbf{e}^{n+1}$ and keeps their sum. F3 forms $\mathbf{c} = C\mathbf{e}$ with the CPML recursion, and F4 updates $\mathbf{h} \leftarrow \mathbf{h} - \Delta t N_0 \mathbf{c}$. The reverse pass applies the transposes in the opposite order. With $\bar{\mathbf{x}}$ the adjoint of the state after the step, $\bar{\mathbf{c}} = -\Delta t N_0 \bar{\mathbf{h}}$, the CPML transpose and $C^{\mathsf{T}}$ give the contribution to $\bar{\mathbf{e}}$, and the pole transpose adds $M(\Delta t \sum_q S_q W \bar{\mathbf{j}}_q)$ and accumulates $\partial J/\partial W$. With $\bar{\mathbf{v}} = \Delta t M_{\mathrm{PEC}} \bar{\mathbf{e}}$, the transpose of FE2 gives $\bar{\mathbf{g}} = SK_0S\bar{\mathbf{v}} + O\bar{\mathbf{v}}$ and the parameter gradients

$$\frac{\partial J}{\partial S} \mathrel{+}= \bar{\mathbf{v}} \odot K_0 S\mathbf{g} + \mathbf{g} \odot K_0 S\bar{\mathbf{v}}, \qquad \frac{\partial J}{\partial O_{ab}} \mathrel{+}= \bar{v}_a g_b + \bar{v}_b g_a, \tag{S7}$$

the second over the 12 edge pairs of every node. Finally $\bar{\mathbf{j}}_q \mathrel{-}= M\bar{\mathbf{g}}$ and the transpose of FE1 updates $\bar{\mathbf{h}} \mathrel{+}= C\bar{\mathbf{g}}$.

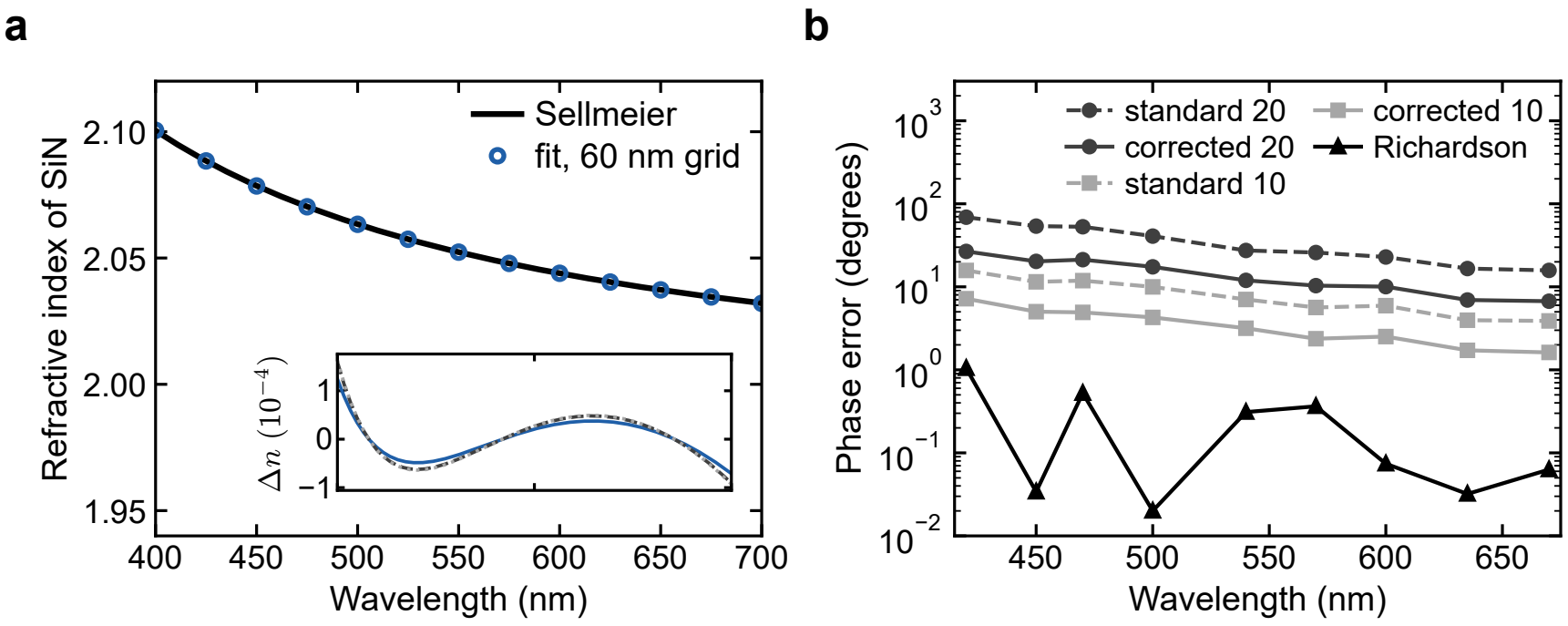


**Supplementary Fig. 3: Dispersion of the medium and of the reference grids.** (a) Refractive index of SiN from its Sellmeier formula and from the explicit two-pole Lorentz model of the 60 nm grid. Inset, index error of the models of the 60, 20 and 10 nm grids. (b) Phase error of the transmission through a 3.84 µm SiN slab in silica for standard and dispersion-corrected grids at 20 and 10 nm and for the Richardson extrapolation of the two corrected grids, relative to the exact transfer matrix of the dispersive stack.

The reverse pass needs $\mathbf{g}$ of every step. Time-reversed reconstruction rebuilds it from the final state instead of storing it, as in TorchFDTD[2]. The forward pass records $\mathbf{e}^{n+1}$ and $\mathbf{h}^{n+1/2}$ on three node planes on each side of an interior interval $[a, b]$ whose curls see no CPML. The backward pass runs the lossless interior backwards in time with the forward kernels, a negative time step and the inverse pole update, writes the recorded planes back at every step, and drives the transposed step with the rebuilt $\mathbf{g}$. Three planes per side are needed because the curl reaches one plane and the stencils two. The gradients are exact on node planes $a + 1$ to $b$, where every plane whose tensors depend on the design must lie. The record is kept on the GPU when it takes less than 40% of the free memory, and otherwise in pinned host memory, written and read through two blocks of 16 steps that a separate stream copies while the solver runs. Where the record of one pass would be too large, as for the 20 nm baseline, it is segmented. The forward pass stores the full state at the start of each segment, and the backward pass re-simulates one segment at a time to regenerate its record, at the cost of one extra forward pass.

## Supplementary Note 5 Fused CUDA kernels and their verification

The solver is written as CUDA C kernels compiled at run time with NVRTC through CuPy[3] on arrays owned by PyTorch[4]. Supplementary Table 4 lists the steps that reduced its memory traffic. These timings were taken during the development of the kernels on a smaller two-pole test problem. The largest single gain came from thread blocks that span several node planes, so that the $z$ neighbors of the 25-point stencils are found in the L1 cache (Supplementary Table 5). Every change was checked against the previous kernels and against automatic differentiation of an independent PyTorch implementation of the scheme.

Supplementary Table 6 collects the verification of the final SiN chain. In double precision, with a random drive, random octant tensors and random pole weights, the SiN stencils and poles agree with automatic differentiation to about $10^{-15}$. Time-reversed reconstruction agrees with the checkpointed adjoint to $6 \times 10^{-12}$ or better, because the inverse step of the explicit poles amplifies rounding slightly, and the state rebuilt at the end of the backward pass differs from the initial state by $4.1 \times 10^{-15}$. In single precision, on the production problem of 1,547 steps with the trained correction network and held-out stacks, the rebuilt state differs by $3.7 \times 10^{-6}$, and the gradients with respect to the tensors and the pole weights differ from the checkpointed ones by $7.1 \times 10^{-7}$ and at most $8.5 \times 10^{-6}$. Time-reversed reconstruction peaks at half the memory of the checkpointed adjoint on this small problem, 1.18 GiB compared with 2.34 GiB for two stacks of 2.4 µm.

**Supplementary Table 4: Kernel fusion.** Time per 60 nm cell and step of the production configuration (dispersion stencils, octant couplings, two poles with $M$, kernels restricted to the active planes, time-reversed reconstruction) on an RTX 3060 for a 9.6 µm domain of a two-pole test problem.

| Step | Forward (ns) | With gradient (ns) |
| --- | --- | --- |
| Separate kernels (curl, pole subtraction, octant couplings, update) | 1.85 | 7.23 |
| Fused E half step, $S\mathbf{g}$ inside the stencils, CPML on its planes only | 1.23 | 5.32 |
| 12 edge-pair couplings instead of 24 octant entries | 1.14 | 4.81 |
| Fused adjoint, pole sum kept, $M\mathbf{e}$ in the adjoint kernel | 1.06 | 4.32 |

**Supplementary Table 5: Thread-block shape.** Time per 60 nm cell and step on the RTX PRO 6000 Blackwell GPU for a $320 \times 320 \times 57$ grid and 714 steps, solver only, of the same test problem. Threads per block along $x$, $y$ and $z$.

| Block | Forward (ns) | Forward and gradient (ns) |
| --- | --- | --- |
| $16 \times 8 \times 1$ | 0.29 | 1.19 |
| $32 \times 2 \times 4$ | 0.21 | 0.85 |
| $32 \times 1 \times 8$ | 0.22 | 0.89 |
| $32 \times 4 \times 2$ | 0.20 | 0.83 |
| $64 \times 2 \times 2$ | 0.20 | 0.82 |

The whole design chain was checked as well, from the latent field through the filter, the projection, the classical tensors, the correction network, the solver and the Rayleigh–Sommerfeld integral to the soft minimum. Along a random direction in single precision, taking the better of central differences with steps of 0.01 and 0.003, the adjoint agrees to $5.2 \times 10^{-5}$ for the classical chain of a 2 µm lens and $1.7 \times 10^{-4}$ for the learned chain of a 6 µm lens, and to $3.9 \times 10^{-5}$ for the direct 20 nm chain of a 2 µm lens. The learned chain of the 2 µm lens agrees to $4.7 \times 10^{-3}$. This excess falls from 2 to 6 µm, as the share of the nodes on the mirror planes of the quarter-cell solver falls (Supplementary Note 12), and it is absent from the classical chain, whose inputs are exactly symmetric.

## Supplementary Note 6 Richardson references

The reference of every training stack is the Richardson extrapolation $(4o_{10} - o_{20})/3$ of the transmitted diffraction orders at 10 and 20 nm[5], computed with the dispersion-optimized stencils and poles of each grid. Standard Yee grids are too inaccurate in this tall device. Through a 3.84 µm SiN slab in silica, the transmission phase of the standard 20 nm grid is off by $69^\circ$ at 420 nm and that of the standard 10 nm grid by $16^\circ$, against the exact transfer matrix of the

**Supplementary Table 6: Verification of the SiN chain.** Relative difference of the CUDA forward fields and gradients from the reference named in each row. Double precision with a random drive, except for the rows marked single, which use the production problem with the trained correction network. Dashes, identical by construction.

| Configuration | Forward | Gradient |
| --- | --- | --- |
| Octant tensors, poles with $M$, automatic differentiation, tensors | $1.1 \times 10^{-15}$ | $4.9 \times 10^{-16}$ |
| Same, pole weights $W_x$, $W_y$, $W_z$ | – | $1.5 \times 10^{-15}$ at most |
| Time-reversed reconstruction, checkpointed adjoint, tensors | 0 | $6.5 \times 10^{-13}$ |
| Same, pole weights | – | $6.1 \times 10^{-12}$ at most |
| Time-reversed reconstruction, single, tensors | 0 | $7.1 \times 10^{-7}$ |
| Same, single, pole weights | – | $8.5 \times 10^{-6}$ at most |
| Fused subpixel-smoothing kernel, torch reference | $7.2 \times 10^{-16}$ | $6.2 \times 10^{-13}$ |
| Fused correction-network kernel, torch reference | $7.8 \times 10^{-14}$ | $1.7 \times 10^{-11}$ |

**Supplementary Table 7: Transmission of a** $3.84\,\mu m$ **SiN slab in the device layout.** Phase error (degrees) and relative error of the complex transmission with respect to the transfer matrix, 130 fs.

| $\lambda$ (nm) | 420 | 450 | 470 | 500 | 540 | 570 | 600 | 635 | 670 |
| --- | --- | --- | --- | --- | --- | --- | --- | --- | --- |
| Phase error (degrees) | | | | | | | | | |
| Standard 20 nm | 68.99 | 53.85 | 52.92 | 40.81 | 27.41 | 25.89 | 22.87 | 16.60 | 15.78 |
| Standard 10 nm | 15.76 | 11.49 | 11.88 | 9.99 | 7.04 | 5.64 | 5.93 | 3.96 | 3.88 |
| Standard, extrapolated | 0.89 | −1.62 | 0.31 | 0.83 | 0.56 | −1.32 | 0.78 | −0.29 | 0.04 |
| Corrected 20 nm | 26.71 | 20.26 | 21.25 | 17.41 | 11.97 | 10.34 | 10.05 | 6.94 | 6.71 |
| Corrected 10 nm | 7.19 | 5.02 | 4.92 | 4.28 | 3.17 | 2.37 | 2.52 | 1.72 | 1.62 |
| Corrected, extrapolated | 1.04 | −0.03 | −0.52 | 0.01 | 0.31 | −0.36 | 0.07 | −0.03 | −0.06 |
| Relative error of the complex transmission (%) | | | | | | | | | |
| Standard 20 nm | 117.1 | 94.9 | 90.6 | 69.4 | 47.1 | 47.2 | 38.9 | 29.3 | 27.3 |
| Standard 10 nm | 27.2 | 19.9 | 21.1 | 17.4 | 12.3 | 10.1 | 10.4 | 6.9 | 6.8 |
| Standard, extrapolated | 11.0 | 8.3 | 12.7 | 6.4 | 1.6 | 3.7 | 2.5 | 0.7 | 1.0 |
| Corrected 20 nm | 45.6 | 35.3 | 37.7 | 30.2 | 20.7 | 18.7 | 17.5 | 12.2 | 11.7 |
| Corrected 10 nm | 12.6 | 8.8 | 8.7 | 7.5 | 5.5 | 4.2 | 4.4 | 3.0 | 2.8 |
| Corrected, extrapolated | 2.2 | 0.3 | 2.3 | 1.2 | 0.7 | 0.7 | 0.4 | 0.1 | 0.2 |

**Supplementary Table 8: Time window of the lens designs.** Relative focal intensity of classical designs on the 20 nm grid over 130 fs and 260 fs. The first group uses the dispersion-corrected grid, the second the standard grid of the first designs.

| Design | Mean, 130 fs | Mean, 260 fs | Change of the mean | Largest change at one wavelength |
| --- | --- | --- | --- | --- |
| $D = 10$, $H = 1.92$, 1 layers | 0.364 | 0.364 | 0.0001 | 0.0013 |
| $D = 10$, $H = 1.92$, 4 layers | 0.694 | 0.694 | 0.0001 | 0.0035 |
| $D = 10$, $H = 1.92$, 8 layers | 0.737 | 0.737 | 0.0002 | 0.0050 |
| $D = 10$, $H = 1.92$, 16 layers | 0.766 | 0.766 | 0.0002 | 0.0039 |
| $D = 10$, $H = 3.84$, 16 layers | 0.716 | 0.716 | 0.0001 | 0.0079 |
| $D = 10$, $H = 3.84$, 1 layers | 0.417 | 0.417 | 0.0000 | 0.0036 |
| $D = 10$, $H = 3.84$, 4 layers | 0.676 | 0.676 | 0.0001 | 0.0073 |
| $D = 20$, $H = 3.84$, 16 layers | 0.582 | 0.583 | 0.0003 | 0.0037 |
| $D = 20$, $H = 3.84$, 1 layers | 0.139 | 0.139 | 0.0000 | 0.0012 |
| $D = 20$, $H = 3.84$, 4 layers | 0.396 | 0.395 | 0.0004 | 0.0050 |
| $D = 30$, $H = 3.84$, 16 layers | 0.353 | 0.353 | 0.0000 | 0.0060 |
| $D = 30$, $H = 3.84$, 1 layers | 0.104 | 0.104 | 0.0000 | 0.0009 |
| $D = 30$, $H = 3.84$, 4 layers | 0.209 | 0.209 | 0.0001 | 0.0033 |

same layers. Supplementary Table 7 lists the errors of every grid. With the stencils, the 20 and 10 nm errors fall to $27^\circ$ and $7.2^\circ$, and their Richardson extrapolation reaches $1.05^\circ$ and 2.2% in the complex transmission at 420 nm, at most $0.52^\circ$ and 2.3% elsewhere. The extrapolation of the standard grids reaches a similar phase but up to 13% in the complex transmission. For four alternating SiN and silica layers of 960 nm, the extrapolation of the corrected grids reaches $0.44^\circ$ and 1.4%.

All grids of the data set share one finite time window of 130 fs, so each pair of a coarse and a fine run sees the same truncated field. Periodic random stacks carry long-lived guided resonances, and on the standard 20 nm grid, for stacks 1.92 and 4.08 µm high, their transmitted diffraction orders at 130 fs differ from those of a long run by 10–40%. The correction network therefore learns the response within this window. An isolated lens does not depend on it in the same way. Doubling the window to 260 fs changes the mean relative focal intensity of 13 lenses by at most 0.001 and its value at any wavelength by at most 0.008 (Supplementary Table 8).

**Supplementary Table 9: Accuracy of every model on the random structures.** Mean relative error (%) of the propagating transmitted diffraction orders with respect to the Richardson-extrapolated reference of the dispersion-corrected 20 and 10 nm grids, 20 structures per test set. Ranges, three training runs from different random seeds. PEDS was trained with the same number of iterations as the learned grid.

| Model | Unseen structures | Unseen indices | Silicon |
| --- | --- | --- | --- |
| Classical 60 nm | 23.8 | 25.1 | 53.7 |
| PEDS[6] 60 nm | 14.2 | 13.9 | 38.0 |
| Learned 60 nm | 6.2 (6.1–6.3) | 6.0 (6.0–6.1) | 13.3 (13.1–13.3) |
| Dispersion-corrected 20 nm | 7.8 | 6.3 | 13.2 |

## Supplementary Note 7 Random structures and training

A structure is 1.2 µm high on a 1.8 µm period, $60 \times 90 \times 90$ voxels of 20 nm. It is a three-dimensional random field (45%), a stack of two to four random layers (20%), a pattern with tapered or slanted walls (20%) or a lattice (15%), and it is either binary or graded. Feature sizes are drawn independently of the grid. The high index is drawn between 1.6 and 3.0, outside the interval from 2.2 to 2.5. The low index is 1 (40%), 1.444 (40%) or a value between 1.0 and 1.9, at least 0.3 below the high index. The substrate is silica, and the superstrate is air or the low-index medium. The test sets contain 20 structures each from seeds that were not used in training: indices of the training range, indices from 2.2 to 2.5, and silicon with an index of 3.48. The reference of every structure is the Richardson extrapolation of Supplementary Note 6, without poles because the media have no dispersion.

Supplementary Table 9 gives the mean errors of main text Fig. 3a.

We found no gain in accuracy on unseen structures from the random frames, the constraint in uniform media or the congruence. Variants without one of them have errors of 6.4 to 7.0%, compared with 7.4% for the setting of the main text (each trained once with 1,500 iterations). We keep the constraint because it preserves the fitted dispersion of $K_0$ and $N_0$ exactly in uniform media.

## Supplementary Note 8 Comparison with a learned coarse permittivity

Physics-enhanced deep surrogates[6] were introduced for parametrized unit cells, with a network that maps the parameters to the pixels of a coarse geometry. For freeform structures we replaced this network by a convolutional one. A $5 \times 5 \times 5$ convolution of stride 3 reads the logarithm of the permittivity in a 100 nm window around every 60 nm cell, and four residual $3 \times 3 \times 3$ layers of 64 channels and a pointwise output layer follow, $4.5 \times 10^5$ parameters in all. The output multiplies the mean permittivity of the cell by a factor between 0.22 and 4.5, which gives $\varepsilon_{\mathrm{gen}}$. Without this bound the training diverged. The generated permittivity covers the structure and four cells on either side. It is mixed with the cell average as in the original work, and training starts from the coarse solver alone. Gradients through the solver agree with finite differences to three digits or better.

The initial weight $w$ (0.05 as in the original, or 0.5) and the learning rate ($10^{-3}$ or $3 \times 10^{-4}$) were chosen by the error on unseen structures after 600 iterations, separately for each solver. Supplementary Table 10 lists the four trials of each solver and the longer runs with the best setting of the corrected solver, each run once. Longer training helps both methods by a similar factor. On unseen structures the error of PEDS falls from 16.1% after 1,500 iterations to 14.2% after 4,000, and that of our network from 7.4% to 6.2%. The number of training structures was varied with 1,500 iterations. With 16 instead of 168 structures the error on unseen structures is 16.2% instead of 16.1% for PEDS, and 7.1% instead of 7.4% for our network. With the standard Yee operators of the original work the errors are much larger, because the coarse grid then also

**Supplementary Table 10: Learned coarse permittivity on the random structures.** Mean relative error (%) on the three test sets. Coarse solver alone, cell-averaged permittivity without a network. Corrected, our stencils $K_0$, $N_0$. Yee, standard operators.

| Solver and run | Unseen structures | Unseen indices | Silicon |
| --- | --- | --- | --- |
| Corrected, coarse solver alone | 36.5 | 33.7 | 68.3 |
| Corrected, $w = 0.05$, rate $10^{-3}$, 600 iterations | 29.8 | 29.0 | 64.1 |
| Corrected, $w = 0.05$, rate $3 \times 10^{-4}$, 600 iterations | 26.2 | 26.3 | 59.0 |
| Corrected, $w = 0.5$, rate $10^{-3}$, 600 iterations | 16.7 | 17.0 | 43.7 |
| Corrected, $w = 0.5$, rate $3 \times 10^{-4}$, 600 iterations | 17.0 | 17.0 | 44.5 |
| Corrected, $w = 0.5$, rate $10^{-3}$, 4,000 iterations | 14.2 | 13.9 | 38.0 |
| Corrected, $w = 0.5$, rate $10^{-3}$, 1,500 iterations | 16.1 | 15.8 | 44.4 |
| Corrected, $w = 0.5$, rate $10^{-3}$, 1,500 iterations, 60 structures | 16.7 | 18.3 | 44.5 |
| Corrected, $w = 0.5$, rate $10^{-3}$, 1,500 iterations, 16 structures | 16.2 | 16.4 | 42.4 |
| Yee, coarse solver alone | 87.0 | 82.7 | 124.8 |
| Yee, $w = 0.05$, rate $10^{-3}$, 600 iterations | 62.7 | 57.1 | 96.9 |
| Yee, $w = 0.05$, rate $3 \times 10^{-4}$, 600 iterations | 56.2 | 54.5 | 91.7 |
| Yee, $w = 0.5$, rate $10^{-3}$, 600 iterations | 55.5 | 54.1 | 89.6 |
| Yee, $w = 0.5$, rate $3 \times 10^{-4}$, 600 iterations | 54.7 | 52.4 | 88.3 |

has the wrong wave speed.

## Supplementary Note 9 Oblique incidence, waveguides, dispersion and an independent method

The oblique tests use 16 new structures, two with indices of the training range, one with an index from 2.2 to 2.5 and one of silicon at each of four angles of incidence (15, 30, 45 and $60^\circ$ in air at a wavelength of 1 µm), with random azimuth and $s$ or $p$ polarization. The Bloch phase is fixed during a run, so the angle changes with the wavelength. A Bloch run with a phase of $2\pi m/q$ agrees with a periodic run of the $q$-fold supercell to $6 \times 10^{-16}$.

The waveguide devices are 2.4 µm long in a $3 \times 3\,\text{µm}^2$ cross-section with silica around the core and absorbing side faces. Guides are 480 by 220 nm for silicon, 720 by 300 nm for an index of 2.4 and 1,000 by 400 nm for an index of 2.0. The S-bend shifts the guide by 600 nm, the directional coupler has a gap of 160 nm, and the other devices are random patterns between a guide and a guide of twice the width, whose first three modes are recorded. In silicon the random patterns send only 3 and 13% of the power into these modes, which makes their relative errors large. Amplitudes are compared with the Richardson extrapolation at 11 wavelengths from 1,500 to 1600 nm over 300 fs. Supplementary Fig. 4 shows how the error depends on the resolution, the angle and the device, and Supplementary Table 11 lists all cases.

As an independent check we compare with rigorous coupled-wave analysis on silicon, index-2.4 and index-2.0 gratings. The learned grid is more accurate than the classical model in 9 of the 12 cases. The exceptions have an index of 2.0, where the classical error is already below 1.7%. The dispersion-corrected 20 nm grid is more accurate than the learned grid in all 12 cases (Supplementary Table 11).

To test a dispersive material without retraining, we applied the network trained on random structures to the 48 held-out SiN stacks of Supplementary Note 10. Each of the 50 wavelengths has its own run with the permittivity of SiN at that wavelength and is read only there. The mean error is 15.0%, compared with 28.1% for the classical average that the network corrects, also run one wavelength at a time, and the network is the more accurate on 47 of the 48 stacks. On the same stacks the classical model with Lorentz poles is wrong by 20.4%, the 20 nm grid by 13.0% and the network trained on SiN by 8.3%. The reference was computed with Lorentz poles, which treat the material interfaces differently. On the 20 nm grid the two treatments

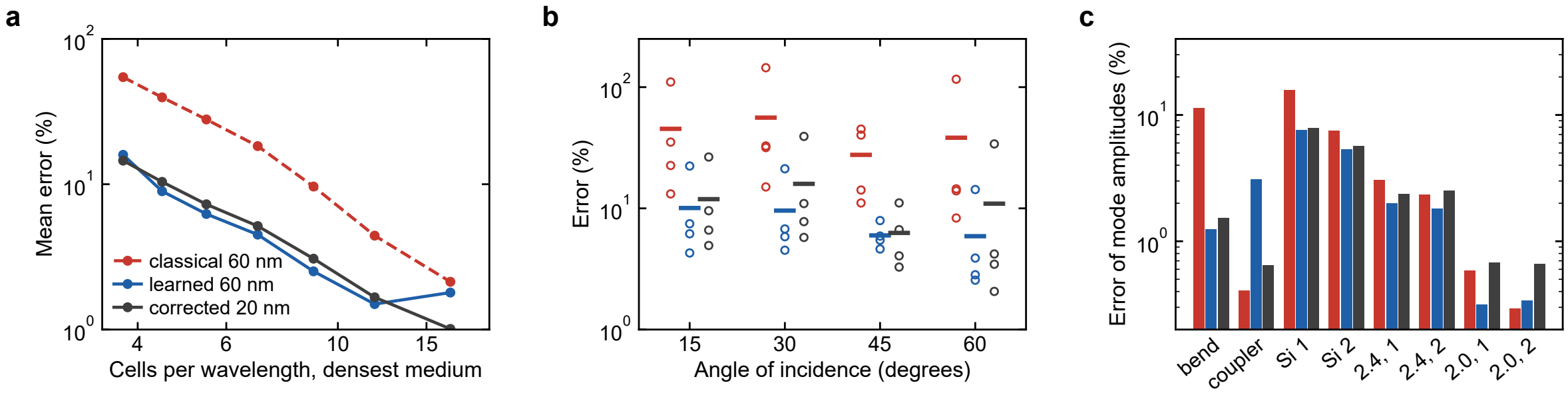


**Supplementary Fig. 4: Resolution, oblique incidence and waveguides.** (a) Mean error against the number of cells per wavelength in the densest medium, all 60 test structures. The last point averages only six values. (b) Oblique Bloch incidence, four structures per angle (in air, at a wavelength of 1 µm). Bars, means. (c) Error of the output mode amplitudes of waveguide devices from 1,500 to 1600 nm: silicon S-bend and directional coupler, and random devices labeled by their index. Colors as in a.

differ by 3.8 to 10.4% (two stacks, five wavelengths each).

## Supplementary Note 10 Data and training for the SiN lenses

The SiN stacks are 3.84 µm high on a 2.4 µm period, 192 voxel layers of $120 \times 120$ voxels of 20 nm. A stack has 1, 2, 4, 8 or 16 equal layers or one of five mixtures of layers from 240 to 1920 nm, drawn evenly. Each layer is an independent freeform pattern extruded through its thickness, with silica gap fill and a minimum line and space of 5 voxels or more. Patterns are asymmetric, D4 symmetric or lens-like radial with probabilities 0.5, 0.35 and 0.15. Multilayer stacks occasionally contain an empty layer (5%), a full layer (3%) or a repeated layer with a misalignment of one voxel (12%). We computed 480 stacks for both reference grids, about 14 GPU-hours on RTX PRO 6000, H100 and H200 GPUs with four workers sharing each GPU, about 100 s of GPU per stack, and held out every tenth seed, 48 stacks, for validation. The transmitted diffraction orders were recorded at 50 wavelengths from 410 to 690 nm.

The correction network reads, at every node of the planes that cover the stack and two cells on either side, the $4 \times 4 \times 4$ window of voxels around the node (permittivity at 540 nm, silica outside the stack) and the 48 classical octant entries. A $1 \times 1 \times 1$ convolution maps these 112 inputs to 64 channels, four residual $3 \times 3 \times 3$ convolutions with GELU activations[7] follow, and a $1 \times 1 \times 1$ output layer gives the 48 octant corrections and three logarithmic pole-weight corrections on the planes that border or cross the stack, $4.5 \times 10^5$ parameters in all. The output layer is zero-initialized, so training starts from the classical model. The first layer is evaluated as a stride-3 convolution of the voxel volume with the same weights, which never forms the window tensor and agrees with the explicit windows to $1.1 \times 10^{-15}$ in the output and $8.6 \times 10^{-16}$ in the gradient.

Training minimizes the mean relative error of the transmitted diffraction orders over all 50 wavelengths, through the solver and its exact adjoint, with Adam[8] and a cosine schedule, 4,000 steps of eight stacks in 2.5 h on four A100 GPUs (10 GPU-hours). Every sample is mirrored in $x$ and $y$ at random, and an equivariance penalty of weight 0.1 compares the corrected solver inputs of the batch with those of its image under a random element of D4. On the held-out stacks the trained correction network has a relative gap to mirror equivariance of 1.6–1.7% of its own correction in the solver inputs and 0.3% in the transmitted diffraction orders, and 2.5–2.6% for the transposes. The classical model is equivariant to $6 \times 10^{-8}$.

Supplementary Fig. 5 and Supplementary Table 12 show the accuracy on the held-out stacks.

**Supplementary Table 11: Settings outside the training.** Mean relative error (%) of the transmitted diffraction orders under oblique incidence, of the output mode amplitudes of waveguide devices, and of the amplitudes of the diffraction orders of gratings with respect to rigorous coupled-wave analysis (period 900 nm, ridge 420 nm wide and 480 nm high on silica, 1,000 to 1700 nm, 400 fs).

| Case | Classical 60 nm | Learned 60 nm | 20 nm |
| --- | --- | --- | --- |
| 15°, s, index 2.83 | 35.2 | 7.5 | 9.6 |
| 15°, p, index 2.08 | 22.6 | 6.2 | 6.6 |
| 15°, s, index 2.36 | 13.2 | 4.3 | 4.9 |
| 15°, p, index 3.48 | 110.3 | 22.3 | 26.5 |
| 30°, s, index 2.84 | 31.7 | 6.8 | 11.0 |
| 30°, p, index 2.06 | 32.7 | 5.8 | 7.8 |
| 30°, s, index 2.33 | 15.0 | 4.5 | 5.8 |
| 30°, p, index 3.48 | 144.7 | 21.2 | 39.2 |
| 45°, s, index 1.96 | 11.1 | 4.6 | 3.3 |
| 45°, p, index 2.06 | 40.2 | 7.9 | 11.1 |
| 45°, s, index 2.36 | 14.2 | 5.5 | 4.1 |
| 45°, p, index 3.48 | 45.0 | 5.9 | 6.7 |
| 60°, s, index 2.11 | 14.0 | 3.9 | 3.5 |
| 60°, p, index 2.13 | 14.5 | 2.8 | 4.2 |
| 60°, s, index 2.28 | 8.3 | 2.6 | 2.1 |
| 60°, p, index 3.48 | 116.3 | 14.3 | 34.0 |
| S-bend, silicon | 11.3 | 1.2 | 1.5 |
| Directional coupler, silicon | 0.4 | 3.1 | 0.6 |
| Random 1, silicon | 15.8 | 7.6 | 7.9 |
| Random 2, silicon | 7.5 | 5.4 | 5.7 |
| Random 1, index 2.4 | 3.1 | 2.0 | 2.4 |
| Random 2, index 2.4 | 2.3 | 1.8 | 2.5 |
| Random 1, index 2.0 | 0.6 | 0.3 | 0.7 |
| Random 2, index 2.0 | 0.3 | 0.3 | 0.7 |
| Grating, index 2.0, 0°, s | 1.6 | 1.6 | 1.0 |
| Grating, index 2.0, 0°, p | 1.5 | 3.1 | 1.8 |
| Grating, index 2.0, 25°, s | 1.4 | 0.6 | 0.2 |
| Grating, index 2.0, 25°, p | 0.4 | 0.5 | 0.1 |
| Grating, index 2.4, 0°, s | 2.4 | 1.8 | 0.7 |
| Grating, index 2.4, 0°, p | 4.5 | 2.5 | 1.3 |
| Grating, index 2.4, 25°, s | 4.2 | 1.5 | 0.5 |
| Grating, index 2.4, 25°, p | 2.5 | 2.1 | 0.4 |
| Grating, index 3.48, 0°, s | 8.4 | 3.6 | 1.5 |
| Grating, index 3.48, 0°, p | 11.3 | 4.4 | 2.5 |
| Grating, index 3.48, 25°, s | 20.0 | 6.5 | 2.8 |
| Grating, index 3.48, 25°, p | 4.3 | 1.5 | 0.9 |

**Supplementary Table 12: Accuracy of every model on the SiN stacks.** Relative error (%) as in Supplementary Fig. 5, 48 held-out stacks at 50 wavelengths. Band, 420–670 nm.

| Model | Mean | 90th percentile | Mean over the band | At 420 nm |
| --- | --- | --- | --- | --- |
| Classical 60 nm | 20.4 | 32.9 | 20.2 | 29.3 |
| Learned 60 nm | 8.3 | 14.2 | 7.7 | 16.3 |
| Dispersion-corrected 20 nm | 13.0 | 22.4 | 12.5 | 23.3 |
| Dispersion-corrected 10 nm | 3.2 | 5.6 | 3.1 | 5.8 |

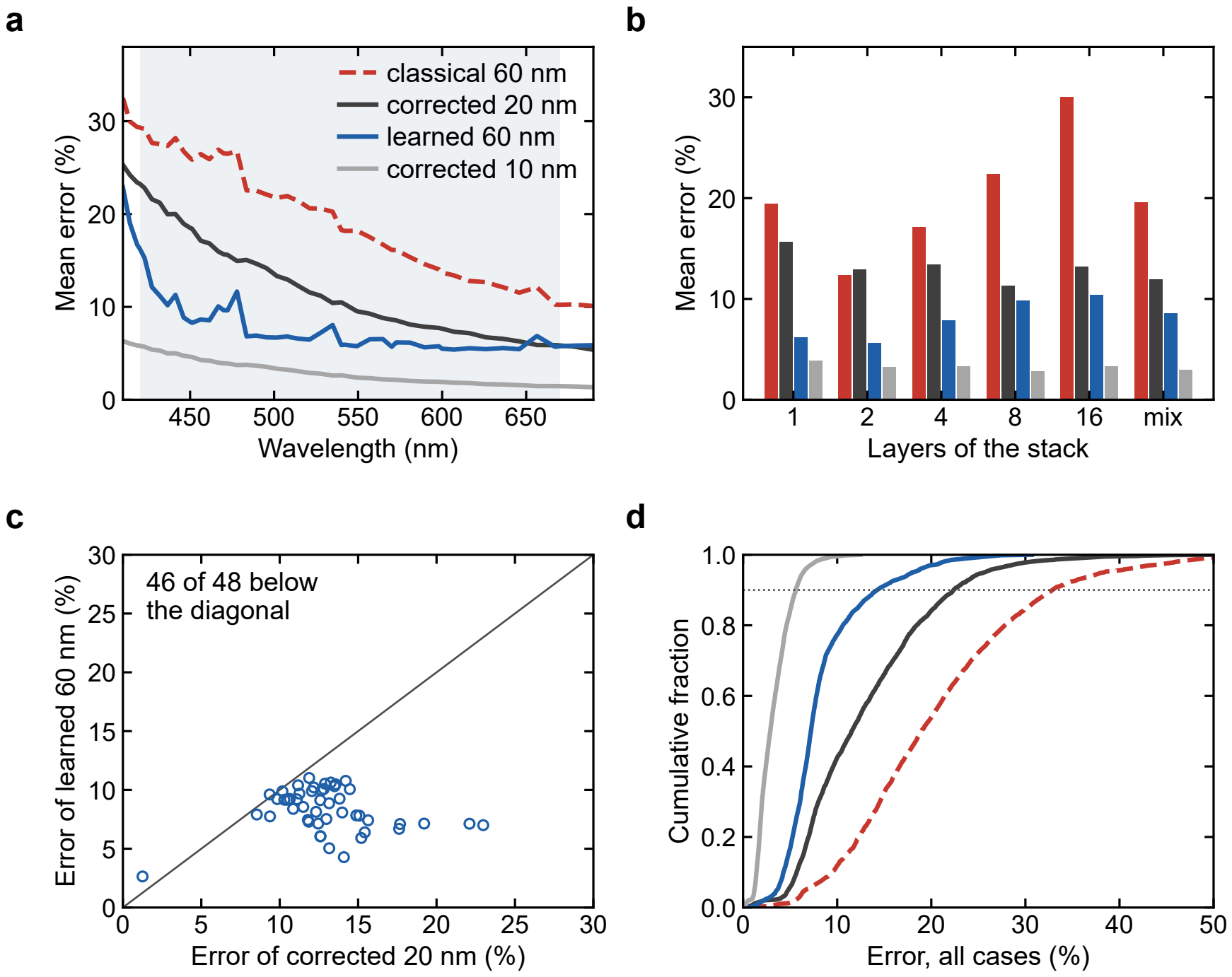


**Supplementary Fig. 5: Accuracy on SiN stacks with the network used for the lenses.** Errors are relative $L_2$ distances of the propagating transmitted diffraction orders from the Richardson-extrapolated reference of the 20 and 10 nm grids, all over the same 130 fs window, for $x$-polarized normal incidence from the silica, on 48 held-out SiN stacks 3.84 µm high. Classical 60 nm, anisotropic subpixel smoothing in each octant with $K_0$, $N_0$ and the poles. Corrected 20 and 10 nm, the reference grids with their stencils and poles. (a) Mean error against wavelength. Shaded, the design band. (b) Mean error per stack type. Colors as in a. (c) Error per stack averaged over all 50 wavelengths, SPLG-FDTD against the 20 nm grid. (d) Empirical distribution of the error over all stacks and wavelengths. Colors as in a. Dotted line, the 90th percentile. The fields of one stack are shown in Supplementary Fig. 11.

## Supplementary Note 11 Networks without a solver

To find out how much the solver contributes, we trained networks that predict the transmitted orders of a SiN stack directly from its structure. They use the 432 training stacks, the Richardson target, the mirror augmentation and the loss of the correction network (Supplementary Note 10), and they are evaluated on the same 48 held-out stacks. The input is the voxel pattern averaged to 80 nm in $z$ and 40 nm laterally, $48 \times 60 \times 60$ values. The output is the $x$-polarized exit field of the period on a $60 \times 60$ grid at all 50 wavelengths, whose Fourier coefficients are the orders, so that the networks are equivariant to lateral translations like the solver. The Fourier neural operators[9] apply three-dimensional Fourier layers, a learned weighted sum over $z$ and two-dimensional Fourier layers, with 0.55 and 11.8 million parameters. The U-Net[10] takes the 48 layers as channels and has 0.49 million parameters, close to the 0.45 million of the correction network.

Each network was trained with AdamW[11], batches of 16 and a cosine schedule, for 20,000 steps at a learning rate of $10^{-3}$ and a weight decay of $10^{-4}$, and for 5,000 steps at learning rates from $10^{-4}$ to $3 \times 10^{-3}$ and weight decays of $10^{-4}$ and 0.1, eight settings for the smaller operator and the U-Net and one, $3 \times 10^{-4}$ and 0.1, for the larger operator. The error on the held-out stacks was checked every 100 steps (every 500 in the long runs), and we kept the step with the lowest. This favors these networks, since the same stacks then also measure the error. Supplementary Table 13 gives the best run of each network. At that step the error on 48 training stacks is 90 to 92%, only a little below the held-out error. With the larger learning rates the training error keeps falling while the held-out error rises, and with the smaller ones both stay

**Supplementary Table 13: Networks without a solver on the SiN stacks.** Mean relative error (%) of the propagating transmitted diffraction orders over 50 wavelengths, best run of each network. Training, 48 of the training stacks. A prediction of no light has an error of 100%. The learned 60 nm grid has an error of 8.3% on the held-out stacks.

| Network | Parameters (M) | Learning rate | Weight decay | Steps | Training | Held-out |
| --- | --- | --- | --- | --- | --- | --- |
| Fourier neural operator | 0.55 | $3 \times 10^{-4}$ | 0.1 | 5,000 | 92.3 | 96.6 |
| Fourier neural operator | 11.8 | $3 \times 10^{-4}$ | 0.1 | 5,000 | 91.2 | 96.5 |
| U-Net | 0.49 | $10^{-3}$ | $10^{-4}$ | 20,000 | 90.2 | 95.6 |

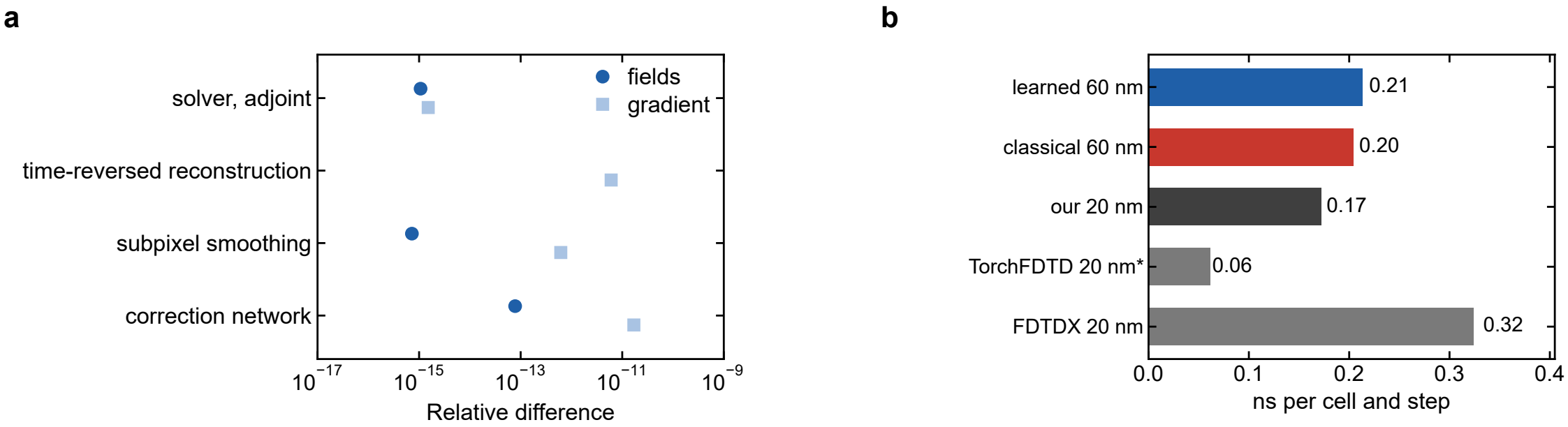


**Supplementary Fig. 6: Exactness and speed of the learned solver.** (a) Relative difference of the forward fields and gradients of the fused solver from automatic differentiation of an independent implementation, in double precision with the SiN stencils and poles, of time-reversed reconstruction from the checkpointed adjoint, and of the fused preprocessing kernels from their reference (Supplementary Table 6). (b) Time per cell and step of each solver on the SiN problem with a 9.6 µm domain. Asterisk, without dispersion, the fastest path of TorchFDTD. One RTX PRO 6000 GPU.

high.

## Supplementary Note 12 Quarter-cell solver

A D4-symmetric structure under $x$-polarized normal incidence has mirror planes $x = 0$ and $y = 0$ through the lens center, across which every field component has a definite parity. We keep one quarter of the cell, and ghost cells are refilled from the mirror images, sign by parity, at every pause of the kernels, so the kernels themselves are unchanged and the cost falls four times. The gradient of a quarter entry counts for 1, 2 or 4 entries of the full cell. For a 2 µm test lens with the trained correction network, the quarter solver reproduces the full-cell objective at three wavelengths to within $3 \times 10^{-4}$, and the gradient differs by $2.1 \times 10^{-3}$ of its largest element. The classical model is exactly mirror symmetric. The correction network is equivariant only to the extent reported in Supplementary Note 10, so on the mirror planes its output is replaced by its symmetric part, and the small remaining gradient error scales with the share of the nodes on these planes.

## Supplementary Note 13 Benchmark setups

All GPU measurements of this note used one NVIDIA RTX PRO 6000 Blackwell Server Edition GPU with 96 GB of memory and no other job. The problem is the same for every code, a 3.84 µm stack with a 600 nm cladding in silica under air, periodic laterally with width $L$, with 480 nm absorbing layers along $z$, and a broadband $x$-polarized plane wave from the substrate, transformed on the exit plane at 51 wavelengths over 130 fs. At 20 nm our solver needs $(L/20\,\mathrm{nm})^2 \times 330$ cells and 4,330 steps, at 60 nm $(L/60\,\mathrm{nm})^2 \times 110$ cells and 1,547 steps, 75.6 times fewer cell updates. The stack of our solvers is random binary voxels. TorchFDTD[12] ran its fused forward-only CUDA path with a uniform non-dispersive layer (permittivity at

**Supplementary Table 14: Measured cost.** Wall time in seconds and peak GPU memory in GiB of one forward run and one gradient of a whole cell, and of one design iteration of the 16-layer lens with $D = 10\,\mu\mathrm{m}$ and $H = 1.92\,\mu\mathrm{m}$ on the quarter cell. Dashes, not measured.

| Domain width $L$ ($\mu$m) | 9.6 | 19.2 | 38.4 |
| --- | --- | --- | --- |
| Learned 60 nm, forward | 0.931 (2.9) | 3.56 (11.4) | 14.5 (45.5) |
| Learned 60 nm, gradient | 3.64 (6.9) | 14.4 (27.4) | – |
| Classical 60 nm, forward | 0.889 (1.2) | 3.38 (4.7) | 13.7 (24.4) |
| Classical 60 nm, gradient | 3.29 (6.8) | 13 (27.4) | 53.3 (44.7) |
| Our 20 nm, forward | 56.8 (14.7) | – | – |
| Our 20 nm, gradient | 264 (60.3) | – | – |
| TorchFDTD 20 nm, forward | 16 (5.1) | – | – |
| FDTDX 20 nm, forward | 84 (14.8) | – | – |
| One design iteration, $D = 10\,\mu\mathrm{m}$, $H = 1.92\,\mu\mathrm{m}$, 16 layers, quarter cell | | | |
| Learned 60 nm | 1.9 s (6.8 GiB) | | |
| Classical 60 nm | 1.75 s (3.9 GiB) | | |
| Direct 20 nm, four record segments | 124 s (60.5 GiB) | | |

540 nm), which is its fastest path and favors it. FDTDX 0.6.3[13] ran a uniform layer with the Sellmeier index as Lorentz poles. Both ran 3,409 steps at a Courant number of $0.99/\sqrt{3}$, 21% fewer than the 4,330 steps of our 20 nm grid, which favors them. A forward run of our 20 nm solver, which also evaluates the 25-point stencils and the Lorentz poles, takes 3.5 times as long as one of TorchFDTD. The 65-times speed-up of a design iteration refers to our own 20 nm solver, and the factors of 17 and 90 in the main text compare a forward run of the learned 60 nm grid with the two other codes. Supplementary Table 14 lists every measurement. The gradient of the 20 nm solver uses four record segments, and the learned gradient includes the classical tensors and the correction network. The learned gradient of the whole 38.4 µm cell exceeded the 96 GB of the GPU when the backward pass recomputed the correction network, so it is missing from the table. Lens designs avoid this because they solve the quarter cell, and the 30 µm lens peaked at 37 GiB.

## Supplementary Note 14 Memory and scaling

Larger apertures divide the domain over several GPUs. We implemented a strip decomposition along $y$, also of the quarter cell, in which every strip carries two ghost rows of cells on either side, the reach of the stencils, and runs the unchanged kernels on rectangular local planes. A time step is written as a sequence of stages that pause at five exchange points in the forward pass and ten in the backward pass, where neighboring strips swap their ghost rows. The exchange runs in one process for testing or by batched NCCL point-to-point transfers between GPUs. In a design, each strip computes the classical tensors and the correction network for its rows with a halo of ten coarse rows, the latent design field is sharded by rows with its own halo exchange, the exit plane is gathered on one rank for the unchanged Rayleigh–Sommerfeld objective, and the gradient is scattered back to the strips. With one, two, four and eight strips the decomposition reproduces the single-domain exit field and all input gradients bit for bit, in double and in single precision. On two H100 GPUs connected by NVLink, a 38.4 µm domain of a test problem ran 1.85 times faster in the forward pass and 1.87 times faster in the gradient than on one GPU, a strong-scaling efficiency of 92–93%, with the record segmented by four for wider domains. We did not run larger apertures for this study, which is limited to lenses up to 30 µm across.

## Supplementary Note 15 Lens design

A stack has $K$ layers of equal thickness $H/K$, stacked directly in silica. Each layer has its own latent field on one octant of the 20 nm voxels, extended by the D4 images. The latent field is filtered by a Gaussian of standard deviation 51 nm, half the filter length of 102 nm, mapped by a sigmoid and projected by a tanh of sharpness $\beta$, and it is masked to a disk of diameter $D$ inside a periodic domain with 2 µm margins. The sharpness is $\beta = 2$ for 40 iterations and then rises by 3% per iteration up to 4,096, and the Adam[8] learning rate is $\min(0.05, 0.1/\beta)$. We run 350 iterations and keep the best binary iterate, which we evaluate every ten iterations. All 27 reported lenses reached their best binary iterate at iteration 330 or later. We repeated the 16-layer designs from other random initial fields, two more for $D = 10\,\text{µm}$, $H = 1.92\,\text{µm}$ and one more for $D = 20\,\text{µm}$, in both arms. On the dispersion-corrected 20 nm grid the band-averaged relative focal intensity is 0.811, 0.812 and 0.805 for the learned and 0.766, 0.763 and 0.759 for the classical designs at 10 µm, and 0.648 and 0.662 compared with 0.596 and 0.614 at 20 µm. We made one design directly on this grid (main text Fig. 5e), and its band average is 0.803. Its objective, the soft minimum that all designs maximize, is 0.721, compared with 0.715, 0.716 and 0.709 for the learned and 0.626, 0.623 and 0.616 for the classical designs. The learned design leads the classical one by 0.046 to 0.052 in band average in all five pairs, whereas the values of one arm differ by at most 0.018 between starts. The same filter is used for every layer count. A filter followed by a projection sets a length scale, and it does not enforce a minimum width. We therefore measured the binary layouts with a morphological opening, which removes the voxels of features narrower than a disk of a given diameter and also trims convex corners slightly (Supplementary Table 16). In the 16-layer learned lenses 4–7% of the SiN voxels and 5–10% of the silica voxels lie in features narrower than 100 nm, and 1–2% and 2–3% in features narrower than 60 nm. Single-layer lenses have more of them in one of the two materials, about 21% of the SiN voxels at $H = 1.92\,\text{µm}$ and of the silica voxels at $D = 30\,\text{µm}$. Comparisons between stacks of equal height therefore share one filter and not one fabrication rule, and a design for fabrication would need an explicit length-scale constraint. These layouts are also finer than the training stacks, whose minimum line and space is 5 voxels or more, and the fine-grid checks of the main text show that the correction network still predicts them.

Supplementary Fig. 7 shows the layout and the optimization of one lens and compares the two models for all conditions, and Supplementary Table 15 lists all 27 lenses. The classical model over-predicts the band average of its 13 lenses by 0.012 to 0.099 and single wavelengths by up to 0.21. The learned grid under-predicts the band average of its 14 lenses by 0.001 to 0.018 and differs from the fine grid by at most 0.036 at any single wavelength.

The correction network is applied without retraining to designs with $H = 1.92\,\text{µm}$, whose layers of 120 nm are thinner than any layer of the training stacks. The correction network is local with a receptive field of about 560 nm and so does not depend on the height of the stack.

## Supplementary Note 16 Lens metrics

The relative focal intensity $\eta_\lambda$ is the objective of the design, the on-axis intensity of the Ex component at the design focus over that of an ideal lossless lens of the same aperture, computed by the Rayleigh–Sommerfeld integral of the first kind from the propagating part of the exit field inside the aperture. It is not the focusing efficiency of the literature, because it also counts how sharp the focus is and it uses one field component. We therefore compute the focusing efficiency separately, the power within a radius of $1.5\lambda/\mathrm{NA}$ of the axis in the focal plane, three diffraction-limited widths, over the power incident on the aperture from the silica. Silica-air reflection therefore counts as a loss. The scalar value uses $|E_x|^2$ normalized by $n_{\mathrm{SiO_2}}$, because a lossless pupil has $|E_x|^2 = n_{\mathrm{SiO_2}}|E_{\mathrm{inc}}|^2$. The same number for the ideal lens is 0.870 at NA 0.7, its encircled power within that radius. The Strehl ratio is the on-axis intensity over the power

**Supplementary Table 15: All lens designs.** NA 0.7, 51 wavelengths from 420 to 670 nm, binary layouts. $\eta$, focal intensity relative to an ideal lens, predicted by the design model and on the fine grid (R, Richardson extrapolation of the 20 and 10 nm grids; otherwise the dispersion-corrected 20 nm grid; p, standard 20 nm grid). Efficiency, scalar power within $1.5\lambda/\mathrm{NA}$, mean over the band, from the 20 nm field. Width, spot width relative to $\lambda/2\mathrm{NA}$, largest over the band. Shift, largest axial shift in depths of focus. Rms, rms group-delay error. In tol., power within $\pm 0.28$ µm with a free offset. Req., required delay in the outer ring over the single-pass estimate.

| $D$, $H$ ($\mu$m) | Layers | Model | $\eta$ | $\eta$ min | Efficiency | Eff. min | Width | Shift | Rms ($\mu$m) | In tol. | Req. |
|---|---|---|---|---|---|---|---|---|---|---|---|
| Learned 60 nm model | | | | | | | | | | | |
| 10, 3.84 | 1 | 0.458 | $0.466^{R}$ | 0.400 | 0.596 | 0.439 | 1.05 | 0.44 | 0.35 | 0.73 | 0.62 |
| 10, 3.84 | 4 | 0.731 | $0.744^{R}$ | 0.684 | 0.770 | 0.733 | 1.05 | 0.18 | 0.07 | 1.00 | 0.62 |
| 10, 3.84 | 16 | 0.797 | $0.811^{R}$ | 0.747 | 0.809 | 0.786 | 1.06 | 0.13 | 0.05 | 1.00 | 0.62 |
| 10, 1.92 | 1 | 0.413 | $0.418^{R}$ | 0.357 | 0.520 | 0.437 | 0.98 | 0.44 | 0.32 | 0.78 | 1.25 |
| 10, 1.92 | 4 | 0.709 | $0.724^{R}$ | 0.655 | 0.769 | 0.718 | 1.01 | 0.44 | 0.14 | 0.99 | 1.24 |
| 10, 1.92 | 8 | 0.760 | $0.775^{R}$ | 0.722 | 0.798 | 0.766 | 1.02 | 0.34 | 0.11 | 1.00 | 1.24 |
| 10, 1.92 | 16 | 0.791 | $0.806^{R}$ | 0.738 | 0.817 | 0.756 | 1.03 | 0.27 | 0.09 | 1.00 | 1.24 |
| 20, 3.84 | 1 | 0.147 | 0.148 | 0.111 | 0.288 | 0.172 | 1.42 | 2.14 | 1.11 | 0.30 | 1.26 |
| 20, 3.84 | 4 | 0.436 | 0.453 | 0.406 | 0.516 | 0.477 | 1.00 | 0.55 | 0.38 | 0.93 | 1.29 |
| 20, 3.84 | 16 | 0.631 | 0.648 | 0.581 | 0.647 | 0.602 | 1.04 | 0.28 | 0.10 | 1.00 | 1.27 |
| 25, 3.84 | 4 | 0.339 | 0.346 | 0.282 | 0.413 | 0.385 | 1.03 | 0.62 | 0.61 | 0.72 | 1.57 |
| 25, 3.84 | 16 | 0.489 | 0.503 | 0.444 | 0.516 | 0.488 | 1.10 | 0.32 | 0.42 | 0.88 | 1.60 |
| 30, 3.84 | 1 | 0.112 | 0.115 | 0.090 | 0.244 | 0.172 | 1.61 | 3.07 | 0.89 | 0.38 | 1.88 |
| 30, 3.84 | 16 | 0.427 | 0.438 | 0.375 | 0.459 | 0.426 | 1.11 | 0.46 | 1.38 | 0.37 | 1.95 |
| Classical 60 nm model | | | | | | | | | | | |
| 10, 3.84 | 1 | 0.478 | $0.422^{R}$ | 0.331 | 0.559 | 0.378 | 1.05 | 0.56 | 0.36 | 0.74 | 0.61 |
| 10, 3.84 | 4 | 0.767 | $0.681^{R}$ | 0.561 | 0.725 | 0.610 | 1.06 | 0.22 | 0.07 | 1.00 | 0.62 |
| 10, 3.84 | 16 | 0.821 | $0.722^{R}$ | 0.572 | 0.739 | 0.646 | 1.07 | 0.19 | 0.05 | 1.00 | 0.62 |
| 10, 1.92 | 1 | 0.412 | $0.362^{R}$ | 0.261 | 0.462 | 0.331 | 1.02 | 0.42 | 0.38 | 0.73 | 1.25 |
| 10, 1.92 | 4 | 0.736 | $0.689^{R}$ | 0.571 | 0.734 | 0.638 | 1.02 | 0.43 | 0.14 | 1.00 | 1.25 |
| 10, 1.92 | 8 | 0.801 | $0.731^{R}$ | 0.615 | 0.762 | 0.667 | 1.02 | 0.33 | 0.11 | 1.00 | 1.24 |
| 10, 1.92 | 16 | 0.831 | $0.758^{R}$ | 0.629 | 0.779 | 0.669 | 1.02 | 0.28 | 0.09 | 1.00 | 1.24 |
| 20, 3.84 | 1 | 0.152 | 0.140 | 0.089 | 0.278 | 0.160 | 1.39 | 2.15 | 1.11 | 0.30 | 1.25 |
| 20, 3.84 | 4 | 0.455 | 0.405 | 0.330 | 0.463 | 0.400 | 1.01 | 0.57 | 0.40 | 0.91 | 1.28 |
| 20, 3.84 | 16 | 0.680 | 0.596 | 0.474 | 0.602 | 0.504 | 1.04 | 0.29 | 0.08 | 1.00 | 1.27 |
| 30, 3.84 | 1 | 0.116 | $0.104^{p}$ | 0.069 | 0.226 | 0.159 | 1.59 | 3.09 | 0.91 | 0.36 | 1.88 |
| 30, 3.84 | 4 | 0.247 | 0.214 | 0.148 | 0.315 | 0.201 | 1.29 | 0.83 | 1.17 | 0.27 | 1.91 |
| 30, 3.84 | 16 | 0.433 | 0.362 | 0.253 | 0.391 | 0.324 | 1.13 | 0.45 | 1.62 | 0.34 | 1.95 |

**Supplementary Table 16: Measured layouts of the learned lenses.** Fill fraction of SiN inside the aperture, its lowest and highest value over ten rings, and the percentage of SiN and silica voxels in features narrower than 60 and 100 nm, averaged over the layers.

| $D$, $H$ ($\mu$m) | Layers | Fill | Rings | SiN $< 60$ | Silica $< 60$ | SiN $< 100$ | Silica $< 100$ |
|---|---|---|---|---|---|---|---|
| 10, 3.84 | 1 | 0.47 | 0.22–0.75 | 2.9 | 3.7 | 10.5 | 8.7 |
| 10, 3.84 | 4 | 0.44 | 0.26–0.58 | 4.6 | 3.6 | 13.5 | 10.0 |
| 10, 3.84 | 16 | 0.50 | 0.28–0.63 | 2.2 | 3.3 | 7.3 | 9.7 |
| 10, 1.92 | 1 | 0.32 | 0.11–0.63 | 5.0 | 2.1 | 21.3 | 6.8 |
| 10, 1.92 | 4 | 0.41 | 0.20–0.61 | 2.4 | 2.5 | 8.9 | 7.8 |
| 10, 1.92 | 8 | 0.43 | 0.20–0.68 | 1.9 | 2.2 | 6.0 | 5.6 |
| 10, 1.92 | 16 | 0.43 | 0.20–0.67 | 1.9 | 2.1 | 5.8 | 5.2 |
| 20, 3.84 | 1 | 0.64 | 0.56–0.79 | 0.8 | 4.8 | 2.9 | 13.4 |
| 20, 3.84 | 4 | 0.46 | 0.33–0.54 | 3.7 | 2.8 | 10.7 | 8.5 |
| 20, 3.84 | 16 | 0.50 | 0.42–0.58 | 2.4 | 2.3 | 6.6 | 6.4 |
| 25, 3.84 | 4 | 0.49 | 0.38–0.56 | 2.3 | 2.6 | 6.6 | 6.8 |
| 25, 3.84 | 16 | 0.54 | 0.45–0.61 | 1.7 | 2.4 | 5.2 | 7.3 |
| 30, 3.84 | 1 | 0.69 | 0.55–0.78 | 0.7 | 6.7 | 3.1 | 20.7 |
| 30, 3.84 | 16 | 0.55 | 0.46–0.63 | 1.3 | 2.4 | 4.0 | 7.2 |

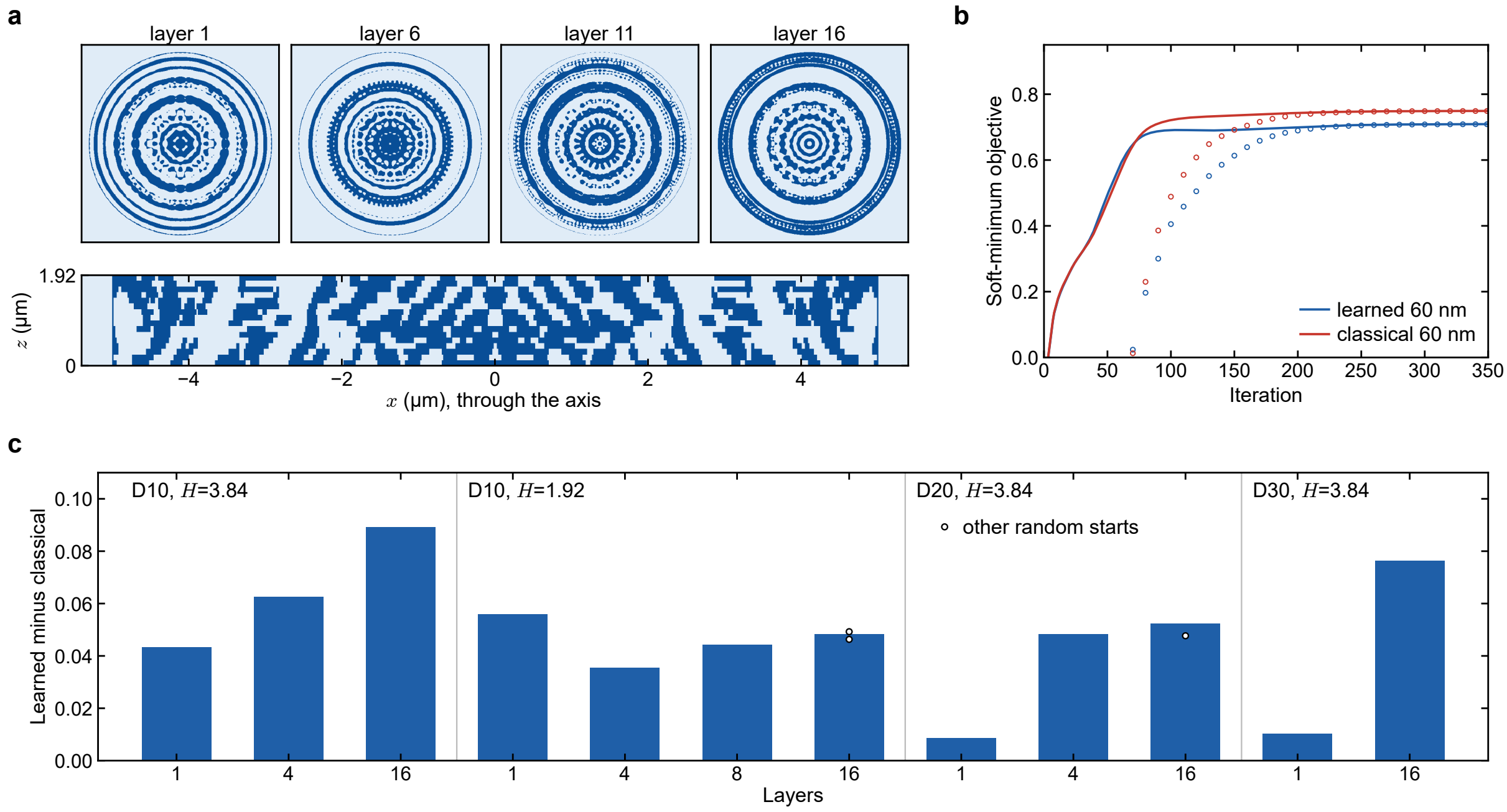


**Supplementary Fig. 7: Layout, optimization and comparison of the lens designs.** (a) Four of the 16 layers of the learned lens with $D = 10\,\mu\mathrm{m}$ and $H = 1.92\,\mu\mathrm{m}$, and a cross-section through its axis. SiN, dark. (b) Soft-minimum objective during the optimization of this lens and of its classical counterpart. Lines, the continuous design. Circles, the binary layout. (c) Difference in band-averaged focal intensity on the fine grid between the learned and the classical design of each condition, by number of layers. $D$ and $H$ in micrometers. Circles, the same difference for designs from other random starts, on the dispersion-corrected 20 nm grid.

within that radius, relative to the same quantity of the ideal lens, so it measures the shape of the focus independently of the transmitted power. The 16-layer learned lenses average 0.88, 0.86, 0.88, 0.86 and 0.84 for $(D, H) = (10, 3.84)$, $(10, 1.92)$, $(20, 3.84)$, $(25, 3.84)$ and $(30, 3.84)$. The spot width is the full width at half maximum through the axis, averaged over $x$ and $y$. The axial focus is the position of the on-axis maximum, and we express its shift in depths of focus $\lambda/\mathrm{NA}^2$. For the 16-layer lens with $D = 10\,\mu\mathrm{m}$ and $H = 1.92\,\mu\mathrm{m}$ of Supplementary Fig. 8, the relative focal intensity averages 0.81 with a minimum of 0.73 at 420 nm, the axial focus shifts by at most 0.36 μm (0.27 depths of focus), the Strehl ratio averages 0.86 with a minimum of 0.83, and the scalar focusing efficiency averages 0.82 with a minimum of 0.76. An ideal lossless phase-only lens matched at the center of the band reaches 1 only at its design wavelength, 0.44 on average and 0.005 at the band edges, and its axial focus moves from 1.37 to $-0.86$ depths of focus.

At NA 0.7 a scalar treatment is an approximation, so we checked it against the Poynting flux with $E_x$ and $E_y$ from the 20 nm grid, with $E_z$ and the magnetic field from transversality and from Faraday's law. For the 16-layer lenses with $D = 10\,\mu\mathrm{m}$, the vector efficiency averages 0.824 with a minimum of 0.765 at $H = 1.92\,\mu\mathrm{m}$, compared with the scalar 0.817, and 0.810 with a minimum of 0.785 at $H = 3.84\,\mu\mathrm{m}$, compared with 0.809. The flux through the exit plane inside the aperture is 0.929 and 0.907 of the incident flux. Within the focal spot, the $E_z$ intensity carries 13.5% and 12.9% of the power and the $E_y$ intensity 1.0% and 0.3%.

All metrics of the tables come from the 20 nm exit fields, except where stated. For the lenses with $D = 10\,\mu\mathrm{m}$, the dispersion-corrected 20 nm grid and the Richardson extrapolation of the 20 and 10 nm grids differ by at most 0.008 in the mean relative focal intensity, and by at most 0.005 for the learned lenses, so we use the dispersion-corrected 20 nm grid alone as the fine reference for $D \geq 20\,\mu\mathrm{m}$. The 10 nm grid of a 20 μm lens ran out of memory on a GPU with 141 GB. One

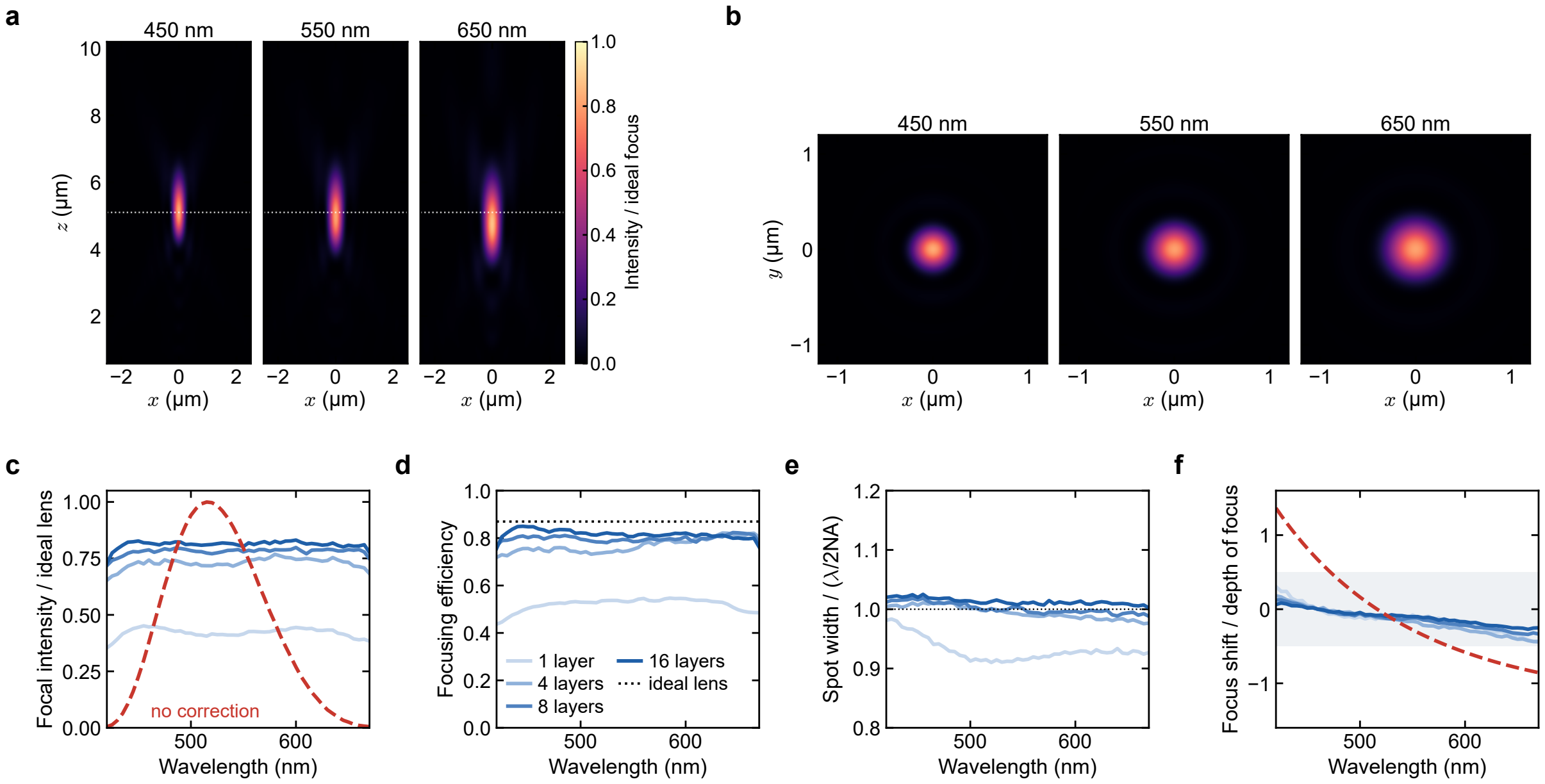


**Supplementary Fig. 8: Focal metrics over the band.** SiN lenses with $D = 10\,\mu\mathrm{m}$, $f = 5.1\,\mu\mathrm{m}$ (NA 0.7) and $H = 1.92\,\mu\mathrm{m}$, designed on the learned grid and evaluated from 20 nm exit fields. (a) Intensity behind the 16-layer lens in the $x$–$z$ plane at three wavelengths, relative to the focus of an ideal lossless lens, with $z$ measured from the top of the device. Dotted line, the design focal plane. (b) Intensity in the focal plane, on the same color scale. (c) Focal intensity relative to the ideal lens for 1, 4, 8 and 16 layers of the same total height, and for a lossless phase-only lens without group-delay correction (dashed). (d) Focusing efficiency, the power within a radius of $1.5\lambda/\mathrm{NA}$ over the power incident on the aperture, scalar. Dotted line, the ideal lens. (e) Width of the focal spot relative to $\lambda/2\mathrm{NA}$. (f) Shift of the axial focus from the design plane in depths of focus $\lambda/\mathrm{NA}^2$. Shaded, half a depth of focus. Dashed, the uncorrected lens.

classical lens ($D = 30\,\mu\mathrm{m}$, one layer) was evaluated only on the standard 20 nm grid, because the corrected run did not complete, and we mark it in Supplementary Table 15.

## Supplementary Note 17 Group delay

A lens focuses a pulse without spreading it when every path arrives at the focus at the same time. The stack must therefore delay the center of the aperture relative to the rim by the geometric path difference. We measure this in the plane of the top of the stack. The normalized exit field at each wavelength is mirror-unfolded, zero-padded and propagated back through the air gap and the cladding by the angular spectrum, keeping propagating waves. The field of an ideal converging lens is propagated back in the same way. Averaged over pupil cells of $0.3\,\mu\mathrm{m}$, the phase of their ratio is unwrapped over the band, and a weighted quadratic fit in frequency gives its linear coefficient at the center of the band, the delay relative to the ideal lens. The required delay $L_{\mathrm{req}}$ is that of the ideal lens, and the delivered delay $L_{\mathrm{del}}$ adds the fitted relative delay.

Only differences of delay across the aperture matter for the focus. Our first analysis referred every delay to the center of the lens ($r < 1\,\mu\mathrm{m}$), and this produced apparent contradictions, such as a learned $20\,\mu\mathrm{m}$ lens with four layers that had no power within tolerance but a higher focal intensity than its classical twin. The center carries little power and its phase can be poorly defined. We therefore report two quantities with a free common offset, the power-weighted rms of $L_{\mathrm{del}} - L_{\mathrm{req}}$ about its mean and the largest power fraction inside any window of width $2\delta$, with the tolerance $\delta = (\pi/2)/(k_{420} - k_{670}) = 0.28\,\mu\mathrm{m}$, the delay error that gives a phase error of $\pi/2$ between the band edges. Supplementary Table 15 gives these numbers for every design. Curves

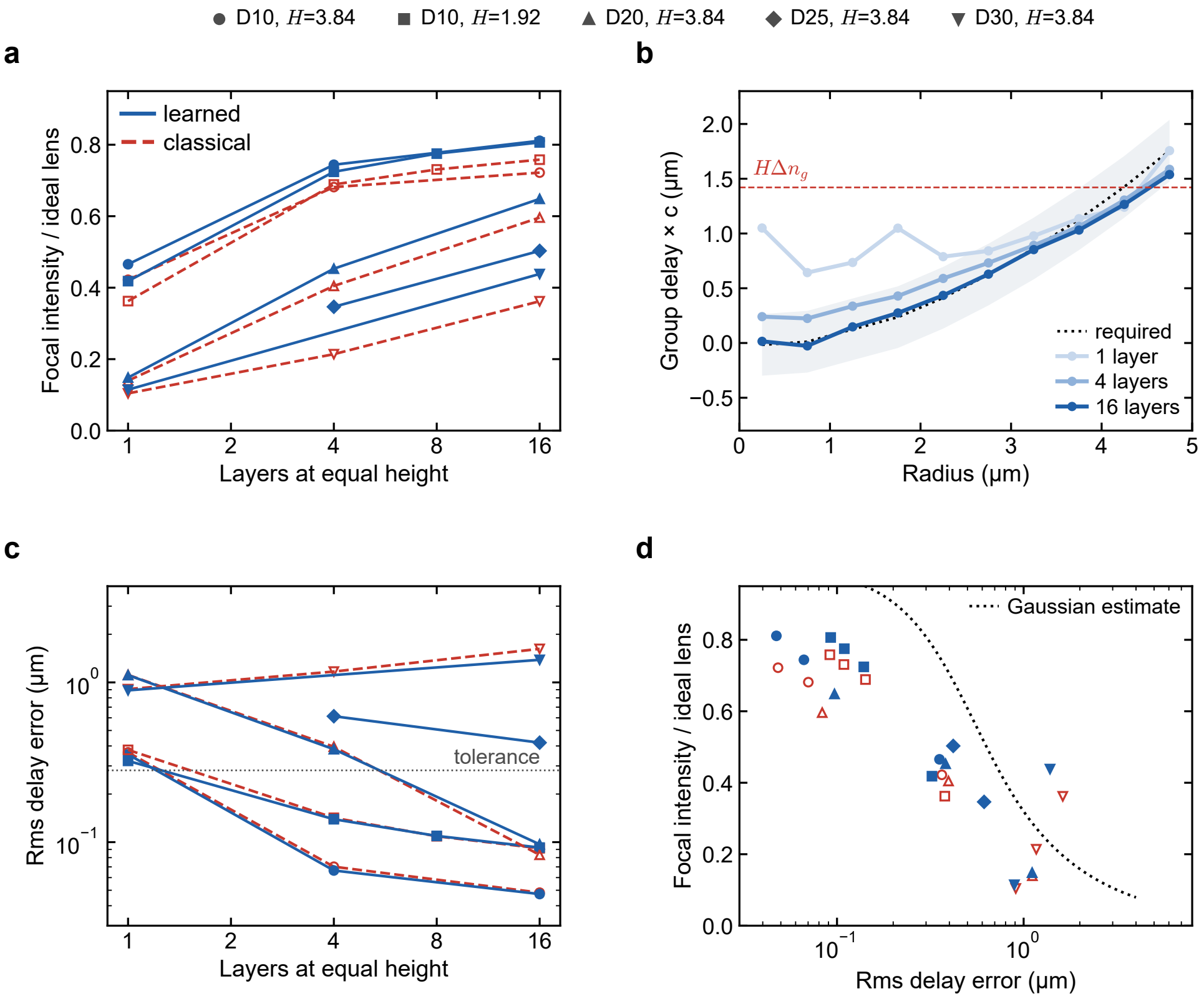


**Supplementary Fig. 9: More layers at equal height give a smaller group-delay error and a brighter focus.** Symbols, $D$ and $H$ in micrometers. (a) Focal intensity relative to the ideal lens on the fine grid against the number of layers at fixed height and filter length. Filled and solid, learned. Open and dashed, classical. (b) Group delay across the aperture at the top of the stack for 1, 4 and 16 layers of the learned lens with $D = 10\,\mu\mathrm{m}$ and $H = 1.92\,\mu\mathrm{m}$, each shifted by its free offset. Dotted line and shading, the requirement and the tolerance of $\pm 0.28\,\mu\mathrm{m}$. Dashed line, the single-pass estimate $H\Delta n_g$. (c) Rms delay error against the number of layers, as in a. Dotted line, the tolerance. (d) Focal intensity against the rms delay error for all designs, colors and filling as in a. Dotted curve, the band-averaged Strehl ratio of a Gaussian delay error.

of $L_{\mathrm{del}}$ in the figures are shifted by the free offset.

The single-pass estimate $L_{\max} = H\Delta n_g$ is the delay between a vertical path through solid SiN and one through solid silica, with $\Delta n_g = n_g^{\mathrm{SiN}} - n_{\mathrm{SiO_2}} = 0.740$ the band-averaged contrast of group index. It is an estimate and not a limit. Light in the stack can travel obliquely, by a factor $1/\cos\theta$ of 1.27 at $\theta = 38^\circ$, and it can pass the stack more than once. A lens also needs only to fit its delay inside a window of $2\delta = 0.56\,\mu\mathrm{m}$, so the required delay exceeding $L_{\max}$ does not by itself force the delivered delay above $L_{\max}$.

The share of the power within tolerance follows the number of layers and the ratio of the required delay to $L_{\max}$ (Supplementary Table 15). With $D = 20\,\mu\mathrm{m}$ and $H = 3.84\,\mu\mathrm{m}$ it grows from 30% with one layer to 93% with four and 100% with sixteen. In 16-layer lenses it stays at 99% or more up to a ratio of 1.27 and falls to 88% at 1.60 and to 37% at 1.95. Four-layer stacks fail earlier (Supplementary Fig. 10b). At lower NA the path difference is smaller, and equating it with $L_{\max}$ gives a height of roughly $0.10D$ at NA 0.3, compared with $0.28D$ at NA 0.7 (Supplementary Fig. 10d).

Correct delay is necessary for broadband focusing but not sufficient. The focal intensity expected from the delay error alone is an upper envelope for nearly all designs, and many fall below it (Supplementary Fig. 9d). The learned and the classical 16-layer lenses with $D = 10\,\mu\mathrm{m}$ and $H = 1.92\,\mu\mathrm{m}$ have the same rms delay error of $0.09\,\mu\mathrm{m}$, yet they differ by 0.05 in focal

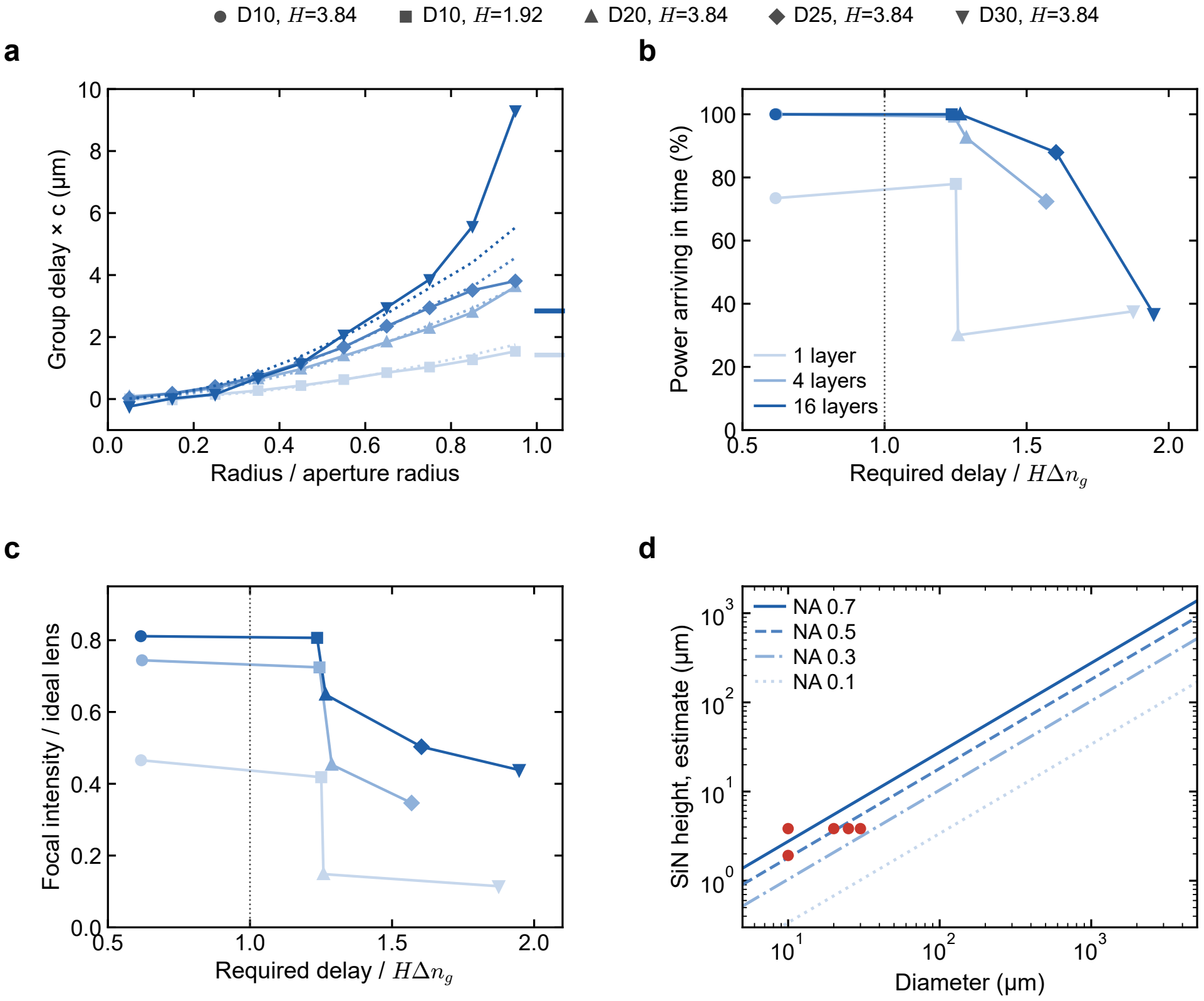


**Supplementary Fig. 10: The required group delay grows with the aperture.** Learned lenses of NA 0.7. Symbols, $D$ and $H$ in micrometers. (a) Delivered (solid, shifted by the free offset) and required (dotted) group delay across the aperture of 16-layer lenses, with the single-pass estimate $H\Delta n_g$ of each lens at the right edge. (b) Share of the power whose group delay at the top of the stack is within $\pm 0.28$ μm of the requirement, against the ratio of the required delay in the outer ring to the single-pass estimate, for 1, 4 and 16 layers (dark, more layers). Dotted line, a ratio of 1. (c) Focal intensity relative to the ideal lens on the fine grid against the same ratio. The drop at a ratio near 1.25 separates the lenses of 10 and 20 μm. (d) SiN height at which the single-pass estimate equals the path difference of a lens in air, against its diameter, for four values of NA. Red, the lenses studied here.

intensity. The classical model thus captures the delay, which varies slowly with wavelength, and loses its light through errors in phase and amplitude at the individual wavelengths. The 16-layer learned lenses with $D = 10$ and 20 μm and the same ratio $H/D = 0.19$ also have nearly the same delay error, and their focal intensities are 0.806 and 0.648. The larger lens is twice as high but was designed with the same number of layers and iterations, and we have not separated the causes of this loss.

Supplementary Table 17 lists the outer rings of the 16-layer learned lenses, with delays shifted by the free offset. The lens with $D = 10$ μm and $H = 3.84$ μm stays well below $L_{\text{max}}$. The outer ring of the lens with $D = 10$ μm and $H = 1.92$ μm reaches 1.08 $L_{\text{max}}$ and that of the 20 μm lens 1.27 $L_{\text{max}}$, both with 99% of their power within tolerance. These values lie within reach of the oblique factor above. The outer ring of the 25 μm lens reaches 1.34 $L_{\text{max}}$, but it falls short of the required 4.56 μm, with 10% of its power within tolerance. The outermost ring of the 30 μm lens gives 3.27 $L_{\text{max}}$ with 2% of its power within tolerance. This ring carries 7% of the power of the lens and 77% of the variance of the ring-averaged delay error. We do not interpret its value, because so little of its power is within tolerance that one fitted delay does not describe it. The delivered delay reaches $L_{\text{max}}$ in one ring of the lenses with $D = 10$ μm, $H = 1.92$ μm and with $D = 20$ μm, in three rings at $D = 25$ μm and in four at $D = 30$ μm.

**Supplementary Table 17: Outer rings of the 16-layer learned lenses.** Ring radius, delivered delay shifted by the free offset, required delay ($\mu$m) and power fraction within tolerance. $L_{\mathrm{max}}$, single-pass estimate.

| Lens | $L_{\mathrm{max}}$ | Ring ($\mu$m) | $L_{\mathrm{del}}$ | $L_{\mathrm{req}}$ | $L_{\mathrm{del}}/L_{\mathrm{max}}$ | In tol. |
| --- | --- | --- | --- | --- | --- | --- |
| $D = 10$, $H = 3.84$ | 2.84 | 3.75 | 0.90 | 1.12 | 0.32 | 0.99 |
| $D = 10$, $H = 3.84$ | 2.84 | 4.25 | 1.27 | 1.44 | 0.45 | 1.00 |
| $D = 10$, $H = 3.84$ | 2.84 | 4.75 | 1.57 | 1.75 | 0.55 | 1.00 |
| $D = 10$, $H = 1.92$ | 1.42 | 3.75 | 1.03 | 1.13 | 0.73 | 1.00 |
| $D = 10$, $H = 1.92$ | 1.42 | 4.25 | 1.27 | 1.43 | 0.89 | 1.00 |
| $D = 10$, $H = 1.92$ | 1.42 | 4.75 | 1.54 | 1.76 | 1.08 | 0.99 |
| $D = 20$, $H = 3.84$ | 2.84 | 7.50 | 2.28 | 2.39 | 0.80 | 1.00 |
| $D = 20$, $H = 3.84$ | 2.84 | 8.50 | 2.79 | 2.93 | 0.98 | 1.00 |
| $D = 20$, $H = 3.84$ | 2.84 | 9.50 | 3.62 | 3.60 | 1.27 | 0.99 |
| $D = 25$, $H = 3.84$ | 2.84 | 9.38 | 2.94 | 3.00 | 1.04 | 0.98 |
| $D = 25$, $H = 3.84$ | 2.84 | 10.62 | 3.51 | 3.63 | 1.23 | 0.73 |
| $D = 25$, $H = 3.84$ | 2.84 | 11.88 | 3.81 | 4.56 | 1.34 | 0.10 |
| $D = 30$, $H = 3.84$ | 2.84 | 11.25 | 3.86 | 3.58 | 1.36 | 0.42 |
| $D = 30$, $H = 3.84$ | 2.84 | 12.75 | 5.57 | 4.41 | 1.96 | 0.20 |
| $D = 30$, $H = 3.84$ | 2.84 | 14.25 | 9.30 | 5.53 | 3.27 | 0.02 |

**Supplementary Table 18: Rms group-delay error of truncated stacks ($\mu$m).** 16-layer learned lenses solved on the learned grid, with the layers that are not kept replaced by silica. Upside down, the whole stack reversed in $z$. Dashes, not computed.

| Lens | Bottom $k$ layers | | | | | Top $k$ layers | | | | Upside down |
| --- | --- | --- | --- | --- | --- | --- | --- | --- | --- | --- |
| $k$ | 8 | 10 | 12 | 14 | 16 | 8 | 10 | 12 | 14 | 16 |
| $D = 10$, $H = 3.84$ | 0.35 | 0.23 | 0.17 | 0.16 | 0.04 | 0.46 | 0.47 | 0.53 | 0.20 | 0.79 |
| $D = 10$, $H = 1.92$ | 0.41 | 0.35 | 0.27 | 0.12 | 0.09 | 0.52 | 0.47 | 0.30 | 0.17 | – |
| $D = 20$, $H = 3.84$ | 0.76 | 0.67 | 0.64 | 0.34 | 0.10 | 1.19 | 1.22 | 1.19 | 0.57 | 1.54 |

## Supplementary Note 18 Depth diagnostics

These diagnostics are suggestive and do not establish a mechanism. We asked where the delay of a stack builds up by solving truncated stacks on the learned grid, with the layers above or below replaced by silica (Supplementary Table 18). Without any SiN, the rms delay error equals the rms of the requirement, 0.57 and 1.16 µm for $D = 10$ and 20 µm. It falls gradually as layers are added from the bottom, whereas stacks that keep only the top layers stay near this value until only a few layers are missing, and no subset of the layers supplies the delay alone. Removing only the two top layers of the 20 µm lens raises the error from 0.10 to 0.34 µm, and removing the two bottom layers raises it to 0.57 µm. Upside down, the same stacks are worse than no stack at all, 0.79 and 1.54 µm, so the response depends on the direction of incidence. A truncated stack no longer focuses well, so these delays describe a field that the optimizer never targeted, and we draw no conclusion beyond the collective character of the response.

The fill fraction of SiN does not follow the radial delay profile closely. In the 16-layer learned lenses it stays between 0.20 and 0.67 across the radius, without a monotonic trend (Supplementary Table 16). A straight-through column delay computed from the largest difference of the local fill is 0.67 µm for the lens with $D = 10$ µm and $H = 1.92$ µm and 0.45 µm for the 20 µm lens, small compared with their delivered 1.54 and 3.62 µm. A radial slant of the structure from layer to layer, computed by cross-correlation in polar coordinates, was inconclusive. The 20 µm lens with 16 layers leans inward by a median of $19^\circ$, with values from 0.4 to $45^\circ$ across its rings, but so does its region near the axis, and the 10 µm lenses show no systematic slant.

## Supplementary Note 19 Field maps

The accuracy metrics of the main text are computed from the propagating transmitted diffraction orders. Here we show the corresponding fields. The fine grid samples the interior of a structure much more densely than the 60 nm grids, so we compare fields above the exit plane, where the medium is homogeneous: there each solver's exit field determines the field exactly, and we propagate it by the angular spectrum onto a common 10 nm display grid. Every panel then has the same resolution and differs only in the solver. Below the exit plane we show each solver's own grid samples without interpolation.

Supplementary Fig. 11 shows the held-out stack on which the classical 60 nm model is furthest from the learned one (stack 240, a single asymmetric layer 3.84 µm high, the largest gap of the 48 held-out stacks; band-averaged diffraction-order errors 6.1% learned and 32.5% classical). Over 3 µm above the exit plane the field of the learned grid differs from the Richardson-extrapolated reference by 8.2% at 420 nm and 5.1% at 450 nm, and that of the classical model by 45.0% and 37.5%. This stack was selected for its large gap and is not typical; the averages over all stacks are those of Supplementary Fig. 5. Supplementary Fig. 12 extends main text Fig. 3c to one more structure of each set of random structures. As there, we show the structure and the wavelength with the largest difference between the errors of the classical and the learned grid, here among the three-dimensional random fields of each set. The averages over all structures are those of main text Fig. 3a.

Supplementary Fig. 13 compares two 16-layer lenses with $D = 10\,\text{µm}$ and $H = 3.84\,\text{µm}$, one designed on the classical model and one on the learned grid, each shown as predicted by its design model and as recomputed on the dispersion-corrected 20 nm grid. The focal positions agree to within 0.04 µm in all four cases. The classical model, however, predicts an axial peak 1.32 times higher than its design delivers at 425 nm and about 1.12 times higher at 470 and 570 nm, and its band-averaged objective drops from 0.821 to 0.728 on the fine grid. The learned prediction stays within 3% of the fine-grid peak, and its objective rises slightly from 0.797 to 0.815.

The coarse-grid errors that matter here come from scattering by subcell structure and not from accumulated propagation speed, because both 60 nm models use the dispersion-optimized stencils. We checked this with a narrowband pulse of 14 fs sent through 30.7 µm of an extruded SiN line grating (160 nm lines, 360 nm period), eight times taller than the training stacks. At 550 nm the classical pulse arrives 4.9 fs before the reference at the top of the grating and the learned pulse 1.7 fs before it (group-delay errors of $-0.167\,\text{fs}\,\text{µm}^{-1}$ and $-0.061\,\text{fs}\,\text{µm}^{-1}$); at 420 nm the offsets are 6.7 and 2.6 fs. A standard Yee grid of 60 nm without the stencils lags by 50 fs at 550 nm.

## Supplementary Note 20 Fine fields from coarse fields

Objectives of meta-optics depend on the propagating part of the exit field, which the coarse grid represents directly. Near fields inside the structure, such as the enhancement in a narrow gap, need the fine grid. They can be rebuilt without a learned upscaler, from the coarse fields and Maxwell's equations alone. The fine edges on the edges of the coarse grid are set constant along each coarse edge, so the mean of the three collinear fine edges returns every coarse value. All other fine edges, 89% of them, solve the fine-grid equations $(C^{\mathsf{T}}C - \tilde{\omega}^2 \operatorname{diag}\varepsilon)\,\mathbf{e} = 0$, $\tilde{\omega} = (2/\Delta t)\sin(\omega\Delta t/2)$, which the discrete Fourier transforms of the leapfrog fields satisfy exactly away from sources. They are solved by an overlapping Schwarz iteration[14] that alternates exact solves of the 36 interior edges of every coarse cell with exact solves of every pair of adjacent cells.

We tested this on restrictions of 20 nm solutions of extruded silicon nitride layers 720 nm thick at 540 nm (Supplementary Fig. 14). For a random layer the reconstruction differs from

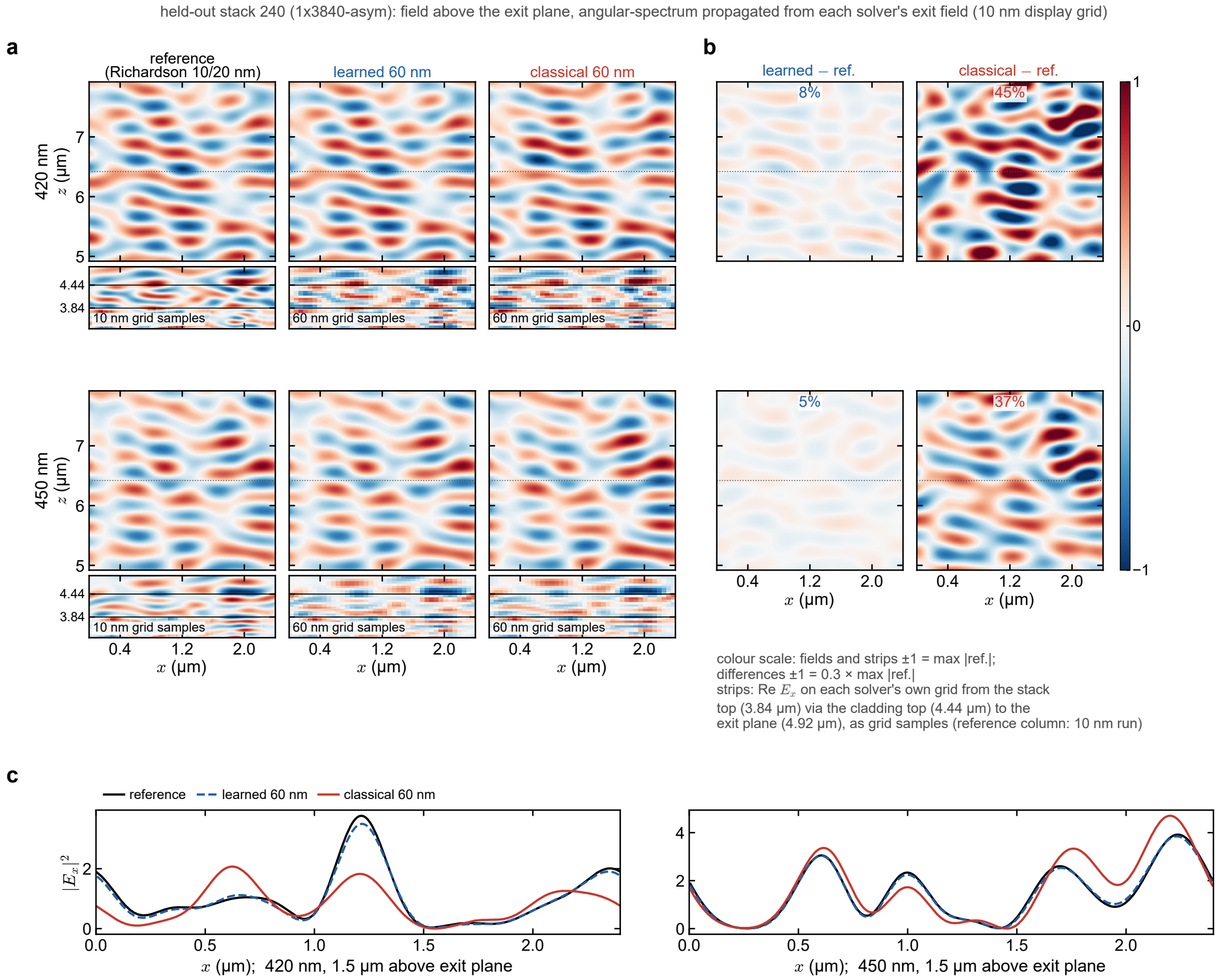


**Supplementary Fig. 11: Above the exit plane, the field of the learned** 60 nm **grid follows the reference where the classical model does not.** Held-out stack 240, the stack with the largest difference between the classical and the learned model among the 48 held-out stacks. (a) $\mathrm{Re}\,E_x$ at 420 and 450 nm. Above the exit plane, angular-spectrum propagation of each solver's exit field onto a 10 nm display grid. Strips, each solver's own grid samples from the top of the stack to the exit plane. (b) Differences from the reference, with the color range reduced to 0.3 of that in a. Percentages, relative $L_2$ differences over the window. (c) $|E_x|^2$ at 1.5 µm above the exit plane.

the 20 nm solution by 10.8% over the layer, compared with 18.0% for bilinear interpolation of the coarse field. Two bars separated by a 20 nm gap, a third of a coarse cell, concentrate the field in the gap. The reconstruction recovers 78% of the peak intensity there, compared with 41% for bilinear interpolation, with an error of 7.4% compared with 12.9%. After ten sweeps the Ampère residual is $8 \times 10^{-15}$ of the operator scale inside the cells. These tests use exact restrictions and not the output of the learned scheme, and no result of the main text depends on them.

## Supplementary Note 21 Prior work

Supplementary Table 19 compares the learned grid with the closest approaches. Neural surrogates of metasurfaces are faster per evaluation and have reached millimeter apertures[15–17], but they predict fields of mostly extruded layers without a conservation law. A learned Hodge star with exact incidence appears in data-driven exterior calculus on graphs[18] and in Riemannian Hodge message passing[19], which separate topology from a learned symmetric positive definite metric. These works do not address an explicit time-domain leapfrog with a stability

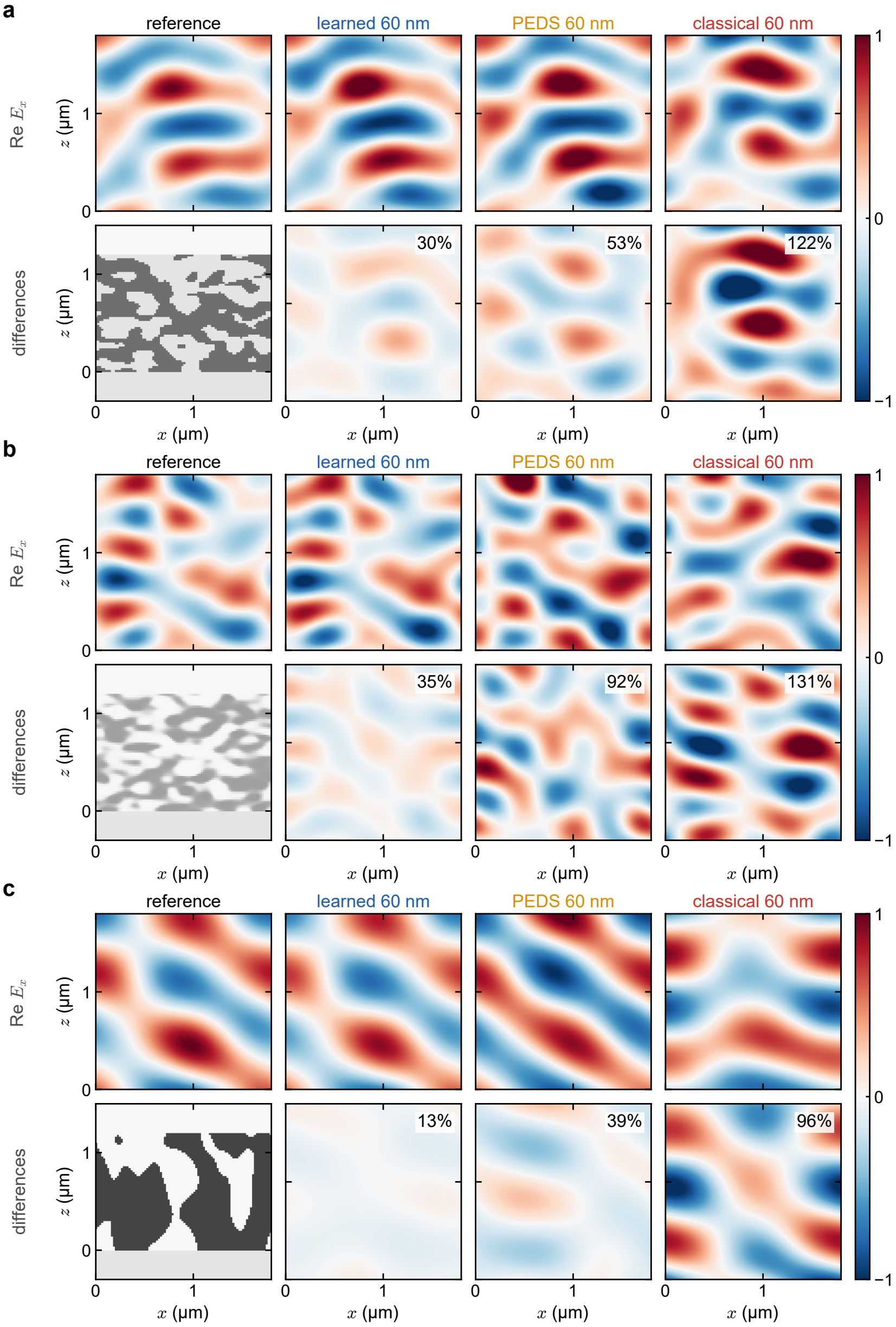


**Supplementary Fig. 12: Fields above three-dimensional random structures.** As main text Fig. 3c, for (a) the unseen structures with indices of the training range, (b) the unseen indices and (c) silicon, at 631, 522 and 901 nm. From the three-dimensional random fields of each set, the structure with the largest difference between the errors of the classical and the learned grid, without the structure of main text Fig. 3c.

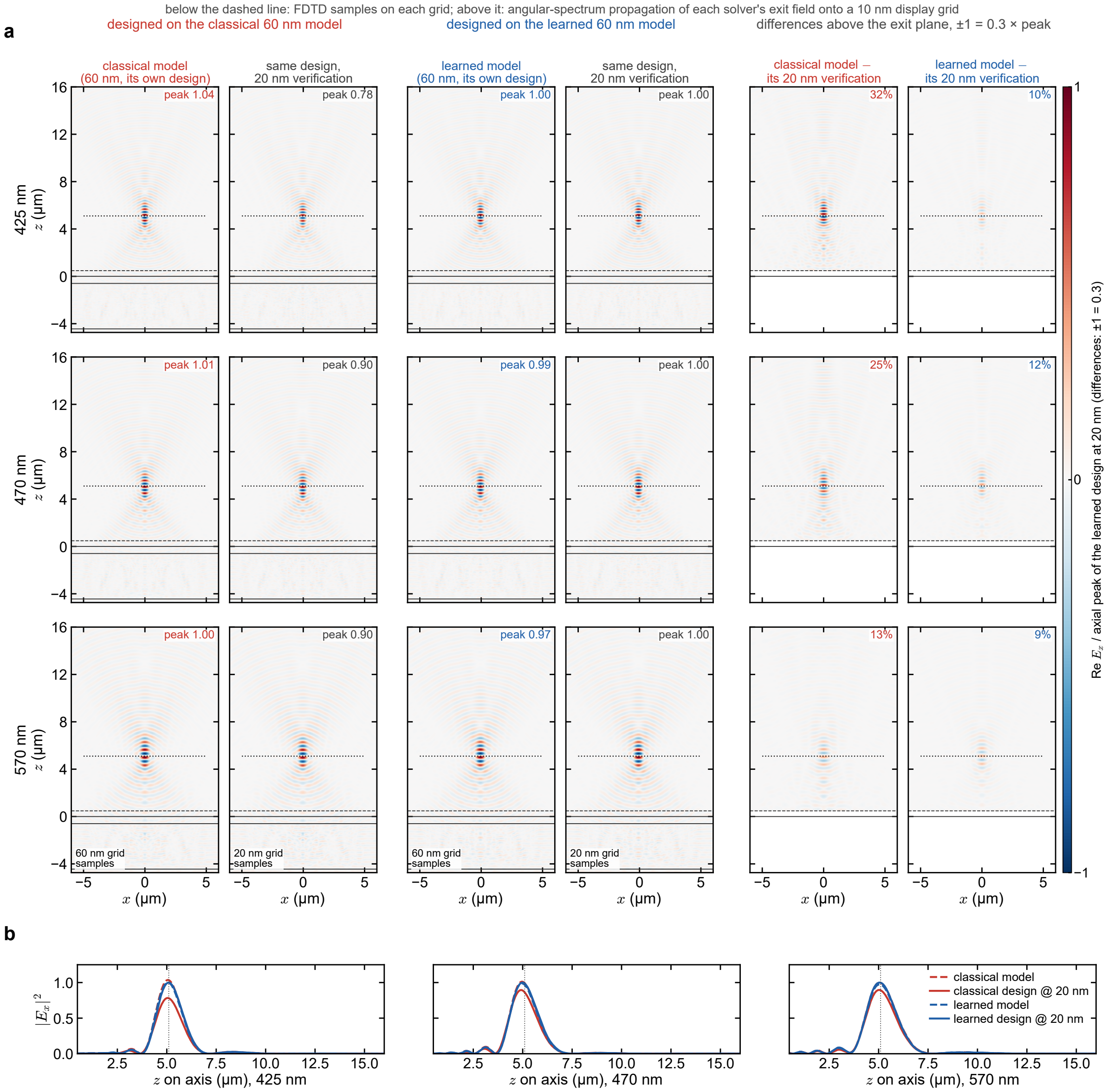



**Supplementary Fig. 13: The classical design focuses as predicted but more weakly; the learned design keeps its predicted focus.** 16-layer SiN lenses with $D = 10\,\mathrm{µm}$ and $H = 3.84\,\mathrm{µm}$, designed on the classical 60 nm model and on the learned grid. (a) $\mathrm{Re}\,E_x$ in the $x$–$z$ plane at 425, 470 and 570 nm, normalized to the axial peak of the learned design on the 20 nm grid. Columns, each design as predicted by its own model and as recomputed on the dispersion-corrected 20 nm grid, and the differences between the two, with the color range reduced to 0.3. Above the dashed line, angular-spectrum propagation of each exit field; below it, grid samples. Dotted line, the design focal plane. (b) On-axis intensity.

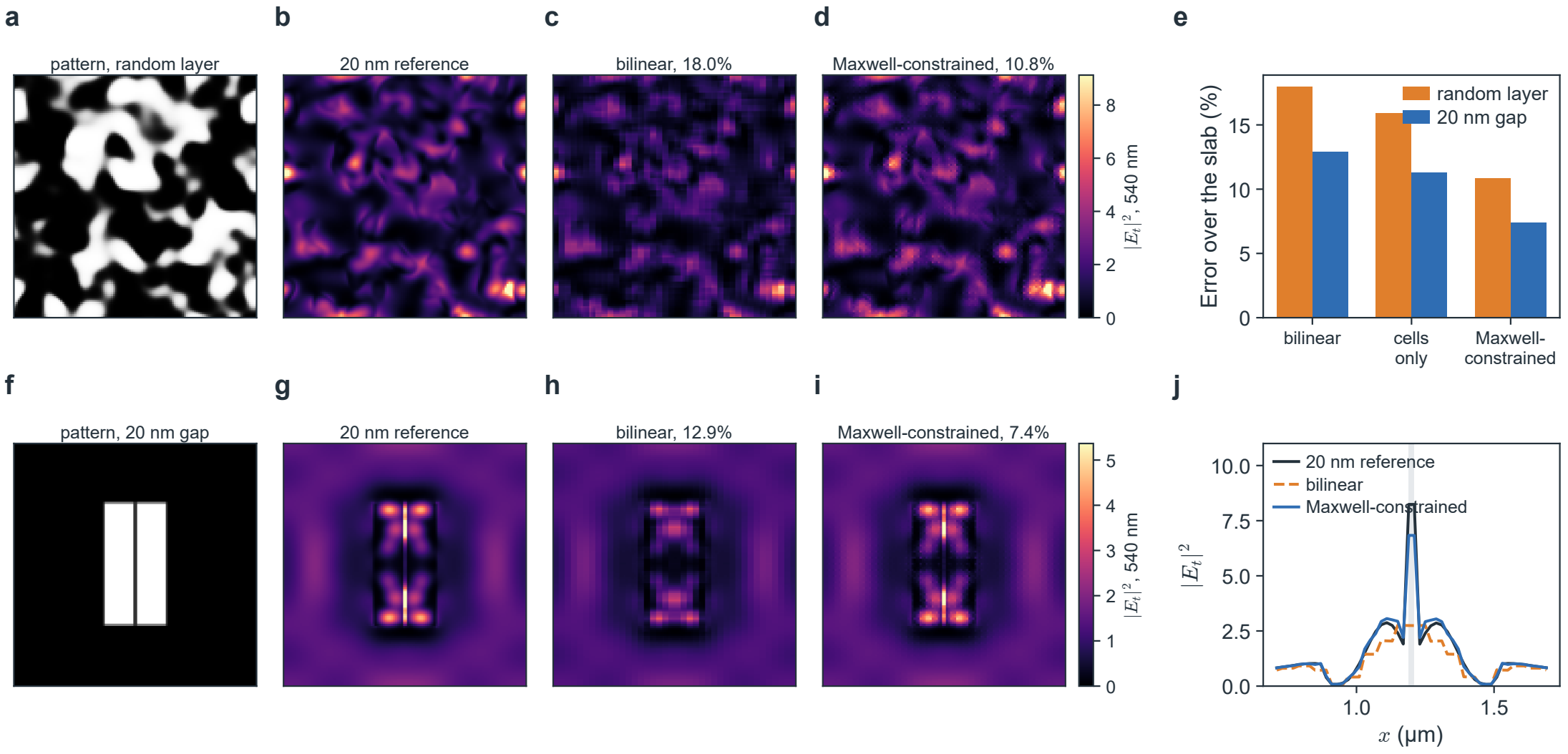


**Supplementary Fig. 14: Maxwell's equations rebuild the fine field inside the coarse cells.** The input is the restriction of a 20 nm solution of an extruded silicon nitride layer to the 60 nm grid. (a–d) Random freeform layer, permittivity and $|E_t|^2$ at 540 nm of the 20 nm reference, of bilinear interpolation of the coarse field and of the reconstruction, in the fine node plane 370 nm above the substrate. Percentages, relative $L_2$ errors over the layer and the coarse cell planes above and below it. (e) Errors of bilinear interpolation, of exact solves in single cells and of the full Schwarz iteration. (f–i) The same for two bars separated by a 20 nm gap. (j) $|E_t|^2$ along $x$ through the brightest point of the gap (gray band).

**Supplementary Table 19: Closest approaches.** Yes, property holds by construction or was shown in the cited work. No, not shown. Volumetric, freeform in all three dimensions.

| Approach | Exact curl | SPD metric | Stable leapfrog | Passive poles | Exact adjoint | Volumetric |
| --- | --- | --- | --- | --- | --- | --- |
| Neural surrogates of metasurfaces[15, 17] | No | No | No | No | No | No |
| Neural domain decomposition[26, 27] | No | No | No | No | No | No |
| Attention neural operator[16] | No | No | No | No | No | No |
| Learned coarse permittivity[6] (Supplementary Note 8) | No | No | No | No | Yes | No |
| Exterior calculus on graphs[18, 19] | Yes | Yes | No | No | No | – |
| TorchFDTD[2] (no learning) | Yes | Yes | Yes | Yes | Yes | No |
| This work | Yes | Yes | Yes | Yes | Yes | Yes |

condition, passive dispersive poles or a time-reversible adjoint. Learned corrections inside coarse solvers are established in fluid dynamics[20–23] and were tested for wave propagation[24, 25], and a low-fidelity Maxwell solver with learned coarse permittivities gives a data-efficient surrogate[6]. Their corrections do not keep the invariants of the solver for every output of the network.


\end{document}